\documentclass[aps,pra,10pt,onecolumn,superscriptaddress,longbibliography]{revtex4-2}
\usepackage{silence}
\usepackage[version=4]{mhchem}

\usepackage[english]{babel}

\usepackage[letterpaper,top=2cm,bottom=2cm,left=3cm,right=3cm,marginparwidth=1.75cm]{geometry}

\usepackage{amsmath}
\usepackage{amssymb}

\usepackage{dsfont}
\usepackage{graphicx}
\usepackage[colorlinks=true, allcolors=blue]{hyperref}

\usepackage{array}
\makeatletter\def\switch@array{}\makeatother
\usepackage{amsthm}
\usepackage{microtype}
\usepackage{braket}

\usepackage{booktabs}
\usepackage{mathtools} 

\newcommand{\hamt}{\mathtt{HAM} \text{-} \mathtt{T}}
\newcommand{\ketbra}[2]{| #1\rangle\langle #2 |}

\newtheorem{thm}{Theorem}
\newtheorem{lemma}[thm]{Lemma}
\newtheorem{corollary}[thm]{Corollary}
\newtheorem{defn}[thm]{Definition}
\newtheorem{prob}[thm]{Problem}

\newcommand\norm[1]{\left\lVert#1\right\rVert}
\newcommand{\lb}{\left(}
\newcommand{\rb}{\right)}

\newcommand{\Ec}{\mathbb{E}}
\newcommand{\re}{\operatorname{Re}}
\newcommand{\Hc}{H_{\mathrm{c}}}
\newcommand{\Ht}{\widetilde{H}}
\newcommand{\Mc}{M_{\mathrm{c}}}
\newcommand{\nuv}{\vec{\nu}}
\newcommand{\muv}{\vec{\mu}}

\newcommand{\brai}{(\bra{0} \otimes \identity)}
\newcommand{\keti}{(\ket{0} \otimes \identity)}

\newcommand{\UAsij}{U_{A^\star_{ij}}}

\newcommand{\lbc}{\left\{ }
\newcommand{\rbc}{\right\} }

\newcommand{\lbs}{\left[ }
\newcommand{\rbs}{\right] }

\newcommand{\eps}{\varepsilon}

\DeclareMathOperator{\spn}{span}

\newcommand{\expvali}{\bra{\psi_j} e^{iH t_i}e^{-i\Hc  t_i} \ket{\psi_j}}
\newcommand{\expvalij}{\bra{\psi_j} e^{iH t_i}e^{-i\Hc  t_i} \ket{\psi_j}}

\newcommand{\bx}{\mathbf{x}}
\newcommand\abs[1]{\left|#1\right|}
\newcommand{\identity}{\mathbb{I}}
\newcommand{\RR}{\mathbb{R}}
\newcommand{\NN}{\mathbb{N}}
\newcommand{\CC}{\mathbb{C}}

\newcommand{\UofT}{\affiliation{
Department of Computer Science, University of Toronto, Canada}}

\newcommand{\PNNL}{\affiliation{Pacific Northwest National Laboratory, Richland WA, USA}}

\newcommand{\CIFAR}{\affiliation{Canadian Institute for Advanced Studies, Toronto, Canada}}

\newcommand{\BIQuantum}{\affiliation{
Quantum Lab, Boehringer Ingelheim, 55218 Ingelheim am Rhein, Germany}}

\newcommand{\UQ}{\affiliation{School of Electrical Engineering and Computer Science, University of Queensland, Brisbane, QLD 4072, Australia}}

\begin{document}

\title{Coherent Quantum Hamiltonian Optimization}

\author{Raffaele Santagati}
\email{raffaele.santagati@boehringer-ingelheim.com}
\BIQuantum
\author{Michael Streif}
\email{michael.streif@boehringer-ingelheim.com}
\BIQuantum

\author{Gian-Luca R. Anselmetti}
\BIQuantum

\author{Matthias Degroote}
\BIQuantum

\author{Nikolaj Moll}
\BIQuantum

\author{Sophia Simon}
\UofT
\UQ

\author{Nathan Wiebe}
\email{nawiebe@cs.toronto.edu}
\UofT
\PNNL
\CIFAR

\begin{abstract}
The cost of quantum simulation by qubitization depends linearly on the induced coefficient one-norm $\lambda$ of the Hamiltonian, with a smaller value implying a lower cost. Existing methods for reducing $\lambda$ include compression techniques such as double factorization, tensor hyper-contraction, and related factorizations, which yield a compressed Hamiltonian that aims to accurately represent the original one on the full Hilbert space. However, in many applications we only require accurate simulations for specified quantum states and evolution times.
Here, we provide a framework for minimizing $\lambda$ that exploits this observation. In particular, we find the coefficients of a compressed Hamiltonian, which is accurate only for specific states and evolution times, by applying the coherent quantum optimizer of Catli et al.~to an objective function which combines the gradient of a log-likelihood function, obtained from a selected set of training states and evolution times, with a penalty on $\lambda$.
For the case in which the objective function is convex, we provide upper bounds on the asymptotic computational cost of block-encoding the objective function as well as implementing the Hamiltonian compression through the quantum optimization algorithm. We find that the number of queries to the original uncompressed Hamiltonian block encoding scales inversely with the required precision $\epsilon$ and is independent of the number of training initial states and number of training times. 
These results show that coherent quantum optimization can construct, in polynomial time, compressed Hamiltonians that can have a smaller $\lambda$, and hence a lower simulation cost, when tailored to specific initial states and evolution times.
\end{abstract}
\maketitle

\section{Introduction}
Hamiltonian simulation, the implementation of $e^{-iHt}$ for a given Hamiltonian $H$, is the inner loop of many quantum algorithms of practical interest~\cite{McArdle2020QCompChem, Dalzell2023Survey, AspuruGuzik2005MolecularEnergies, Santagati2024_drug}. For example, expectation-value estimation~\cite{Knill2007ExpectationValues, Steudtner2023faulttolerant, Obrien2022_forces}, molecular dynamics~\cite{Kassal2008ChemDynamics, Ollitrault2020Nonadiabatic, Simon2024Liouv, Gonzalez-Conde2023MixedQuantumSemiclassical}, thermal-state preparation~\cite{Temme2011QuantumMetropolis, Chowdhury2017Gibbs, Chen2023ThermalPrep, Holmes2022quantumalgorithms} and free-energy calculations~\cite{Huang2025_alchemist, Gunther2026BioFreeEnergy} all reduce to repeated calls to it, and the number of calls sets the total runtime.  Many of these afore mentioned approaches are expected to enable the simulation of large-scale chemical dynamics and  scattering processes that may be beyond the reach of classical computers. 
At the same time, the inverse problem of Hamiltonian simulation, i.e.~Hamiltonian learning, has become an established field as well. Given experimental or simulated data from a quantum system, Hamiltonian learning aims to infer a Hamiltonian that explains the dynamics~\cite{Wiebe2014HamCert,wang2017experimental,haah2022optimal,huang2022provably,Huang2023HeisenbergHamLearn}.

In this paper, we propose an application of quantum computing that lies between these two ideas. In particular, we use quantum simulations of a system as training data to learn a simplified model of its dynamics. We restrict the conditions under which the Hamiltonian needs to remain accurate (simulation time and the quantum states it acts on) to reduce the cost of subsequent simulations.  From this perspective, the quantum computer is used to learn an effective Hamiltonian for a system.  Prior works have explored different ways to learn effective Hamiltonians for quantum systems~\cite{bauer2016hybrid, arunachalam2026quantum, Johnson2026_HamLearn}; however, they focus on specific Hamiltonians with particular forms for simplification, whereas our algorithm is general-purpose. A quantum computer can therefore serve as more than a simulator of physical systems. It can also act as a compiler that reduces simulation cost by simplifying the physical model rather than optimizing gates at a low level.

In our setup, two fundamental tensions must be balanced: simulation cost and its general applicability and accuracy. For the simulation cost, note that any Hamiltonian can be expressed as $H=\sum_j \mu_j U_j$ for a family of unitary matrices $U_j$. The best performing simulation algorithms for chemistry-related problems typically rely on qubitization~\cite{low2018hamiltonian, Gilyen2019, Low2019hamiltonian}, whose cost in terms of the number of queries to a block-encoding of $H$ scales as $\mathcal{O}\lb\lambda\abs{t}+\log(1/\epsilon)\rb$, where $\lambda=\norm{\muv}_1$ is the one-norm of the Hamiltonian coefficients. This normalization constant $\lambda$ can thus be treated as a proxy for the cost of the quantum simulation. We aim to use quantum computers to automatically minimize $\lambda$ to reduce the simulation cost.
 
Established methods for reducing $\lambda$ include double factorization~\cite{Berry2019DF, vonBurg2021Catalysis, Motta2021LowRank}, tensor hyper-contraction~\cite{Lee2021THC}, and related tensor decompositions~\cite{Oumarou2024RCDF, Rocca2024SCDF, Caesura2025BLISSTHC, Alvertis2025_CompressingHam, King2026_SOSSA, Low2025_SpectrAmpl, Dutkiewicz2026_SOSSAFirst}. Typically, these representations are selected independently of the specific dynamics to be simulated: accuracy is assessed using an operator norm or ground-state energy error, or the one-norm is minimized while preserving the physical spectrum, as in orbital optimization and symmetry-shift preprocessing~\cite{Koridon2021Orbital, Loaiza2023BLISS, Patel2025BLISSLP, Ollitrault_2025_basis_set_o, Anselmetti2026}. Low-energy-sector simulation has also been studied~\cite{Lin2020nearoptimalground, Cohn2021FilterDiag}, often using explicit physical structure. In contrast, our data-driven method selects a representation according to the intended dynamics and controls its cost while keeping accuracy under control for the states and times of interest.

For evaluating accuracies, we assume that the simulation is required only for a fixed set of training states $\{\ket{\psi_j}\}$ and evolution times $\{t_i\}\subset(0,t_{\max}]$ representing the intended use for the compressed Hamiltonian, and ask for the cheapest Hamiltonian in a model class whose evolution is indistinguishable up to some error from the target's on that set~\cite{Granade2012RobustOnline, Huang2023HeisenbergHamLearn}. 
The figure of merit for the accuracy is a Loschmidt echo~\cite{Peres1984Echo, Jalabert2001Decoherence, Gorin2006LoschmidtReview}: starting from a trial state in our training set $\ket{\psi}$, we evolve it forward under the candidate $\Hc(\nuv)$, and backward under the target $H(\muv)$, and record the overlap $\bra{\psi}e^{i H(\muv) t} e^{i H_c (\nuv) t}\ket{\psi}$, a quantity which is often defined as a likelihood function~\cite{Wiebe2014HamCert, Wiebe2014ImperfectQHL, wang2017experimental} but that from now on we will call overlap. This choice determines the shape of everything that follows. Scoring a candidate requires implementing $e^{iH(\muv)t}$, which is classically intractable for precisely those systems whose compression is worth the effort (the model classes that do remain classically simulatable, such as those whose dynamical Lie algebra stays polynomially small~\cite{Goh2023_LieAlg_QSim, Grabarits2026_KrylovDynamics}, are also those for which a cheaper block encoding buys least), so the objective cannot be handed to a classical optimizer: it has to be assembled on the quantum computer and optimized there~\cite{Jordan2005Gradient, GilyenArunachalam2019Gradient, Rebentrost2019GradientDescent, Leng2023QHD}. For this, we use the coherent optimizer of Catli et al.~\cite{Catli2025_Optimization}, which does not use a classical numerical loss function but instead takes, coherently, a block encoding of the objective function as input.

Although the learning process is more computationally expensive than simulating a single quantum-state trajectory, its cost can be amortized across the many subsequent simulations that use the optimized Hamiltonian. Our result in Corollary~\ref{cor:Optimization-H} bounds the cost of this optimization.
It rests on two assumptions on the space of possible Hamiltonian coefficients: 1) it is possible to establish a lower bound for the overlap, and 2) the objective function is strictly convex and quadratic.
The optimizer then returns a coefficient vector whose corresponding objective function value is within $\epsilon$ of the minimum. To achieve this, the algorithm will require
\begin{equation}\label{eq:headline}
  N_{\rm opt}\in\widetilde O\lb\frac{M\,\alpha_{\mathrm{obj}}}{\epsilon}\,
  \norm{\muv-\nuv^*}^2\rb ,
\end{equation}
applications of the block encoding of the objective function. This is a simplified scaling of the result in Corollary~\ref{cor:Optimization-H}, where  $M$ is the number of coefficients,  $\nuv^*$ is the minimizer of the objective function, $\muv$ is the vector containing the list of parameters of the uncompressed Hamiltonian,  $\epsilon$ is the accuracy of the optimum and $ \alpha_{\mathrm{obj}}$ is the one-norm of the objective function block encoding (see the Tables in App.~\ref{app:symbols} for a comprehensive list of symbols). This scaling is independent of the number of states present in the training set and of the number of times in the evolutions, a feature inherited from the linear combination of block encodings~\cite{Gilyen2019}.

The remainder of the paper is organized as follows. Section~\ref{sec:problem} formulates compression as an optimization over Hamiltonian coefficients. Its loss combines a quality term, based on the gradient of the mean log-likelihood of the echo, with a cost term proportional to the squared one-norm; we express each gradient component as a ratio of overlaps. Section~\ref{sec:objfun} constructs a coherent block encoding of this loss. We encode the expectation value directly, invert it using quantum singular value transformation, and obtain coefficient derivatives from a discretized Duhamel formula on a clock register. Lemmas~\ref{lem:QualityBE} and~\ref{lem:CostBE} bound the costs of the quality and cost terms, which are combined in Theorem~\ref{thm:objective-block-encoding} and Corollary~\ref{cor:F-BE}. Section~\ref{section:HamOptimiz} applies Catli et al.'s optimizer to derive the end-to-end query cost and break-even condition in Corollary~\ref{cor:Optimization-H}. Appendix~\ref{app:numerics} presents small-system examples that demonstrate one-norm reduction.

\section{Hamiltonian compression as an optimization problem}
\label{sec:problem}
We assume that we are given a Hamiltonian expressed as a linear combination of unitaries (LCU)~\cite{Childs2012_LCU},
\begin{equation}\label{eq:full_H}
    H(\muv) = \sum_{k=0}^{M-1}\mu_k U_k,
    \qquad \vec{\mu}\in\RR^M,
\end{equation}
where each $U_k$   is Hermitian and unitary (so $U_k^2=I$, as true for Pauli words). We make this choice to ensure that the result is easy to implement as a block encoding and that the Hamiltonian remains Hermitian for all parameter choices.

We want to find a compressed Hamiltonian,
\begin{equation}\label{eq:comp_H}
    \Hc(\nuv) \;=\; \sum_{k=0}^{M-1}\nu_k V_k,
    \qquad \nuv\in\RR^{M},
\end{equation}
where also each $V_k$ is Hermitian and unitary ($V_k^2=I$). 

Here, the set of basis Hamiltonians used in the decomposition may differ from those used in the original Hamiltonian, and in general, the number of parameters used in the model may differ: $\{V_k\}_{k=0}^{\Mc-1}$.  Our notion of compression, however, is not to reduce the number of terms but to reduce the cost of quantum simulation of the compressed Hamiltonian. For block-encoding based simulation --- qubitization or QSVT~\cite{Gilyen2019,Low2019hamiltonian} --- the query cost of implementing $e^{-i\Hc t}$ to accuracy $\epsilon$ is
\begin{equation}\label{eq:cost}
    \mathcal{O}\lb \lambda(\nuv)\,\abs{t} + \log\lb\frac{1}{\epsilon}\rb \rb,
    \qquad
    \lambda(\nuv)\;:=\;\norm{\nuv}_1=\sum_{k=0}^{M-1}\abs{\nu_k},
\end{equation}
so it is more important to reduce the coefficient one-norm $\lambda(\nuv)$ while holding the dynamics fixed. 

\subsection{Discretization of Hamiltonian Parameters}
Our aim is to focus on optimization algorithms that avoid measuring the quantum system.  
The optimization algorithm of~\cite{Catli2025_Optimization} acts coherently on a register that stores a bit string encoding of the parameter vector. Following Definition~1 of~\cite{Catli2025_Optimization}, the search domain is a regular grid: with a discretization spacing $h_\nu$, an offset vector $\vec{c}\in\RR^M$ and $b$ bits per coordinate, every vector is of the form $\nuv=\vec{c}+h_\nu\,\vec{z}$ with $\vec{z}\in\mathbb{Z}_{2^{b}}^{M}$. 
The grid is realized through a uniform lattice and stored in its own register. Similarly to the method in~\cite{Simon2024Liouv}, the register is partitioned into  $M$ integers of $b$ qubits, with computational-basis states
\begin{equation}\label{eq:paramregister}
    \ket{\vec z}=\ket{z_0}\otimes\cdots\otimes\ket{z_{M-1}},
     \qquad z_k=\frac{\nu_k-c_k}{h_\nu}\in\{0,1,\dots,2^{b}-1\}.
\end{equation}
Each basis state represents one grid point, and we label it by that point,  $\ket{\nuv}:=\ket{\vec z}$ whenever $\nuv=\vec c+h_\nu\vec z$.
Throughout, we use the same discretization for every coordinate, with half-width $\nu_{\max}$
such that $\nu_{\max}-h_\nu\ge\max_k\abs{\mu_k}$:
\begin{align}\label{eq:grid}
  c_k=-\nu_{\max},\qquad h_\nu=\nu_{\max}2^{1-b},\qquad
  \nu_k=h_\nu\lb z_k-2^{b-1}\rb\in\lbc-\nu_{\max},\,-\nu_{\max}+h_\nu,\,\dots,\,\nu_{\max}-h_\nu\rbc ,
\end{align}
    and we write $\mathcal{G}:=\lbc\vec c+h_\nu\vec z:\ \vec z\in\mathbb{Z}_{2^{b}}^{M}\rbc$ for the set of
$2^{Mb}$ grid points. In particular $\abs{\nu_k}\le\nu_{\max}$ for every $\nuv\in\mathcal G$.
The condition $\nu_{\max}-h_\nu\ge\max_k\abs{\mu_k}$ is what places the starting point $\muv$ inside the box for the optimization problem. In the following we will assume that $\nuv$ and $\muv$ are defined in the same vector space with $M_c=M$, however this could be generalized to the case where the $M_c\neq M$ and the operator pool used for the compressed Hamiltonian is different from that of the original one.  

The Hamiltonian $H(\muv)$ (hereafter $H$) is fixed and classically known, and we assume an $\lb\alpha_H,a_H,\epsilon_H/(2 t_\mathrm{max})\rb$ block encoding $U_H$ of it. 
The compressed Hamiltonian is not fixed, however: the optimization must evaluate the objective in superposition over candidates $\nuv$. We therefore require a $\nuv$-controlled block encoding

\begin{equation}\label{eq:controlledHc}
    U_{\Hc}\;=\;\sum_{\nuv\in\mathcal{G}}\ketbra{\nuv}{\nuv}\otimes U_{\Hc(\nuv)},
    \qquad U_{\Hc(\nuv)} \text{ an } \lb\alpha_{\Hc},a_{\Hc},\epsilon_H/(2t_{\mathrm{max}})\rb \text{ block encoding of } \Hc(\nuv),
\end{equation}
with a normalization $\alpha_{\Hc}\ge\max_{\nuv\in\mathcal G}\lambda(\nuv)=M\nu_{\max}$ and where $\mathcal{G}$ is the parameter grid of Eq.~\eqref{eq:grid}.

\subsection{Overlap Experiments}
We could consider many forms of experiments to measure the quality of the Hamiltonian.  One could aim to match a set of expectation values returned by a quantum simulation of the form 
$\lbc \lb {\rm Tr}\lb\rho_j\, e^{i\Hc(\nuv)t_i}\, O_j\, e^{-i\Hc(\nuv)t_i}\rb
 - {\rm Tr}\lb\rho_j\, e^{iH(\muv)t_i}\, O_j\, e^{-iH(\muv)t_i}\rb \rb^2 \rbc_{i,j}$.  Alternatively, we could consider the inner product between evolutions on different states.  However, here we focus on overlap experiments, which we then use to estimate the log-likelihood.
This form of an experiment is inspired by the Loschmidt-echo and has been used widely in quantum Hamiltonian learning~\cite{Gorin2006LoschmidtReview, Wiebe2014HamCert}: we fix a set of training states $\{\ket{\psi_j}\}_{j=0}^{N_\psi-1}\subset\CC^{N}$, with $N=2^n$ the dimension of the system Hilbert space, and evolution times $\{t_i\}_{i=0}^{N_t-1}\subset(0,t_{\max}]$, and then evolve forward under $\Hc(\nuv)$ and backward under $H(\muv)$ to produce the amplitude and the associated likelihood
\begin{align}
    A_{i,j}(\nuv) &:= \bra{\psi_j}\,e^{iH(\muv)t_i}\,e^{-i\Hc(\nuv)t_i}\,\ket{\psi_j}, \label{eq:amplitude}\\
    P_{i,j}(\nuv) &:= \abs{A_{i,j}(\nuv)}^{2}\;\in\;[0,1]. \label{eq:likelihood}
\end{align}
$P_{i,j}$ is the probability that the overlap experiment returns the system to $\ket{\psi_j}$. We write the mean log-likelihood as
\begin{equation}\label{eq:loglik}
    L(\nuv)\;:=\;\Ec_{i,j}\lbs \log P_{i,j}(\nuv)\rbs
    \;=\;\frac{1}{N_t N_\psi}\sum_{i=0}^{N_t-1}\sum_{j=0}^{N_\psi-1}\log P_{i,j}(\nuv)\,,
\end{equation}
with $N_t=2^{z_t}$ where $z_t \in \mathbb{N}$.
We focus on minimizing the magnitude of the log-likelihood gradient to allow us to learn even when the likelihood is small. The price for this is a slightly more complicated algorithm for estimating the gradient, and the fact that minimizing the gradient magnitude can lead to a local minimum of $L$.

As mentioned, our Hamiltonian Optimization Problem involves resolving the fundamental tension between the accuracy and computational simplicity.  As this is fundamentally a multi-objective optimization, it is easiest to do so by introducing a weight $\eta$ that balances the two goals.
We want to find a vector $\nuv$ that simultaneously (i) has a small one-norm $\lambda(\nuv)$ and (ii) optimizes the mean log-likelihood, i.e. $\nabla_{\nuv}L(\nuv)=0$.
\begin{prob}\label{prob:main}
Let $\mathcal{G}$ be the grid of Eq.~\eqref{eq:grid} and let $f_{\mathrm{qual}}(\nuv)\; \textrm{and} \; f_{\mathrm{cost}}(\nuv)$ be functions $f:\mathcal{G}\to\RR$ that represent the quality and computational complexity of simulating the Hamiltonian with parameters $\nuv$.  Let  $H(\muv)=\sum_{k=0}^{M-1}\mu_k U_k$ with $U_k$ Hermitian and unitary and $\mu_k\in\RR$, and let $\Hc(\nuv)=\sum_{k=0}^{M-1}\nu_kV_k$. Let $\{\ket{\psi_j}\}_{j=0}^{N_\psi-1}$ and $\{t_i\}_{i=0}^{N_t-1}$ be the training states and times, and let $L(\nuv)$ be the mean log-likelihood of Eq.~\eqref{eq:loglik}. For a parameter $\eta\in[0,\pi/2]$, minimize
\begin{equation}
\label{eq:Object_Fun_Def}
    f_{\mathrm{obj}}(\nuv)\;:=\;
    \cos^{2}\lb\eta\rb\,f_{\mathrm{qual}}(\nuv)
    \;+\;\sin^{2}\lb\eta\rb\,f_{\mathrm{cost}}(\nuv),
\end{equation}
where $f_{\mathrm{qual}}(\nuv):=\norm{\nabla_{\nuv}L(\nuv)}_2^{2}
    \quad\textrm{and }\;
    f_{\mathrm{cost}}(\nuv):=\norm{\nuv}_1^{2},$ 
    where we also restrict our search space to the region (or orthant) where $f_{\mathrm{cost}}(\nuv)$ is quadratic and kink-free. 
We also assume, more generally, that $f_{\mathrm{obj}}(\nuv)$ is strictly convex and quadratic in the search region near $\muv$. 
\end{prob}

Two properties motivate using the squared gradient norm of the log-likelihood as the quality term. First, $\nabla L=0$ means $\nuv$ sits at a stationary point of $L$. Second, the logarithm turns the product of per-experiment likelihoods into a sum, so $L$ and $\nabla L$ are averages over $(i,j)$, making optimization over large training sets tractable. As shown in App.~\ref{app:sq_der_LogLikel}, every term of $\nabla L$ is a ratio of overlaps of the type block-encoded in Lemmas~\ref{lemma:RobustExpectValue}, \ref{lem:InverseExpectValue} and Corollary~\ref{cor:DerivOverlapBE}. The quality term of Eq.~\eqref{eq:Object_Fun_Def}, i.e. the squared norm of the gradient of the log-likelihood, can be expressed as
\begin{align}
    f_{\mathrm{qual}}(\nuv)=\norm{\nabla_{\nuv}L(\nuv)}_2^{2} \nonumber
    &=\norm{\nabla_{\vec{\nu}}\,\mathbb{E}_{i,j}\log\lb\abs{
       \bra{\psi_j} e^{i H t_i}\, e^{-i H_\mathrm{c}(\vec{\nu}) t_i}\ket{\psi_j}}^2\rb}_2^2 \\
    &= \norm{\frac{1}{C}\lb \sum_{j=0}^{N_\psi -1}\sum_{i=0}^{N_t-1}
       \frac{\partial \log(P_{i,j})}{\partial \nu_0}, \cdots,
       \sum_{j=0}^{N_\psi -1}\sum_{i=0}^{N_t-1}
       \frac{\partial \log(P_{i,j})}{\partial \nu_{M-1}} \rb}_2^2 \\
    &=\frac{1}{C^2}\sum_{k=0}^{M-1}\lb\sum_{j=0}^{N_\psi -1}
       \sum_{i=0}^{N_t-1}\frac{\partial\log(P_{i,j})}{\partial \nu_k}\rb^{2},
\end{align}
where $C = N_\psi N_t$. We show in App.~\ref{app:sq_der_LogLikel} that the derivative of the log-likelihood is
\begin{align}\label{eq:DerivLogLikelihood}
    \frac{\partial}{\partial \nu_k } \log(P_{i,j})
    &= -\frac{it_i}{A_{ij}}\bra{\psi_j} e^{iHt_i}\int_0^1\, ds\, e^{-i\Hc (\vec{\nu})st_i}\,
       V_k\, e^{-i\Hc (\vec{\nu})(1-s)t_i} \,\ket{\psi_j} \nonumber\\
    &\phantom{=}\; +\frac{it_i}{A^\star_{ij}}\bra{\psi_j}\int_0^1\, ds\,
       e^{i\Hc (\vec{\nu})st_i}\, V_k\, e^{i\Hc (\vec{\nu})(1-s)t_i}\;
       e^{-iHt_i}\ket{\psi_j}\,,
\end{align}
where $\partial \Hc(\vec{\nu})/\partial\nu_k = V_k$. Since the parameters $\nu_k$ are real, the two terms of Eq.~\eqref{eq:DerivLogLikelihood} are complex conjugates of each other, so that
\begin{align}\label{eq:DerivLogLikelihood_Re}
    \frac{\partial}{\partial \nu_k } \log(P_{i,j})
    = 2\,\re\lbs \frac{1}{A_{ij}}\frac{\partial A_{ij}}{\partial \nu_k}\rbs ,
\end{align}
which is a real number.   Further, because the gradient depends on the ratio between $A_{ij}$ and its derivative, this objective function performs better in regions of low likelihood than optimizing $P_{i,j}$. 

\section{Block encoding of the objective function}\label{sec:objfun}

This work focuses on the implementation of a block encoding of an amplitude-encoded objective function:
\begin{align}\label{eq:Fdiag}
    F:=\sum_{\nuv} \frac{f_{\rm obj}(\nuv)}{2 f_{\max}}\,\ketbra{\nuv}{\nuv},
\end{align}
with the sum running over the whole discretized parameter grid, and with a normalization $\alpha_F\ge\|F\|$; here $\alpha_F=\alpha_{\rm obj}/(2f_{\max})$, where $f_{\max}$ is any upper bound
\begin{align}\label{eq:fmax}
    f_{\max}\;\ge\;\max_{\nuv \in \mathcal{G}} f_{\rm obj}(\nuv),
\end{align}
i.e., the maximum running over the discretized parameter grid.
Catli et al.~\cite{Catli2025_Optimization} state their optimization algorithm for a phase oracle ($O^{(\mathrm{p})}_{f}\ket{\nuv}=e^{i f_{\rm obj}(\nuv)/(2f_{\max})}\ket{\nuv}$), from which they first build a block encoding of $F$. In this work instead, we supply that block encoding of $F$ directly (see App.~\ref{app:Optim_with_F}), by building it constructively. 
 In App.~\ref{app:Optim_with_F}, it is proven that the bounds of Catli et al. hold also for the operator $F$ with $f_{\max}$ replaced by $\alpha_{\rm obj}\ge\max_{\mathcal G}f_{\rm obj}$.

We will then use this block encoding of $F$ in the Optimization algorithm described in Theorem~38~of~\cite{Catli2025_Optimization}. There we require the implementation of a friction Hamiltonian oracle, defined as:
\begin{defn}[Discretized Quantum Friction Hamiltonian]
    Let $\beta, m, t > 0$, let $f: \mathbb{R}^M \rightarrow [-f_{\max}, f_{\max}]$ and let $D_{\nu,j}^2$ denote the finite difference approximation of some fixed order to $\partial_{\nu,j}^2$ on $2^b$ grid points where $j \in \lbc 1,2, \dots, M \rbc$. Then we define the following time-dependent Hamiltonian on $Mb$ qubits:
    \begin{align}
        \Ht(t) &:= \underbrace{e^{-\beta t/m} \frac{1}{2m} \sum_{j=1}^{M} \identity_1 \otimes \identity_2 \otimes \cdots \otimes \identity_{j-1} \otimes D_{\nu,j}^2 \otimes \identity_{j+1} \otimes \cdots \otimes \identity_M}_{=: A_H(t)} + \underbrace{e^{\beta t/m} \sum_{\nuv} f(\nuv) \ketbra{\nuv}{\nuv}}_{=: B_H(t)}\\
        &=e^{-\beta t/m} \frac{1}{2m} \sum_{j=1}^{M}  \lb\bigotimes_{l=1}^{j-1} \identity_{l}\rb \otimes D_{\nu,j}^2 \otimes \lb\bigotimes_{l=j+1}^{M} \identity_{l}\rb +e^{\beta t/m} 2f_{\max} F\\
        &=e^{-\beta t/m} \frac{1}{2m} \sum_{j=1}^{M}  D_{\nu,j}^2  +e^{\beta t/m}  2f_{\max} F
    \end{align}
    Each of the $M$ discretized position variables is encoded in $b$ qubits and each can take on the following $2^b$ values: $\nu_{\max} - h_\nu, \nu_{\max} - 2h_\nu \dots, 0 , -h_\nu, \dots, - \nu_{\max}$, where $h_\nu$ denotes the grid spacing. 
    
    Further, we define
    \begin{align}
        \alpha_{A_H} &:= \max_{s \in [0,t]} \norm{A_H(s)}, \\
        \alpha_{B_H} &:= \max_{s \in [0,t]} \norm{B_H(s)}.
    \end{align}
\label{def:discretized_ham}
\end{defn}
To simplify notation, we use the same symbol $D_{\nu,j}^2$ for its extension to the whole parameter register,
\begin{equation}D_{\nu,j}^2\;\equiv\;\identity_1 \otimes \identity_2 \otimes \cdots \otimes \identity_{j-1} \otimes D_{\nu,j}^2 \otimes \identity_{j+1} \otimes \cdots \otimes \identity_{M}.
\end{equation}

\begin{figure}[t]
  \centering
  \includegraphics[width=\textwidth]{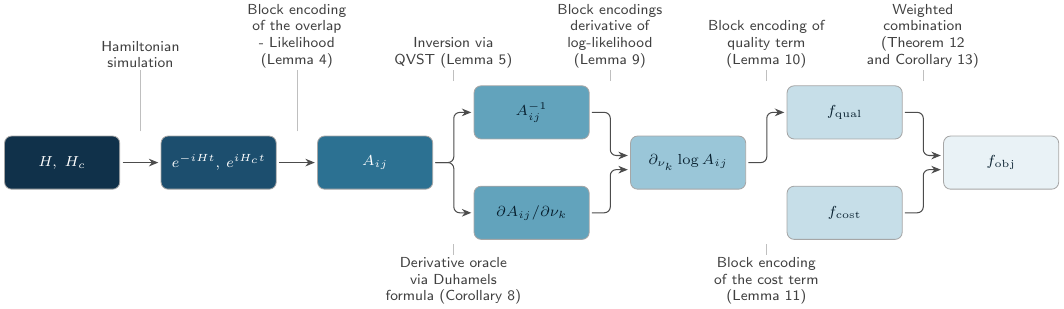}
  \caption{Nested chain of block encodings used to build the objective-function oracle.  Arrows point from inputs to the construction they enable; each is labeled with the lemma that justifies it.
  }\label{fig:bechain}
\end{figure}

Every ingredient below must consequently be implemented controlled on the $\ket{\nuv}$ register: in particular, $U_{\Hc}$ is a block encoding of $\Hc(\nuv)$ that reads $\nuv$ coherently, rather than a circuit compiled for one fixed parameter vector. To achieve this we first need to block encode the quality term
\begin{align}\label{eq:quality}
    f_{\rm qual}(\nuv)=\frac{1}{C^2}\sum_{k=0}^{M-1}\lb\sum_{i=0}^{N_t-1}\sum_{j=0}^{N_\psi-1}\frac{\partial\log(P_{i,j})}{\partial \nu_k}\rb^{2},
    \qquad C^2= N_\psi^2N_t^2 .
\end{align}
As shown in Eq.~\eqref{eq:DerivLogLikelihood_Re}, each term $\partial\log(P_{i,j})/\partial \nu_k$ is built from the product of two separate block encodings --- the block encoding of the inverse amplitude $A_{i,j}^{-1}$ multiplied by the derivative of the overlap $\partial A_{i,j}/\partial\nu_k$. The final expression $f_{\rm qual}$ (Eq.~\eqref{eq:quality}) is an equally weighted average of their squares, summed over the different states, training times and parameters. The overall hierarchy of required block encodings is shown in Fig.~\ref{fig:bechain}, starting from the block encodings of the Hamiltonian as the basic building blocks.

Three features of $f_{\rm qual}$ make it non-trivial to encode coherently, and the subsections below explain them one at a time. First, each contribution is an expectation value. We block encode $\bra{\psi_j}O\ket{\psi_j}$ directly (Sec.~\ref{sec:overlapamplitude}, Lemmas~\ref{lemma:expvalBE} and~\ref{lemma:RobustExpectValue}). Second, the logarithmic derivative is a ratio: by Eq.~\eqref{eq:DerivLogLikelihood_Re} it needs $1/A_{ij}$ and $1/A^\star_{ij}$. Hence, it needs a singular-value inversion whose degree is set by how close the overlap comes to zero anywhere on the grid (Sec.~\ref{subsec:inverse}, Lemma~\ref{lem:InverseExpectValue}). Third, it is a derivative of a time evolution whose generator does not commute with its own derivative, so it must be written as a Duhamel integral and discretized --- naively at the price of $m$ separate simulations, which we avoid by collecting the quadrature nodes into a single generator $\hat\theta\otimes\Hc$ (Sec.~\ref{subsec:derivative}, Lemmas~\ref{lem:IntegralBE} and Corollary~\ref{cor:DerivOverlapBE}). The last two subsections average and square these primitives into $f_{\rm qual}$ at a query count independent of $N_t$ and $N_\psi$ (Sec.~\ref{subsec:quality}), add the purely arithmetic cost term (Sec.~\ref{subsec:cost} and a zero-error version in App.~\ref{app:Exact_cost}), and assemble the block encoding of $F$ (Sec.~\ref{subsec:objective}). Each node of Fig.~\ref{fig:bechain} is labeled with the lemma that builds it, and each subsection below opens by naming the node it constructs and the node that consumes it.

\subsection{Block Encoding of Likelihood function}
\label{sec:overlapamplitude}

The quality of the approximation that a compressed Hamiltonian offers can be quantified by a matrix-valued function of the space of Hamiltonian parameters, evolution times, and input states.  This matrix is the overlap reported in Eq.~\eqref{eq:amplitude}.
In the following, we construct a block encoding of $A_{ij}$ by combining the block encodings of state preparation of $\ket{\psi_j}$, simulation under $H$, simulation under $\Hc$, and the expectation value. For brevity, we will also frequently drop the explicit dependence on $\nuv$, and we will leave implicit also the controlled nature of the block encodings used, which is directly inherited through the use of the controlled block encoding of $H_c$, $U_{H_c}$ defined in Eq.~\eqref{eq:controlledHc}.  The state preparations required could, for example, be simple unitary state preparation, or could be exploiting alias sampling~\cite{Babbush2018Encoding}, or Grover-Rudolph~\cite{GroverRudolph2002} or other ground state preparation methods~\cite{Lin2020nearoptimalground} or a family of states obtained as an outcome of a quantum simulation routine~\cite{Grabarits2026_KrylovDynamics, Simon2024Liouv, low2018hamiltonian}.  

The standard route to block encode an expectation value of an observable $O$ with respect to a state $\ket\psi$ is through the Hadamard test, which returns $(1+\re\bra{\psi}O\ket{\psi})/2$, used inside an amplitude estimation algorithm such as~\cite{Brassard2002}: the real and imaginary parts must be estimated separately, and the offset $1/2$ has to be removed before the value can be used as a block encoding. Removing it costs a further linear combination of unitaries, which doubles the sub-normalization --- and since the sub-normalization multiplies the effective condition number of any subsequent inversion, 
increasing the computational cost.
This is especially true when the overlap value is small. 
Instead, we build a block encoding $\bra{\psi}O\ket{\psi}$ directly using a block encoding of the state vector itself, as shown in Lemma 5 of~\cite{rall2020quantum}.  We will then feed this block encoding through the remainder of our algorithm to remove the costs of estimating small expectation values.

Throughout, the \emph{Hamiltonian register} is the $n$-qubit register, of dimension $N=2^n$, on which $H$ and $\Hc(\nuv)$ act and on which the training states $\ket{\psi_j}$ are prepared; it is distinct from the $Mb$-qubit parameter register of Eq.~\eqref{eq:paramregister}, which holds $\ket{\nuv}$. We say that $U_s$ is an $(\alpha,a,\epsilon)$ block encoding of a scalar $s\in\CC$ if it is an
$(\alpha,a,\epsilon)$ block encoding, in the sense of Definition~\ref{def:BEstandardForm}, of the
$n$-qubit operator $s \, \ketbra{0}{0}^{\otimes n}$,
\begin{equation}\label{eq:BE_of_scalar}
  \norm{s\,\ketbra{0}{0}^{\otimes n}
  -\alpha\lb\bra{0}^{\otimes a}\otimes\identity\rb U_s\lb\ket{0}^{\otimes a}\otimes\identity\rb}\le\epsilon ,
\end{equation}
where $\identity$ acts on the $n$-qubit Hamiltonian register, which is shared by all factors of a
product and is not counted in $a$. Inside norms we write $s$ for $s\,\ketbra{0}{0}^{\otimes n}$.
In particular $\abs{s-\alpha\bra{0}^{\otimes a}\bra{0}^{\otimes n}U_s\ket{0}^{\otimes a}\ket{0}^{\otimes n}}\le\epsilon$,
so $U_s$ is also an $(\alpha,a+n,\epsilon)$ block encoding of the number $s$; similarly we can also define a block encoding of a state preparation as a unitary $U_\psi$ which block encodes the state inside a matrix, by exploiting a state preparation algorithm such as those reported in~\cite{GroverRudolph2002, Low2018a, Fomichev2024_stateprep}.

\begin{lemma}[Block encoding of an expectation value without amplitude estimation]\label{lemma:expvalBE}
Let $\ket{\psi}\in\CC^{N}$ be a normalized state, let $U_\psi$ be an $\lb\alpha_\psi,a_\psi,\epsilon_\psi\rb$ block encoding of $\ketbra{\psi}{0}\in\CC^{N\times N}$ with $\alpha_\psi\ge1$, and let $U_O$ be an $\lb\alpha_O,a_O,\epsilon_O\rb$ block encoding of $O\in\CC^{N\times N}$. Then a unitary $U_{\langle O \rangle}$ can be constructed such that block encodes $\bra{\psi}O\ket{\psi}$ with parameters
\begin{align}\label{eq:expvalBE_params}
    \lb \alpha_\psi^2\alpha_O,\;\; a_O+2a_\psi,\;\;
    \alpha_\psi^2\epsilon_O+2\alpha_\psi\alpha_O\epsilon_\psi \rb
\end{align}
 using one query each to $U_\psi$, $U_\psi^\dagger$ and $U_O$.

\end{lemma}

\begin{proof}
First, we consider how to implement a general $U_\psi$, which block-encodes the state within a unitary matrix, from the more standard oracle $\widetilde{U}_\psi \ket{0} = \ket{\psi}$. This can be done by constructing the block-encoding of the projector $\ketbra{0}{0} = \frac{1}{2} \lb \mathds{1} - R_0 \rb$, where $R_0:=I-2\lvert0\rangle\langle0\rvert^{\otimes n}$ is a reflection about $\ket{0}$, and then simply applying $\widetilde{U}_\psi$ to (the block-encoding of) $\ketbra{0}{0}$, resulting in 
\begin{equation}
    \ket{0}\bra{0}^{\otimes {a_\psi}}\otimes \widetilde{U}_\psi\ket{0}\bra{0}^{\otimes n}= \ket{0}\bra{0}^{\otimes {a_\psi}}\otimes \ket{\psi}\bra{0}^{\otimes n}.
\end{equation}

The block encoded matrices of $U_\psi^\dagger$, $U_O$ and $U_\psi$ are $\ket{0}\bra{\psi}$, $O$ and $\ket{\psi}\bra{0}$, whose product is
\begin{align}\label{eq:scalar_times_projector}
    \ket{0}\bra{\psi}\,O\,\ket{\psi}\bra{0}=\bra{\psi}O\ket{\psi}\;\ket{0}\bra{0},
\end{align}
so with respect to the projector $\ket{0}\bra{0}^{\otimes a_\psi }\otimes\ket{0}\bra{0}^{\otimes n}$ the encoded block is the number $\bra{\psi}O\ket{\psi}$ itself. Applying Lemma~\ref{lemma:disjointAncillaProduct} (our adapted version of Lemma~53 of~\cite{Gilyen2019}), whose norm condition holds because $\norm{\ketbra{0}{\psi}}=\norm{\ketbra{\psi}{0}}=1\le\alpha_\psi$, to the first two factors gives an $\lb\alpha_\psi\alpha_O,\,a_\psi+a_O,\,\alpha_\psi\epsilon_O+\alpha_O\epsilon_\psi\rb$ block encoding of $\ket{0}\bra{\psi}O$, and applying it again with the third factor gives normalization $\alpha_\psi^2\alpha_O$, ancilla count $a_O+2a_\psi$ and error
\begin{align}
    \alpha_\psi\alpha_O\,\epsilon_\psi
    +\alpha_\psi\lb\alpha_\psi\epsilon_O+\alpha_O\epsilon_\psi\rb
    =\alpha_\psi^2\epsilon_O+2\alpha_\psi\alpha_O\epsilon_\psi .
\end{align}
$$ \norm{\bra{\psi}O\ket{\psi}\ketbra{0}{0} - \alpha_\psi^2\alpha_O(\bra{0}^{\otimes (a_O+2a_\psi)}\otimes \identity)U_{\langle O\rangle}(\ket{0}^{\otimes (a_O+2a_\psi)}\otimes \identity)}\leq \alpha_\psi^2\epsilon_O+2\alpha_\psi\alpha_O\epsilon_\psi .$$

The factor $2$ multiplies $\epsilon_\psi$ because the state preparation is used twice and such errors are at most sub-additive from Box 4.1 of~\cite{nielsen2000quantum}, and $\epsilon_O$ carries $\alpha_\psi^2$ because both state-preparation normalizations multiply it. Note that for a state preparation with unit normalization and a single ancilla, $\alpha_\psi=1$ and $a_\psi=1$; the parameters in Eq.~\eqref{eq:expvalBE_params} become $\lb\alpha_O,\,a_O+2,\,\epsilon_O+2\alpha_O\epsilon_\psi\rb$.
\end{proof}

\begin{lemma}[Block encoding of the overlap amplitude]\label{lemma:RobustExpectValue}
Let $t_i\in(0,t_{\max}]$ and let $U_H$ and $U_{\Hc }$ be $\lb\alpha_H,a_H,\epsilon_H/(2t_{\max})\rb$ and $\lb\alpha_{\Hc },a_{\Hc },\epsilon_H/(2t_{\max})\rb$ block encodings of $H$ and $\Hc$ (this last one controlled as in Eq.~\eqref{eq:controlledHc} ), and let $U_{\psi_j}$ be an $\lb\alpha_{\psi_j},a_{\psi_j},\epsilon_{\psi_j}\rb$ block encoding of $\ketbra{\psi_j}{0}$, with $\ket{\psi_j}$ normalized.  
We also assume that $\epsilon_H \in \lb 0,1\rb $, $\alpha_{\psi_j}\geq1,\; \forall j$.
Then one can build, $U_{A_{ij}}$ an
\begin{align}
(\alpha_\textrm{expval},a_\mathrm{expval}, \epsilon_\textrm{expval}) =\lb\alpha_{\psi_j}^2,\;\; a_H+a_{\Hc }+2a_{\psi_j}+4,\;\;
2\alpha_{\psi_j}^2\epsilon_H+2\alpha_{\psi_j}\epsilon_{\psi_j}\rb
\end{align}
block encoding of $A_{ij}=\bra{\psi_j}e^{iHt_i}e^{-i\Hc(\nuv)t_i}\ket{\psi_j}$, using $O\lb\alpha_H\abs{t_i}+\log(1/\epsilon_H)\rb$ applications of $U_H$, $O\lb\alpha_{\Hc }\abs{t_i}+\log(1/\epsilon_H)\rb$ applications of $U_{\Hc }$, $O\lb\lb a_H+a_{\Hc }\rb\lbs\lb\alpha_H+\alpha_{\Hc }\rb\abs{t_i}+\log(1/\epsilon_H)\rbs\rb$ two-qubit gates on top of the cost of the state preparation, $a_H+a_{\Hc }+2a_{\psi_j}+4$ ancillary qubits, and one application each of $U_{\psi_j}$ and $U_{\psi_j}^\dagger$.
\end{lemma}
\begin{proof}

The proof follows directly by combining the robust Hamiltonian simulation in Corollary~62 and the product-of-block-encoded matrices in Lemma~53 of~\cite{Gilyen2019}. The cost is the number of calls to the Hamiltonian block-encoding oracles required to perform the two time evolutions, implement the state-preparation unitaries, and combine them as a product of block encodings.

Let's start from Lemma~53 of~\cite{Gilyen2019}
We use the following shorthands for simplicity:
\begin{align*}
  U_A \in BE_{\alpha,a}(A,\epsilon_A),   \qquad  U_B \in BE_{\beta,b}(B,\epsilon_B), \qquad U_{\psi_j}\in BE_{\gamma, c}(C, \epsilon_C) ,
\end{align*}
with $A=e^{iH t}$ and so $U_A = U_{Ht}$,  $B=e^{-i\Hc  (\vec{\nu})t}$ and so $U_B=U_{\Hc t}$.

So we want to implement the block encoding of $C^\dagger ABC$.

Basically we want to show that:
\begin{align}
    \norm{A_{ij}- \alpha_{\mathrm{expval}}(\bra{0}\otimes I)U_{A_{ij}}(\ket{0}\otimes I)} \leq \epsilon_{\mathrm{expval}}.
\end{align}

 We use Lemma~53 of~\cite{Gilyen2019} to show that when we block encode the product 
 $C^\dagger A BC$ (which corresponds to $U_{\psi_j}^\dagger e^{iHt}e^{-i\Hc  (\vec{\nu})t} U_{\psi_j}$) the error is upper-bounded by $\beta \gamma^2 \epsilon_A +\alpha \gamma^2 \epsilon_B +2 \alpha \beta \gamma \epsilon_C$.  So we get: 
\begin{align}\label{eq:start_proof_multi_products}
        &\Biggl|\Biggl| C^\dagger ABC-  \gamma ^2 \alpha \beta \lb\bra{0}^{\otimes (a+b+2c)} \otimes I\rb \lb I_{a,b} \otimes U_c^\dagger \rb \lb I_{b,c} \otimes U_A \rb \cdot \\
        &\cdot \lb I_{a,c} \otimes U_B \rb  \lb I_{a,b} \otimes U_{\psi_j}\rb \lb\ket{0}^{\otimes (a+b+2c)} \otimes I\rb\Biggr|\Biggr| \\
        &=\Biggl|\Biggl| C^\dagger ABC - \Biggl[\gamma \lb \bra{0}^{\otimes c} \otimes I \rb \lb I_{a,b} \otimes U_C^\dagger \rb \lb \ket{0}^{\otimes c} \otimes I\rb  
        \cdot \alpha  \lb \bra{0}^{\otimes a} \otimes I \rb \lb I_{b,c} \otimes U_A \rb \lb \ket{0}^{\otimes a} \otimes I\rb   \\
        &\cdot \beta \lb \bra{0}^{\otimes b} \otimes I \rb \lb I_{a,c} \otimes U_B \rb \lb \ket{0}^{\otimes b} \otimes I\rb 
        \otimes \gamma \lb \bra{0}^{\otimes c} \otimes I \rb \lb I_{a,b} \otimes U_{\psi_j}\rb \lb \ket{0}^{\otimes c} \otimes I\rb \Biggr  ]\Biggr|\Biggr| \\
\end{align}
Now we use the following shorthands:
\begin{align}\label{eq:shorthands_for_products}
    \widetilde{C} =  \gamma \lb \bra{0}^{\otimes c} \otimes I \rb \lb I_{a,b} \otimes U_{\psi_j}\rb \lb \ket{0}^{\otimes c} \otimes I\rb &  & \widetilde{C}^\dagger = \gamma \lb \bra{0}^{\otimes c} \otimes I \rb \lb I_{a,b} \otimes U_C^\dagger \rb \lb \ket{0}^{\otimes c} \otimes I\rb  \\
    \widetilde{A} =  \alpha  \lb \bra{0}^{\otimes a} \otimes I \rb \lb I_{b,c} \otimes U_A \rb \lb \ket{0}^{\otimes a} \otimes I\rb  & & \widetilde{B}= \beta \lb \bra{0}^{\otimes b} \otimes I \rb \lb I_{a,c} \otimes U_B \rb \lb \ket{0}^{\otimes b} \otimes I\rb .
\end{align}

Now using the equations~\eqref{eq:shorthands_for_products} and substituting them in Eq.~\eqref{eq:start_proof_multi_products} and calling:
\begin{align}
    C^\dagger A = A' \qquad \widetilde{C}^\dagger \widetilde{A} = \widetilde{A}' \qquad
    BC= B' \qquad \widetilde{B}\widetilde{C}= \widetilde{B}'
\end{align}
we obtain through the use of the triangle inequality and the sub-multiplicative property of the spectral norm
\begin{align}
    \norm{C^\dagger ABC- \widetilde{C}^\dagger\widetilde{A}\widetilde{B}\widetilde{C}} &=
    \norm{A'B'- \widetilde{A}'\widetilde{B}'}= \norm{A'B'-\widetilde{A}' B' +\widetilde{A}'B' -\widetilde{A}' \widetilde{B}'  }\\
    &=\norm{(A'-\widetilde{A}')B'- \widetilde{A}' (B'-\widetilde{B}')}\\
    &\leq \norm{A'-\widetilde{A}'}\norm{B'} +\norm{\widetilde{A}'} \norm{B'-\widetilde{B}'}
\end{align}
Now we consider the following
\begin{align}
    \norm{B'} =\norm{BC}\leq \norm{B}\norm{C}\leq \beta \gamma, \qquad
    \norm{A'} =\norm{C^\dagger A}\leq \norm{C^\dagger}\norm{A}\leq \gamma \alpha \\
    \norm{A'-\widetilde{A}'}= \norm{C^\dagger A - \widetilde{C}^\dagger \widetilde{A}} 
    \leq \alpha \epsilon_C +\gamma \epsilon_A \\ 
    \norm{B'-\widetilde{B}'}= \norm{BC - \widetilde{B} \widetilde{C}}
    \leq  \gamma \epsilon_B +\beta \epsilon_C 
\end{align}
Substituting these applications of the triangle inequality into the above equations
\begin{align*}
    &\Biggl|\Biggl| C^\dagger ABC-  \gamma ^* \alpha \beta \gamma \lb\bra{0}^{\otimes (a+b+2c)} \otimes I\rb \lb I_{a,b} \otimes U_c^\dagger \rb \lb I_{b,c} \otimes U_A \rb \cdot \\
        &\cdot \lb I_{a,c} \otimes U_B \rb  \lb I_{a,b} \otimes U_{\psi_j}\rb \lb\ket{0}^{\otimes (a+b+2c)} \otimes I\rb\Biggr|\Biggr| \\
    &\leq\lb\alpha \epsilon_C +\gamma \epsilon_A\rb\beta \gamma +\gamma \alpha \lb \gamma \epsilon_B +\beta \epsilon_C \rb \\
    &= \beta \gamma^2 \epsilon_A +\alpha \gamma^2 \epsilon_B + 2 \alpha \beta \gamma \epsilon_C\\
    &= \alpha_{\psi_j}^2 \epsilon_H +  \alpha_{\psi_j}^2 \epsilon_H +2 \alpha_{\psi_j} \epsilon_{\psi_j} = 2 \alpha_{\psi_j}^2 \epsilon_H +2 \alpha_{\psi_j} \epsilon_{\psi_j}
\end{align*}
where we have considered that $\epsilon_A=\epsilon_B=\epsilon_H$ (Corollary~62 of~\cite{Gilyen2019}, since $\epsilon_H/(2t_{\max})\le\epsilon_H/(2t_i)$), $\epsilon_C=\epsilon_{\psi_j}$, 
$\alpha=\beta =1 $ because they are time evolution unitaries and $\gamma=\alpha_{\psi_j}$. 
    \end{proof}

Here, the accumulated error grows linearly, rather than quadratically, with the number of factors of the product, in contrast to Corollary~55 of~\cite{Gilyen2019}. The reason is that we choose not to recycle the ancillary qubits used by the block encodings $U_H$ and $U_{\Hc }$; recycling them would save space at the cost of a less favorable time cost, and considering that the required number of qubits scales logarithmically with the number of terms in the Chebyshev expansion, we expect the number of qubits to be small.

Exchanging the roles of the two evolutions in the same construction --- block encoding $e^{i\Hc(\nuv)t_i}e^{-iHt_i}$ in place of $e^{iHt_i}e^{-i\Hc(\nuv)t_i}$ --- yields, with identical parameters and at identical cost, a block encoding $U_{A^\star_{ij}}$ of the conjugate amplitude:
\begin{align}\label{eq:conj_amplitude}
    A^\star_{ij}(\vec{\nu})=\bra{\psi_j}\,e^{i\Hc(\nuv)t_i}\,e^{-iHt_i}\,\ket{\psi_j} .
\end{align}
Both amplitudes are needed to compute the objective function, since Eq.~\eqref{eq:DerivLogLikelihood} contains $1/A_{ij}$ and $1/A^\star_{ij}$, but the cost is simply twice the cost of computing one of the two.

\subsection{Block encoding of the inverse of the overlap amplitude}\label{subsec:inverse}

The second ingredient we need is the pair of inverse amplitudes $A_{ij}^{-1}$ and $\lb A^\star_{ij}\rb^{-1}$ of Eq.~\eqref{eq:DerivLogLikelihood}. From here on we take the state preparation in Lemma~\ref{lemma:RobustExpectValue} such that $\alpha_{\mathrm{expval}}=\alpha_{\psi_j}^2=1$, e.g. $U_\psi=(I\otimes\widetilde U_\psi)\,U_{|0\rangle\langle0|}$ with $|0\rangle\langle0|=\tfrac12(I-R_0)$ and $U_{\ket{0}\bra{0}}:=(H\otimes \identity)(\ketbra00\otimes \identity - \ketbra11\otimes R_0)(H\otimes \identity)$,  so $a_\psi=1$  and the encoded block is $A_{ij}$ itself, without a normalization factor. We assume that the likelihood does not vanish on the parameter grid $\mathcal{G}$ and define
\begin{equation}\label{eq:kappa_val}
    \kappa := \max\lb 2,\; \frac{1}{\min_{i,j,\,\nuv\in\mathcal{G}}\abs{A_{ij}(\nuv)}}\rb ,
\end{equation}
so that
\begin{equation}\label{eq:kappa}
    \frac{1}{\kappa} \le \abs{A_{ij}(\nuv)} \le 1
    \qquad\text{for every pair } (i,j) \text{ and every } \nuv\in\mathcal{G} .
\end{equation}

The bound must hold on the whole grid, not only at the current iterate, because the QSVT phases are computed classically from $\kappa$ whereas the quantum circuit is applied controlled on the register $\ket{\nuv}$.
For the same reason, we must know an upper bound on $\kappa$ in advance to properly block-encode the inverse. The minimum in Eq.~\eqref{eq:kappa_val} is not needed: any a priori known $\kappa\ge2$ satisfying Eq.~\eqref{eq:kappa} can be used, at the price of a larger $\kappa$; the upper bound there always holds, and $\kappa\ge2$ is required by the polynomial approximation used below.

We invert with the quantum singular value transformation~\cite{Gilyen2019, Martyn2021_GrandUnification}, which applies an odd polynomial of degree $\Lambda$ to the encoded block using $\Lambda$ alternating calls to the block encoding and its inverse, interleaved with projector-controlled rotations $R(\phi) = e^{i \phi \lb 2\Pi_0 - \mathbb{I}\rb}$, where $\Pi_0$ is the projector onto $\ket{0}$ and acts as the identity on the control register $\ket{\nuv}$. For the block encoding $U_{A_{ij}}$ of Lemma~\ref{lemma:RobustExpectValue} the circuit is
\begin{align}\label{eq:QSVT_word}
    U_{\textrm{QSVT}} = R(\phi_\Lambda)\, U_{A_{ij}}\, R(\phi_{\Lambda-1})\, U_{A_{ij}}^\dagger \cdots R(\phi_2)\, U_{A_{ij}}^\dagger R(\phi_1)\, U_{A_{ij}} .
\end{align}
The $\Lambda$ phases are computed classically. The rotations $R(\phi)$ are implemented with one extra qubit; preparing it in $\ket{+}$ and projecting it back onto $\bra{+}$ turns the block $\Pi_0 U_{\textrm{QSVT}} \Pi_0$ into the real part of the polynomial, so that any real odd polynomial bounded by one on $[-1,1]$ can be implemented as in Corollary~18 of~\cite{Gilyen2019}. The transformation acts on the modulus and leaves the phase untouched.

Writing $A_{ij}=re^{i\vartheta}$ and taking $g\approx1/x$ this means
\begin{align}\label{eq:qsvt_odd}
    g\lb A_{ij}\rb &=e^{i\vartheta}g(r)\xrightarrow[\;g\approx1/x\;]{} \frac{e^{i\vartheta}}{r}=\frac{1}{re^{-i\vartheta}} = \lb A^\star_{ij}\rb^{-1}\\
    g\lb A^\star_{ij}\rb &=e^{-i\vartheta}g(r)\xrightarrow[\;g\approx1/x\;]{} \frac{e^{-i\vartheta}}{r}=\frac{1}{re^{i\vartheta}} = \lb A_{ij}\rb^{-1}\label{eq:qsvt_odd_conj}.
\end{align}
Both inverses have the same absolute values $1/\abs{A_{ij}}$ and the singular vectors fix the phase.

 Hence the circuit of Eq.~\eqref{eq:QSVT_word} gives $\,\lb A^\star_{ij}\rb^{-1}$, and $\,A_{ij}^{-1}$ is obtained by replacing $U_{A_{ij}}$ with $U_{A^\star_{ij}}$ while keeping the same phase sequence (equations~\eqref{eq:qsvt_odd}--\eqref{eq:qsvt_odd_conj}).

 The following lemma makes this precise.

\begin{lemma}[BE of $A_{ij}^{-1}$ through Corollary 69 of~\cite{Gilyen2019}]\label{lem:InverseExpectValue}
Let $U_{A^\star_{ij}}$ be the $\lb 1,\; a_H+a_{\Hc }+2a_{\psi_j}+4,\; \epsilon_{\mathrm{expval}}\rb$ block encoding of the conjugate amplitude $A^\star_{ij}$, which is the conjugate of $A_{ij}$ of Lemma~\ref{lemma:RobustExpectValue}, assuming $\alpha_\mathrm{expval}=1$.
Let $\kappa\ge2$ satisfy Eq.~\eqref{eq:kappa}, let $\epsilon_{\mathrm{inv}}\in(0,1)$, and let $\Lambda=\mathcal{O}\lb\kappa\log\lb\kappa/\epsilon_{\mathrm{inv}}\rb\rb$ be the degree of the odd polynomial given by Corollary~69 of~\cite{Gilyen2019} for $\delta=1/\kappa$ and $\epsilon=3\epsilon_{\mathrm{inv}}/(4\kappa)$.
Then we can build $U_{(A_{ij})^{-1}}$, an
\begin{align*}
    (\alpha_{\star} , a_{\star}, \epsilon_{\star} )
     = \lb \frac{4\kappa}{3},\;\; a_H+a_{\Hc } + 2 a_{\psi_j} +5,\;\;
    \epsilon_{\mathrm{inv}} + \frac{16}{3}\,\kappa \Lambda \sqrt{2\epsilon_H+2\epsilon_{\psi_j}}
    \rb
\end{align*}
block encoding of $A_{ij}^{-1}$ for any compatible choice of $\epsilon_{\rm inv}, \epsilon_H$ and $\epsilon_{\psi_j}$; using
\begin{align}\label{eq:alpha_qual_explicit}
    O \lb \Lambda \lb \alpha_H \abs{t_i} + \log(1/\epsilon_H) \rb \rb
    &\quad\text{applications of } U_H,\\
    O \lb \Lambda \lb \alpha_{\Hc } \abs{t_i} + \log(1/\epsilon_H) \rb \rb
    &\quad\text{applications of } U_{\Hc },
\end{align}
$2\Lambda$ applications of the state preparation $U_{\psi_j}$ or its inverse, and $a_H+a_{\Hc }+2 a_{\psi_j}+5$ ancillary qubits.
\end{lemma}

\begin{proof}

We first construct the polynomial following what is shown in~\cite{Gilyen2019, Martyn2021_GrandUnification, Childs2017LinearSystems}. 
Let $D_\kappa := \lbs -1,-1/\kappa\rbs\cup\lbs 1/\kappa,1\rbs$ be the domain which contains the singular values of $\abs{A_{ij}}$ and that has been set in Eq.~\eqref{eq:kappa}.
As explained before, QSVT allows us to implement an odd polynomial transformation  of the singular values of $A_{ij}$, 
specified by a classically computed phase sequence, which approximate $A_{ij}^{-1}$. 
The polynomial of Corollary~69 of~\cite{Gilyen2019}, which we use below, is defined constructively; an explicit representative of the same class is the truncated Chebyshev series of Lemmas~17--19 of~\cite{Childs2017LinearSystems}.

The polynomial construction above yields a rescaled (or normalized) polynomial that approximates the inverse on the chosen interval and is bounded by 1. 
We then define a real odd $\bar g$ with $\norm{\bar g}_{[-1,1]}\le1$ such that $g:=\alpha_\star\bar g$ is $\epsilon_{\mathrm{inv}}$-close to $1/x$ on $D_\kappa$, and the rescaling factor $\alpha_\star$ is then the normalization of the block encoding produced. Evaluating at $\abs{x}=1/\kappa$, where the bound must hold because the phases are fixed for the whole grid, any such pair obeys
\begin{equation}\label{eq:alpha_star_lb}
    \alpha_\star \;\ge\; \norm{g}_{[-1,1]} \;\ge\; \kappa-\epsilon_{\mathrm{inv}} ,
\end{equation}
so the normalization of any inversion of this kind is at least $\kappa$ up to the approximation error.
Corollary~69 of~\cite{Gilyen2019}, applied with $\delta=1/\kappa$, which is admissible since $\kappa\ge2$, provides for every $\epsilon\in(0,1/2]$ such a $\bar g$, of degree $\mathcal{O}\lb\kappa\log(1/\epsilon)\rb$, satisfying
\begin{equation}\label{eq:g_scaled}
    \abs{\bar g(x)-\frac{3}{4\kappa}\,\frac{1}{x}}\le\epsilon
    \qquad\text{on } D_\kappa ,
\end{equation}
Corollary~69 of~\cite{Gilyen2019} states this for $1/\kappa<\abs{x}\le1$; it extends to $\abs x=1/\kappa$ by continuity of $\bar g$.
The normalization is thus fixed by the function that the corollary approximates,
\begin{equation}\label{eq:alpha_star}
    \alpha_\star = \lb\frac{3}{4\kappa}\rb^{-1} = \frac{4\kappa}{3} ,
\end{equation}
within a factor $4/3$ of the bound~\eqref{eq:alpha_star_lb}.
The factor $3/4$ comes from the transition width $\delta/2$ used in the proof of
Corollary~69~of~\cite{Gilyen2019}: choosing it as $\eta\delta$ with $\eta\in(0,1/2]$ in Theorem~68
of~\cite{Gilyen2019} gives $\alpha_\star=\kappa/(1-\eta/2)$ at degree
$\mathcal{O}\lb(\kappa/\eta)\log(1/\epsilon)\rb$; see also (Sec.~III Bounding polynomials)~\cite{Sunderhauf2025} for a numerical comparison of the maxima of inversion polynomials.
More concretely, the factor $3/4$ is the headroom the block encoding construction needs to guarantee $\norm{\bar g}_{[-1,1]}\le1$ across the gap.
Choosing $\epsilon=\epsilon_{\mathrm{inv}}/\alpha_\star=3\epsilon_{\mathrm{inv}}/(4\kappa)$, which lies in $(0,1/2]$, then gives
\begin{align}\label{eq:Lambda_order_inverse}
    \Lambda = \mathcal{O}\lb \kappa\log\lb\kappa/\epsilon_{\mathrm{inv}}\rb\rb
\end{align}
for the degree of $\bar g$. Since $\bar g$ is real, odd, and bounded by one, we can implement it as is, with no further rescaling, and any other polynomial meeting the same specification can be used in its place, with $\Lambda$ its degree and $\alpha_\star$ its own normalization. Also the truncated Chebyshev expansion of~\cite{Childs2017LinearSystems} approximates $1/x$ directly and must then be divided by its maximum over $\lbs-1,1\rbs$, which the gap pushes up to $\Theta\lb\kappa\sqrt{\log(\kappa/\epsilon_{\mathrm{inv}})}\rb$ so that it would give a worse scaling.

To compute $A_{i,j}^{-1}$ we need, then, to compute $\bar g(A_{i,j}^\star)$ through the circuit specified in Eq.~\eqref{eq:QSVT_word}. The input block encoding for the QSVT will be provided by the block encoding obtained through the method explained in~Lemma~\ref{lemma:RobustExpectValue}. This is the scalar $ A^\star_{ij}$ (the conjugate of $A_{i,j}$), whose absolute value lies in $[1/\kappa,1]$: the lower bound follows from equations~\eqref{eq:kappa}, the upper bound from the fact that any block of a unitary has norm at most one; there is no need of the block encoding rescaling factor in this case because we have set $\alpha_\mathrm{expval}=1$.
This holds for the exact block; the block actually implemented by Lemma~\ref{lemma:RobustExpectValue} is only $\delta_A$-close to it. In other words, we get
\begin{align}\label{eq:delta_BE_exp}
    \delta_A=\norm{(\bra{0}\otimes I)U_{A_{ij}}(\ket{0}\otimes I)-A_{ij} } \; \leq \; \epsilon_{\mathrm{expval}}
=2\epsilon_H+2\epsilon_{\psi_j}.
\end{align}
 by using the definition of block encodings and substituting the results from Lemma~\ref{lemma:RobustExpectValue}.

Two errors have to be taken into account.
The first is the polynomial-approximation error: $g=\alpha_\star\bar g$ agrees with $1/x$ to within $\epsilon_{\mathrm{inv}}$ on $D_\kappa$ by Eq.~\eqref{eq:g_scaled}, but the polynomial actually applied is $\bar g$, so the deviation obtained is $\epsilon_{\mathrm{inv}}/\alpha_\star$. The second error comes from the block encoding fed to the transformation being itself approximate, i.e. the error reported in equation~\eqref{eq:delta_BE_exp}.

We start by defining the total error for the given assignment.  Although the quantity at hand is a scalar, we use the language of block encoding below because we will construct the expectation values through the block encoding of a constant.
\begin{align}\label{eq:epsilon_star_intermediate}
\epsilon_\star &= \norm{{A_{i,j}}^{-1} - \alpha_\star \brai {U}_{{(A_{i,j}^{-1}})} \keti } \\
&= \abs{A_{ij}^{-1} - \alpha_\star \, (\bra{0}\otimes \identity) \lb U^\Lambda_{\mathrm{QSVT}} (U_{A_{i,j}^\star})\rb (\ket{0}\otimes \identity)}
\end{align}
where $U^\Lambda_\mathrm{QSVT}(\UAsij)$ is the circuit of Eq.~\eqref{eq:QSVT_word} with $U_{A_{ij}}$ replaced by $\UAsij=U_{A_{ij}}^\dagger$ and with the $\Lambda$ phases that implement $\bar g$.

Now, to simplify the notation, we call 
\begin{equation}A_{i,j}^{-1} :=h(A), \qquad \brai (U_\mathrm{QSVT}(\UAsij )) \keti := \tilde{h}(\tilde A^\star),\end{equation} where $h$ is the exact inversion, $A$ is the exact scalar value of the overlap as in equation~\eqref{eq:amplitude}, $\tilde A^\star$ is the scalar actually encoded by $\UAsij$, as defined in equation~\eqref{eq:BE_of_scalar}, and $\tilde h$ is the singular value transformation by $\bar g$, i.e. $\tilde h\lb re^{i\vartheta}\rb=e^{i\vartheta}\bar g(r)$.
Now, since we do also have an error in estimating
$A^\star_{ij}=A^\star$ and $A_{ij}=A$ we define this error to be $\epsilon_\mathrm{expval}= \epsilon_A$.
We also recall the assumption that $\alpha_\mathrm{expval}=\alpha_A=1$.

Throughout this proof we use the following convention for block encodings.
Let $X$ be an ideal operator on $s$ qubits and let $U_X$ be an $(\alpha_X, a_X, \epsilon_X)$-block-encoding of $X$ (Definition~\ref{def:BEstandardForm}).
We denote by $\tilde X$ the block-encoded version of $X$, that is, the operator that $U_X$ actually encodes:
\begin{align}\label{eq:tilde-convention}
  \tilde X
  := (\bra{0}^{\otimes a_X} \otimes \identity) U_X (\ket{0}^{\otimes a_X} \otimes \identity), && \norm{X-\alpha_X \tilde{X}}\leq \epsilon_X
\end{align}
where $\identity$ is the identity on the $s$ system qubits.

Here we apply this convention to the block encoding of the scalar $A = A_{ij}$, with $U_A = U_{A_{ij}}$ (where of course $U_{A^\star}:=U_{A_{ij}}^\dagger$) the block encoding of Lemma~\ref{lemma:RobustExpectValue}, $\alpha_A = \alpha_{\mathrm{expval}}=1$ and $\epsilon_A = \epsilon_{\mathrm{expval}}$, in other words we have that $\norm{A_{ij}-\tilde{A}_{ij} } =\norm{A - \tilde A}\leq \epsilon_{\mathrm{expval}} $ and $\norm{A^\star_{ij}-\tilde{A}^\star_{ij} } =\norm{A^\star - \tilde A^\star}\leq \epsilon_{\mathrm{expval}} $.

Based on this, we can write the total error for the block encoding of the inverse and upper-bound it, using the analyst trick and the triangle inequality:
\begin{align}
\epsilon_\star &=\norm{h(A)- \alpha_\star \tilde{h}(\tilde A^\star)} \\
&= \norm{h(A) - \alpha_\star \tilde h(A^\star) +\alpha_\star \tilde h(A^\star) - \alpha_\star \tilde{h}(\tilde A^\star) }\\
&\leq \underbrace{\norm{h(A) - \alpha_\star \tilde h(A^\star) }}_{\leq \epsilon_{inv}} + \alpha_\star \underbrace{\norm{\tilde h(A^\star) -\tilde h(\tilde A^\star)}}_{\leq \epsilon_{BE}}\label{eq:subeq:triangle_in_eps_star}
\end{align}
where the first error comes from the polynomial approximation and the second from the block-encoding error of $A^\star$, which propagates through the QSVT-implemented polynomial.
For the first, writing $A=re^{i\vartheta}$ we have $\alpha_\star\tilde h(A^\star)=e^{-i\vartheta}g(r)$ and $r\in\lbs1/\kappa,1\rbs\subset D_\kappa$ by Eq.~\eqref{eq:kappa}, so that $\norm{h(A)-\alpha_\star\tilde h(A^\star)}=\abs{1/r-g(r)}\le\epsilon_{\mathrm{inv}}$.
Lemma~22 of~\cite{Gilyen2019} gives us a way of upper bounding the second error
$\norm{\tilde h(A^\star) -\tilde h(\tilde A^\star)} \leq\epsilon_{BE}$,
because it tells us that applying the same $\Lambda-$degree polynomial to two $\epsilon_\mathrm{expval}$close inputs, see equation~\eqref{eq:delta_BE_exp}, will cause the norm of the difference of the two polynomial transformations to be at most $4\Lambda \sqrt{\epsilon_\mathrm{expval}}$; the lemma applies to the two complex polynomials $P$ and $P^\star$ with $\bar g=(P+P^\star)/2$ of Corollary~18 of~\cite{Gilyen2019}, and hence to $\bar g$ and to $\tilde h$ by the triangle inequality (for the relation with their symbols see Table~\ref{tab:sym_chain}). In other words
\begin{equation}
    \epsilon_{\mathrm{BE}} \leq 4\Lambda\sqrt{\epsilon_\mathrm{expval}}.
\end{equation}
Substituting the previous equation into Eq.~\eqref{eq:subeq:triangle_in_eps_star} leads to
\begin{align}
    \epsilon_\star &\leq { \epsilon_{\mathrm{inv}} + 4\alpha_\star \Lambda\sqrt{\epsilon_\mathrm{expval}}},
\end{align}
and since $\alpha_\star= 4\kappa/3$ and, according to Lemma~\ref{lemma:RobustExpectValue}, $\epsilon_\mathrm{expval}= 2\alpha_{\psi_j}^2\epsilon_H+2\alpha_{\psi_j}\epsilon_{\psi_j}=2\epsilon_H+2\epsilon_{\psi_j}$ (as $\alpha_{\psi_j}^2=\alpha_\mathrm{expval}=1$),
then we have that
\begin{align}
    \epsilon_\star &\leq \epsilon_{\mathrm{inv}} + \frac{16}{3}\,\kappa \Lambda \sqrt{2\epsilon_H+2\epsilon_{\psi_j}}.
\end{align}

The cost of every single call to $U_{A^\star_{ij}}$ is equivalent to the cost of calling $U_{A_{ij}}$.  Thus the number of queries needed to these oracles is given by Lemma~\ref{lemma:RobustExpectValue}, the $\Lambda$ calls to it require $O\lb \Lambda \alpha_H \abs{t_i}+ \Lambda \log(1/\epsilon_H)\rb$ applications of $U_H$, $O\lb \Lambda \alpha_{\Hc } \abs{t_i}+ \Lambda \log(1/\epsilon_H)\rb$ applications of $U_{\Hc }$, and $2\Lambda$ applications of the state preparation unitary $U_{\psi_j}$.


The ancilla register is the one of Lemma~\ref{lemma:RobustExpectValue} plus a single qubit used to implement the projector-controlled phase shifts and select the sign of $\pm\Phi$, so $a_\star=a_H+a_{\Hc }+2a_{\psi_j}+5$.

\end{proof}

This scaling could be partially improved by exploiting new techniques such as~\cite{Berry_2026_transducers}; however, due to the complexity of this approach and the fact that such an improvement would only marginally affect the overall scaling of this protocol, we leave it for future implementations.

\subsection{Derivative oracle via Duhamel's formula}\label{subsec:derivative}

Each inverse from the previous section has to be multiplied by the derivative of the amplitude it was not built from,
\begin{align}\label{eq:pairing}
    \frac{\partial\log P_{i,j}}{\partial\nu_k}
    =\underbrace{\frac{1}{A_{ij}}\frac{\partial A_{ij}}{\partial\nu_k}}
      _{g(A^\star_{ij})\,\times\,\partial_{\nu_k}A_{ij}}
    \;+\;
    \underbrace{\frac{1}{A^\star_{ij}}\frac{\partial A^\star_{ij}}{\partial\nu_k}}
      _{g(A_{ij})\,\times\,\partial_{\nu_k}A^\star_{ij}} .
\end{align}
The sum can then be implemented using LCU to sum the scalar block encodings.
For the remainder of this subsection we work with $U_{A^\star_{ij}}$, whose transform is $A_{ij}^{-1}$; the conjugate branch is identical throughout and will be used in Section~\ref{subsec:quality}. 

The next step for the derivation of the squared derivative of the Log-likelihood (see App.~\ref{app:sq_der_LogLikel}) is to block then encode the derivative of the matrix exponentials present in the expansion $
    \frac{\partial A_{ij}}{\partial \nu_k} $.
Only the compressed evolution depends on $\nuv$, and $\partial\Hc/\partial\nu_k=V_k$, where $V_k$ is unitary. Duhamel's formula gives the partial derivative with respect to the $k^{\rm th}$ parameter reads
\begin{align}\label{eq:Duhamel}
  \frac{\partial e^{-i\Hc t}}{\partial\nu_k}
  = -i\int_0^{t}e^{-i\Hc(t-\sigma)}V_ke^{-i\Hc\sigma}\,d\sigma
  = -it\int_0^{1}e^{-i\Hc(1-s)t}V_ke^{-i\Hc st}\,ds ,
\end{align}
so that, with the definition of $A_{ij}$ in Eq.~\eqref{eq:amplitude},
\begin{align}\label{eq:DerivOverlap}
  \frac{\partial A_{i,j}}{\partial\nu_k}
  = -it_i\bra{\psi_j}e^{iHt_i}\lbs\int_0^{1}e^{-i\Hc(1-s)t_i}V_ke^{-i\Hc st_i}\,ds\rbs\ket{\psi_j}.
\end{align}
Differentiating the conjugate amplitude $A^\star_{ij}$ of Eq.~\eqref{eq:conj_amplitude} returns the complex conjugate of Eq.~\eqref{eq:DerivOverlap}, with the integral on the left and every exponent reversed. Both are needed, one for each term of Eq.~\eqref{eq:DerivLogLikelihood} and of Eq.~\eqref{eq:pairing}. We work out the special case of Eq.~\eqref{eq:DerivOverlap} below, and the conjugate case follows by conjugating every exponent, at the same computational cost.
Then for brevity, if we define $f(s)=e^{A(1-s)}V_ke^{As}$ with $A=-i\Hc t_i$, we can then
discretize the integral via the midpoint rule using the analyticity of $f(s)$:
\begin{align}
\label{eq:midpoint}
  \norm{\int_0^{1}f(s)\,ds-\frac{1}{m}\sum_{l=1}^{m}A_l}\le\epsilon_{\mathrm{Riem}},
  \qquad
  A_l:=e^{-i\Hc(1-\theta_l)t_i}\,V_k\,e^{-i\Hc\theta_lt_i},
  \qquad \theta_l:=\frac{2l-1}{2m}.
\end{align}
 Each differentiation brings down one factor of $A$ from either exponential, so $\norm{f''}\le4\norm{\Hc t_i}^2$, and the composite midpoint bound 
 
\begin{equation}\label{eq:upperbound_Riem_rest}
  \norm{\int_0^1f(s)\,ds-\frac{1}{m}\sum_{l=1}^{m}A_l}
  \le\frac{\max_s\norm{f''(s)}}{24m^2}
  \le\frac{\alpha_{\Hc}^2t_{\max}^2}{6m^2}
  \le\epsilon_\mathrm{Riem},
\end{equation}
from which we  get
\begin{align}
\label{eq:m_choice}
  m\;\ge\;\frac{\alpha_{\Hc}\,t_{\max}}{\sqrt{6\,\epsilon_{\mathrm{Riem}}}} .
\end{align}
We take $m=2^p$ with $p=\lceil\log_2\lb\alpha_{\Hc}t_{\max}/\sqrt{6\epsilon_{\mathrm{Riem}}}\rb\rceil$, but the result can be generalized to any value of $m$ for a worse scaling~\cite{Shukla_2024_State_prep, Babbush2018Encoding}. Each $A_l$ is a product of three unitaries and the weights $1/m$ are equal, so the sum in Eq.~\eqref{eq:midpoint} is a linear combination of unitaries with $\sum_l\abs{c_l}=1$. We use the following notation: $U_{\mathrm{PREP}}$ for the state preparation returning the equal superposition on $\log m$ qubits, $U_{\mathrm{SEL}}=\sum_{l}\ket{l}\bra{l}\otimes U_{A_l}$ for the select oracle, and $O_k$ for the oracle implementing $V_k$. As everywhere in this section, $U_{\Hc}$ reads $\nuv$ coherently; in addition, $O_k$ has to be controlled on the index $k$, since the sum defining $f_{\rm qual}$ in Eq.~\eqref{eq:quality} ranges over $k$.

\begin{lemma}[Integral Discretization Bounds]\label{lem:IntegralBE}
Let $t_i \in \RR_{>0}$ and
$t_i \leq t_{\max}$, 
$\epsilon_{\mathrm{Riem}} >0$ and $m=2^p$ 
satisfy Eq.~\eqref{eq:m_choice}. Let $U_{\Hc }$ be an 
$\lb \alpha_{\Hc },a_{\Hc },\epsilon_H/(2t_{\max}) \rb$ block encoding of $\Hc$ with $\norm{H_c}\leq \alpha_{H_c}$, let $O_k$ be a 
$\lb 1,a_{V},\epsilon_{V}\rb$ block encoding of $V_k$ with $\norm{V_k}= 1$,
and set $n_\theta:=\lceil \log_2 \lb 8 \alpha_{\Hc }t_{\max}/\epsilon_H\rb\rceil$, with $\epsilon_H\in(0,2/3)$. A unitary $U_{\rm int}$ can then be constructed that yields a
\begin{align}
    (1, a_\mathrm{int}, \epsilon_\mathrm{int}) = \lb 1,\;\; \log m + 3a_{\Hc } + a_V + 8 + n_\theta,
    \epsilon_\mathrm{Riem} + 4\epsilon_H + \epsilon_{V} \rb
\end{align}
block encoding of 
\begin{equation}\label{eq:Integral_for_Duhamel}
   \int_0^{1} e^{-i\Hc(1-s)t_i} V_k e^{-i\Hc st_i}\,ds
\end{equation}
using 
$$O\lb \alpha_{\Hc }t_i + \log(1/\epsilon_H) \rb$$ queries to $U_{\Hc }$, 
one query to $O_k$, and two applications of $U_{\mathrm{PREP}}=H^{\otimes p}$.
\end{lemma}

\begin{proof}
Because of Eq.~\eqref{eq:midpoint} 
we want to build a block encoding of 
$\frac1m\sum_{l=1}^m A_l$ 
within error $\epsilon_\mathrm{Riem}$, 
where all weights are $1/m$, we can build the block encoding as
$U_{\mathrm{PREP}}^\dagger U_{\mathrm{SEL}}U_{\mathrm{PREP}}$ with normalization $\sum_l\abs{1/m}=1$ and $\log m$ ancillas and where 
we define
\begin{align}
    A_l = e^{-i\Hc t_i}\;e^{+i\Hc\theta_l t_i}\;V_k\;e^{-i\Hc\theta_l t_i}.
\end{align}
The SELCT oracle reduces to one uncontrolled evolution for the fixed time $t_i$, one call to $O_k$ (BE of $V_k$), and two $l$-controlled evolutions for the times $\pm\theta_lt_i$; only the latter two see the index register.
Compiling the $m$ evolutions separately would cost $m$ simulations. Instead we collect the times into a clock control state on a register that we call the clock register:
\begin{align}\label{eq:HatTheta-Op}
    \hat\theta:=\sum_{l=1}^{m}\theta_l\,\ketbra{l}{l},
\end{align}
as was done in~\cite{low2018hamiltonian}, so that all controlled evolutions are generated by the single operator $\hat\theta\otimes\Hc$,
\begin{align}\label{eq:controlled_evolution}
    e^{\pm i\lb\hat\theta\otimes\Hc\rb t_i}
    = \sum_{l=1}^{m}\ketbra{l}{l}\otimes e^{\pm i\Hc\theta_lt_i}.
\end{align}

 The value $\theta_l=(2l-1)/2m$ is a $(p+1)$-bit number read straight off the index register because $m=2^p$.  This implies that $\hat\theta$ is represented exactly and further its spectrum lies in $(0,1)$, so it is not unitary and must be block encoded. $\theta_l \in \lbs 1/(2m), 3/(2m),\cdots , (2m-1)/(2m) \rbs$.
Encoding a diagonal operator amounts to writing its entries into an amplitude conditioned on the index. To achieve this and implement the $\hat\theta$ operator of equation~\eqref{eq:HatTheta-Op}, we compute $y_l=\arccos(\theta_l)$ into an $n_\theta$-bit scratch register, apply the rotation $\ket{y}\ket{0}\mapsto\ket{y}\lb\cos y\ket{0}+\sin y\ket{1}\rb$ on one ancilla controlled on it, and uncompute the scratch. 
This yields $\ket{l}\lb\theta_l\ket{0}+\sqrt{1-\theta_l^{2}}\ket{1}\rb$, i.e. a unitary $U_{\hat\theta}$ with $\lb \identity \otimes\bra{0}\rb U_{\hat\theta}\lb \identity \otimes\ket{0}\rb=\hat\theta$, a $\lb1,1,\epsilon_{\hat\theta}\rb$ block encoding whose single ancilla is the rotation qubit.

Our goal is to implement the block encoding of the integral as:
\begin{equation}
        U_{\mathrm{int}}\label{eq:IntBE-Uint}
    := \lb U_{\mathrm{PREP}}^\dagger \otimes \identity \rb U_{\mathrm{SEL}} \lb U_{\mathrm{PREP}} \otimes \identity \rb .
\end{equation}
So we start by defining $U_{\rm PREP}$ and the clock register. 
 The $p$ index qubits of the LCU form the clock register, where $\ket{l}$ is the binary encoding of $ l-1$. 
  $U_{\mathrm{PREP}}$ acts only on the clock register and loads the LCU weights $c_l = 1/m$ for $m$ an integer power of $2$:
  \begin{equation}\label{eq:IntBE-prep}
    U_{\mathrm{PREP}} \ket{0}^{\otimes p}
    = H^{\otimes p} \ket{0}^{\otimes p}
    = \frac{1}{\sqrt{m}} \sum_{l=1}^{m} \ket{l}
    =: \ket{u} .
  \end{equation}

  Next, let us describe the construction of the SELECT operation.  We will do so by introducing first
  the operators $G:= \hat\theta \otimes \Hc$, which are evolutions controlled by the clock and generated by a single Hamiltonian, and are used to define the clock-controlled evolutions that appear in our construction.  We define these clock controlled operator as $C_{\pm}$ which is given below
  \begin{equation}\label{eq:controlled_evolution_l}
    C_\pm
    := e^{\pm i G t_i}
    = \sum_{l=1}^{m} \ketbra{l}{l} \otimes e^{\pm i\Hc\theta_l t_i},
    \qquad
    E := e^{-i\Hc t_i}.
  \end{equation}

  So, using these shorthands,  the \textbf{ideal} select operator (which aims to block encode the exact integral rather than a Riemann-like sum), acting on the clock and Hamiltonian register, is
  \begin{equation}\label{eq:IntBE-select}
    S
    := \lb \identity \otimes E \rb C_+ \lb \identity \otimes V_k \rb C_-
    = \sum_{l=1}^{m} \ketbra{l}{l} \otimes A_l .
  \end{equation}

  Projecting  $S$ onto the subspace in which the clock is in $\ket{u}$, we obtain an \textbf{ideal} operator on the Hamiltonian register alone, which is equal to the midpoint sum,
  \begin{equation}\label{eq:IntBE-LCU}
    \bra{u} S \ket{u}
    = \frac{1}{m} \sum_{l,l'=1}^{m} \lb \bra{l} \otimes \identity \rb S \lb \ket{l'} \otimes \identity \rb
    = \frac{1}{m} \sum_{l=1}^{m} A_l .
  \end{equation}

We want to implement a  circuit $U_{\mathrm{SEL}}$ which is an approximate block encoding of $S$ (ancillas projected onto $\ket{0}$), and use it to implement  $U_{\mathrm{int}}$ a $\epsilon_{int}$ approximate block encoding of $\bra{u} S \ket{u}$ (ancillas and clock projected onto $\ket{0}$).

  The circuit reads the clock only through $U_{\hat\theta}$, which uses it as a control: if we assume that  $\arccos \lb \theta_l \rb\in  \lbs 0, \pi/2\rbs $, then  it computes $\tilde y_l \approx \arccos\theta_l$ into a separate $n_\theta$-qubit scratch register, rotates a separate ancilla, and uncomputes the scratch,
  \begin{equation}\label{eq:IntBE-Utheta}
    U_{\hat\theta} \colon
    \ket{l}\ket{0}^{\otimes n_\theta}\ket{0}
    \mapsto
    \ket{l}\ket{0}^{\otimes n_\theta}
    \lb \cos\tilde y_l \ket{0} + \sin\tilde y_l \ket{1} \rb .
  \end{equation}

    Projecting the rotation ancilla onto $\ket{0}$ on both sides of $U_{\hat\theta}$, with the scratch register starting and ending in $\ket{0}$, we obtain an operator $\widetilde{\Theta}$ on the clock alone, with $\norm{\hat\theta - \widetilde{\Theta}} \le \epsilon_{\hat\theta}$ (bounded in Eq.~\eqref{eq:theta_err}).
  Hence $U_{\hat\theta}$ is a $(1, 1, \epsilon_{\hat\theta})$ block encoding of $\hat\theta$, and by Lemma 53 of~\cite{Gilyen2019}
  \begin{equation}\label{eq:IntBE-UG}
    U_G := \lb U_{\hat\theta} \otimes I \rb \lb I \otimes U_{\Hc} \rb,
    \qquad
    \widetilde{G} = \widetilde{\Theta} \otimes \widetilde{\Hc},
  \end{equation}
  is an $\lb \alpha_{\Hc}, a_{\Hc} + 1, \epsilon_H/(2t_{\max}) + \alpha_{\Hc}\epsilon_{\hat\theta} \rb$ block encoding of $G$.
  
  Corollary~62 [Robust block-Hamiltonian simulation] of~\cite{Gilyen2019}, applied to $U_{\Hc}$ for time $-t_i$ and to $U_G$ for times $\pm t_i$, gives a $(1, a_{\Hc} + 2, \epsilon_E)$ block encoding $U_E$ of $E$ and $(1, a_{\Hc} + 3, \epsilon_{C_\pm})$ block encodings $U_{C_\pm}$ of $C_\pm$, each using $U_G$ and $U_G^\dagger$ a total of $O\lb \alpha_{\Hc} t_i + \log(1/\epsilon_H) \rb$ times.
  The select oracle and the full circuit then are
  \begin{align}
    U_{\mathrm{SEL}}
    &:= \lb \identity_{\mathrm{clk}} \otimes U_E \rb\, U_{C_+} \lb \identity_{\mathrm{clk}} \otimes O_k \rb\, U_{C_-}
    = \sum_{l=1}^{m} \ketbra{l}{l} \otimes U_{A_l},
    \label{eq:IntBE-sel}\\
    U_{\mathrm{int}}
    &:= \lb U_{\mathrm{PREP}}^\dagger \otimes \identity_{\mathrm{anc}} \otimes \identity_{\mathrm{sys}} \rb
      U_{\mathrm{SEL}}
      \lb U_{\mathrm{PREP}} \otimes \identity_{\mathrm{anc}} \otimes \identity_{\mathrm{sys}} \rb .
  \end{align}
  Here $U_{\mathrm{PREP}}$ acts only on the clock, while $U_{\mathrm{SEL}}$ acts on the clock, ancillas and Hamiltonian register.
  The second form of $U_{\mathrm{SEL}}$ holds because $U_{\hat\theta}$, and hence $U_G$ and $U_{C_\pm}$, act as $\sum_l \ketbra{l}{l} \otimes (\cdot)$, while $U_E$ and $O_k$ do not touch the clock.
  Thus $\hat\theta$ is nested inside $U_{C_\pm}$, not cascaded with $U_{\mathrm{PREP}}$: on the clock register, $U_{\mathrm{int}}$ is $U_{\mathrm{PREP}}$, then only controls, then $U_{\mathrm{PREP}}^\dagger$.

Now we call $\widetilde X$ the approximate block encoding of the ideal operator $X$.
In our case, the block encoding constant is going to be $1$ because we are making just the product of block-encoded unitaries, 
with all normalizations equal to $1$.
This means that the block of $U_{\mathrm{SEL}}$ is
  \begin{equation*}
    \widetilde{S}
    = \lb \identity \otimes \widetilde{E} \rb \widetilde{C}_+ \lb \identity \otimes \widetilde{V}_k \rb \widetilde{C}_-
    = \sum_{l=1}^{m} \ketbra{l}{l} \otimes \widetilde{A}_l ,
  \end{equation*}
  where $\widetilde{A}_l$ is the block of $U_{A_l}$.
  Counting the clock among the ancillas and using Eq.~\eqref{eq:IntBE-prep},
  \begin{equation}\label{eq:IntBE-block}
    \lb \bra{0}^{\otimes a_{\mathrm{int}}} \otimes \identity \rb U_{\mathrm{int}} \lb \ket{0}^{\otimes a_{\mathrm{int}}} \otimes \identity \rb
    = \bra{u} \widetilde{S} \ket{u}
    = \sum_{l=1}^{m} \frac{1}{m}\, \widetilde{A}_l ,
  \end{equation}
  so the block-encoding constant is the one-norm of the weights times the normalization of the four factors,
  \begin{equation}\label{eq:IntBE-alpha}
    \alpha_{\mathrm{int}}
    = \norm{c}_1
    \cdot
    \alpha_E\, \alpha_{C_+}\, \alpha_V\, \alpha_{C_-}
    = 1,
  \end{equation}
  where $\norm{c}_1$ is the one-norm of the clock operator and where the $=1$ comes from the fact that
   all single elements are relative to unitaries, so they are all $1$.
  This is Lemma~7 of~\cite{Simon2024Liouv} with the $(1, p, 0)$ state-preparation pair $P_L = P_R = U_{\mathrm{PREP}}$ for $y_l = c_l$.

We are left with only the upper-bounding exercise to establish the total error of our block encoding. 
Using the block encoding  definition and using the analyst trick (i.e. adding and subtracting $\bra{u} S \ket{u}$), we have
\begin{align}
    \epsilon_{\mathrm{int}}
    &:= \norm{\int_0^1 f(s) ds
      - \alpha_{\mathrm{int}} \lb \bra{0}^{\otimes a_{\mathrm{int}}} \otimes \identity \rb U_{\mathrm{int}} \lb \ket{0}^{\otimes a_{\mathrm{int}}} \otimes \identity  \rb}\\
   &=  \norm{\int_0^1 f(s)\,ds - \bra{u} \widetilde{S} \ket{u}}   = \norm{\int_0^1 f(s)\,ds -  \bra{u} S \ket{u} +  \bra{u} S \ket{u} - \bra{u} \widetilde{S} \ket{u}}   \\
   &\leq \norm{\int_0^1 f(s)\,ds - \frac{1}{m} \sum_{l=1}^{m} A_l}
      + \norm{\bra{u} \lb S - \widetilde{S} \rb \ket{u}},
\end{align}
where we have used also the fact that $\alpha_{int}=1$.
Now using the midpoint rule in Eq.~\eqref{eq:upperbound_Riem_rest} and considering that $\norm{\bra{u} \otimes \identity} = 1$ we have that \begin{align}
    \epsilon_{\mathrm{int}}
    &\leq \norm{\int_0^1 f(s)\,ds - \frac{1}{m} \sum_{l=1}^{m} A_l}
      + \norm{\bra{u} \lb S - \widetilde{S} \rb \ket{u}} \\ 
      &\leq \frac{\max_s \norm{f''(s)}}{24 m^2}
      + \norm{S - \widetilde{S}} \leq \epsilon_\mathrm{Riem}+ \norm{S - \widetilde{S}},
\end{align}    
and if we consider the following 
\begin{align}
    \norm{S-\widetilde{S}}
    &=\big\|\lb E-\widetilde{E}\rb C_+V_kC_-+\widetilde{E}\lb C_+-\widetilde{C}_+\rb V_kC_-\\
    & +\widetilde{E}\widetilde{C}_+\lb V_k-\widetilde{V}_k\rb C_-+\widetilde{E}\widetilde{C}_+\widetilde{V}_k\lb C_--\widetilde{C}_-\rb\big\|\\
    &\leq\epsilon_E+\epsilon_{C_+}+\epsilon_V+\epsilon_{C_-},
  \end{align}
because $\norm{E}=\norm{C_\pm}=1$ (because they are unitaries) and $\norm{V_k},\norm{\widetilde{E}},\norm{\widetilde{C}_\pm},\norm{\widetilde{V}_k}\le1$ because they are blocks of unitaries.

Now we need to bound the simulation errors, and we can use Corollary~62 of~\cite{Gilyen2019} which gives accuracy $c\,\epsilon_H$ whenever its input block encoding has error at most $c\,\epsilon_H/(2t_i)$. Here $c>0$ is a constant that fixes the target precision of the simulation in units of $\epsilon_H$, and it must satisfy $c\,\epsilon_H<1$; we use $c=1$ for $U_E$ and $c=3/2$ for $U_{C_\pm}$.
For $U_E$ the input error is $\epsilon_H/(2t_{\max})\le\epsilon_H/(2t_i)$, so with $c=1$ we get $\epsilon_E \le \epsilon_H$.
For $U_{C_\pm}$, let $y_l := \arccos\theta_l$, synthesise each of the $n_\theta$ rotations of $U_{\hat\theta}$. We take 
 \begin{equation}\label{eq:nthet_eps_syn}
    n_\theta = \left\lceil \log_2 \frac{8\alpha_{\Hc} t_{\max}}{\epsilon_H} \right\rceil,
    \qquad
    \epsilon_{\mathrm{syn}} = \frac{\epsilon_H}{8 n_\theta \alpha_{\Hc} t_i} .
  \end{equation}

Here we define $\tilde y_l$ as $y_l$ rounded to the nearest point of the grid $\frac{\pi}{2}2^{-n_\theta}\mathbb Z$, so that $\abs{y_l-\tilde y_l}\le\frac{\pi}{4}2^{-n_\theta}\le2^{-n_\theta}$.
Then using the triangle inequality and Eq.~\eqref{eq:nthet_eps_syn}  we have:
\begin{align}
    \epsilon_{\hat\theta}
    &= \norm{\hat\theta - \widetilde{\Theta}}
    \leq  \max_l \abs{\cos y_l - \cos\tilde y_l} + n_\theta  \epsilon_{\mathrm{syn}}\\ 
    &\leq \underbrace{ \abs{y_l - \tilde y_l}}_{\textrm{bit encoding}} + n_\theta   \underbrace{ \epsilon_{\mathrm{syn}}}_{\textrm{set in eq.~\eqref{eq:nthet_eps_syn}}} \\ 
    &\leq  2^{-n_\theta} + n_\theta \frac{\epsilon_H}{8 n_\theta \alpha_{\Hc} t_i} \\
     &\leq \frac{\epsilon_H}{4\alpha_{\Hc} t_i},\label{eq:theta_err}
\end{align}
where the last step uses $2^{-n_\theta}\le\epsilon_H/(8\alpha_{\Hc}t_{\max})\le\epsilon_H/(8\alpha_{\Hc}t_i)$
     and, with $\norm{\hat\theta} < 1$ and $\norm{\widetilde{\Hc}} \le \alpha_{\Hc}$,
  \begin{align*}
    \norm{G - \widetilde{G}}
    &= \norm{\lb \hat\theta - \widetilde{\Theta} \rb \otimes \widetilde{\Hc}
      + \hat\theta \otimes \lb \Hc - \widetilde{\Hc} \rb}
    \\
    &\leq \alpha_{\Hc}\, \epsilon_{\hat\theta} + \frac{\epsilon_H}{2t_{\max}}
    \\
    &\leq \frac{\epsilon_H}{4t_i}+\frac{\epsilon_H}{2t_i} = \frac{3\epsilon_H/2}{2t_i}
    && \text{(Eq.~\eqref{eq:theta_err} and $t_i\le t_{\max}$)} ,
  \end{align*}
  so Corollary~62 with $c=3/2$ (target precision $3\epsilon_H/2<1$) gives $\epsilon_{C_\pm} \le 3\epsilon_H/2$.

And combining all together, we have:
\begin{align}
    \epsilon_{int} &\leq \epsilon_\mathrm{Riem} +\epsilon_E+\epsilon_{C_+}+\epsilon_{C_-}+\epsilon_V \leq \epsilon_\mathrm{Riem} +4 \epsilon_H +\epsilon_V
\end{align}

And for  the ancillas we have that 
    \begin{equation*}
    a_{\mathrm{int}}
    = \underbrace{\log m}_{\text{clock}}
    + \underbrace{\lb a_{\Hc} + 2 \rb}_{U_E}
    + \underbrace{2 \lb a_{\Hc} + 3 \rb}_{U_{C_\pm}}
    + \underbrace{a_V}_{O_k}
    + \underbrace{n_\theta}_{\tilde y_l}
    = \log m + 3a_{\Hc} + a_V + 8 + n_\theta .
  \end{equation*}
  
  The cost can be obtained considering that each of $U_E$, $U_{C_+}$, $U_{C_-}$ makes $O\lb \alpha_{\Hc} t_i + \log(1/\epsilon_H) \rb$ queries to $U_{\Hc}$, and $U_{C_\pm}$ make as many queries to $U_{\hat\theta}$~\cite{Haner2018Arithmetic,RossSelinger2016}.
  $U_{\mathrm{int}}$ uses $O_k$ once and $U_{\mathrm{PREP}} = U_{\mathrm{PREP}}^\dagger = H^{\otimes p}$ twice.

\end{proof}

Next let us define the derivative of the overlap for input state $\ket{\psi_j}$ and time $t_i$.
\begin{defn}[Derivative of overlap] \label{def:DerOveralp}
Given $ t_i \in \lb 0, t_{\max} \rbs$, considering valid the assumptions and naming of Lemma~\ref{lem:IntegralBE}, also fixing one of the evolution times $t_i$, the input state $\ket{\psi_j}$ and the integer $k$ identifying one of the directions of $\nuv$, and  given the operator  
    \begin{align}
    O_\partial := e^{iHt_i}\lbs\int_0^{1}e^{-i\Hc(1-s)t_i}V_ke^{-i\Hc st_i}ds\rbs ,
\end{align}
we define the derivative of the overlap $A_{ij}=\expvalij$ the quantity:
\begin{equation}
    \partial A_{ij}/\partial\nu_k =-it_i\bra{\psi_j}O_\partial\ket{\psi_j}.
\end{equation}

\end{defn}

\begin{corollary}[Block encoding of the derivative of the overlap]\label{cor:DerivOverlapBE}
Let $U_{\mathrm{int}}$, $m=2^p$, $n_\theta$, $U_{H_c}$, $\epsilon_\mathrm{Riem}$ and $V_k$ be as in Lemma~\ref{lem:IntegralBE}, 
let $ t_i \in \lb 0, t_{\max} \rbs$, $\epsilon_H \in \lb 0, 2/3\rb$ and
let $U_{H}$ be the $\lb \alpha_H,a_H,\epsilon_H /(2t_{\max})\rb$ block encoding of $H$,
and let $U_{\psi_j}$ be an $\lb1,a_{\psi_j},\epsilon_{\psi_j}\rb$ block encoding of $\ket{\psi_j}\bra{0}^{\otimes n}$ , i.e.\ with $\alpha_{\psi_j}=1$ as assumed from Section~\ref{subsec:inverse} onward. Then we can build a $\lb\alpha_{\partial A},a_{\partial A},\epsilon_{\partial A}\rb$ block encoding of $\lb\frac{\partial A_{ij}}{\partial\nu_k}\rb$ as defined in Definition~\ref{def:DerOveralp} with block encoding parameters
\begin{align}
  \lb \alpha_{\partial A},  a_{\partial A}, \epsilon_{\partial A}   \rb   = \lb t_i , \log m + a_H + 3a_{\Hc } + a_V + 2a_{\psi_j} + n_\theta + 10 ,  t_i  (\epsilon_\mathrm{Riem} + 5\epsilon_H + \epsilon_{V} + 2\epsilon_{\psi_j}) \rb
\end{align} 
using $O(\alpha_Ht_i+\log(1/\epsilon_H))$ queries to $U_H$,
$O(\alpha_{\Hc}t_i+\log(1/\epsilon_H))$ queries to $U_{\Hc}$, one query to $O_k$,
one query each to $U_{\psi_j}$ and $U_{\psi_j}^\dagger$ and two applications of the Hadamard gate over $p$ qubits $H^{\otimes p}$.
Moreover $U_{\partial A}^\dagger$ is a block encoding of
$\partial A^\star_{ij}/\partial\nu_k$ with the same parameters.
\end{corollary}
 
\begin{proof}

We first need to build the time evolution, and we do that using Corollary~62~of~\cite{Gilyen2019} for the evolution under $H$ which leads to a scaling of $O(\alpha_H t_i + \log(1/\epsilon_H))$ if an error of $\epsilon_H$ is chosen for the Hamiltonian simulation. 
Following the same reasoning as was used in the proof of Lemma~\ref{lemma:RobustExpectValue}, we can build the overall block encoding as the product of $4$ block encodings $U_{\psi_j}^\dagger$, a time evolution $e^{iHt_c}$, $U_\mathrm{int}$ from Lemma~\ref{lem:IntegralBE} and $U_{\psi_j}$, multiplied by a single gate that applies a $-\pi/2$ phase shift to get the $-i$ and by a rescaling factor $t_i$.

 Lemma 53 of \cite{Gilyen2019} can then be used to multiply the block encoding of $e^{iHt_i}$ by the block encoding of $U_\mathrm{int}$ and the state preparation unitaries $U_{\psi_j}$ and $U_{\psi_j}^\dagger$, with normalization constant of one, we obtain 
$\lb1,\;\log m+a_H+ 2a_{\psi_j}+3a_{\Hc }+a_V+n_\theta+10,\;\epsilon_\mathrm{Riem}+5\epsilon_H+\epsilon_{V} +2 \epsilon_{\psi_j} \rb$ 
block encoding of $\bra{\psi_j}O_\partial\ket{\psi_j}$. 
Finally, multiplying by $-it_i$ gives the normalization constant and error reported in the main text of the lemma. Only $t_i$ goes into the normalization. The phase $-i$ is a global phase of $U_{\partial A}$, which we include in its definition, $U_{\partial A}:=-i\,U'_{\partial A}$, so that $U_{\partial A}$ block encodes $\partial A_{ij}/\partial\nu_k$ itself; once $U_{\partial A}$ and $U_{\partial A}^\dagger$ are controlled in Lemma~\ref{lem:LogDerivBE}, this phase is implemented by one $R_z(\pi)$ gate and costs no oracle queries.
\end{proof}

The construction above is close in spirit to the quantum algorithms developed for molecular forces and other energy gradients~\cite{Obrien2022_forces}, which likewise reduce a derivative to overlaps that the quantum computer produces directly rather than by finite differences. Two features keep it cheap. 
First, the midpoint rule of Eq.~\eqref{eq:midpoint} is a linear combination of unitaries with positive weights summing to one, so the quadrature is absorbed into a single block encoding with unit normalization instead of being evaluated node by node; the same observation underlies quantum algorithms for weighted partial sums and numerical integration~\cite{Shukla2024-weighted}. 
Second, all $m$ nodes share the two controlled evolutions $e^{\pm i(\hat\theta\otimes\Hc)t_i}$, which are generated by a single time-independent operator. The number of queries to $U_{\Hc}$ in Lemma~\ref{lem:IntegralBE} therefore does not depend on $m$, and the quadrature error $\epsilon_{\mathrm{Riem}}$ enters only through the $\log m$ clock qubits. The whole construction is coherent: no intermediate readout is needed.

\subsection{Block encoding of the quality term}\label{subsec:quality}

We now compute $f_{\rm qual}$ from the two primitives just constructed. To build this part of the objective function we need to build the logarithmic derivative $\partial_{\nu_k}\log P_{i,j}$, averaging it over the training set (i.e. for all times $t_i$ and for all starting states $\ket{\psi_j}$), and squaring and summing over $k$. Each of those ingredients is a product or a linear combination of block encodings. We start with building a block encoding of the logarithmic derivative $D_{ijk}=\partial_{\nu_k}\log P_{i,j}$.

\begin{lemma}[Block encoding derivatives of the log-likelihood]\label{lem:LogDerivBE}
Fix $(i,j,k)$ and let $t_i\in(0,t_{\max}]$. Let $\kappa\ge2$ satisfy Eq.~\eqref{eq:kappa}, let
$\epsilon_{\mathrm{inv}}\in(0,1)$, $\epsilon_H\in(0,2/3)$ and $\alpha_{\psi_j}=1$.
Let $U_{A^{-1}}$ be the $\lb\alpha_\star,a_\star,\epsilon_\star\rb$ block encoding of $A_{ij}^{-1}$ of
Lemma~\ref{lem:InverseExpectValue}, with $\alpha_\star=4\kappa/3$, and let $U_{\partial A}$ be the
$\lb t_i,a_{\partial A},\epsilon_{\partial A}\rb$ block encoding of $\partial A_{ij}/\partial\nu_k$ of
Corollary~\ref{cor:DerivOverlapBE}. 
A unitary $U_{D}$ can then be constructed such that it forms an
\begin{align}\label{eq:BE_param_Deriv_LogL}
   \lb \alpha_{D_i}, a_D, \epsilon_{D_i} \rb = \lb \frac{8}{3}\kappa\,t_i, \;
       a_\star+a_{\partial A}+1 ,\;
       \frac{8}{3}\kappa \, \epsilon_{\partial A}+2t_i \, \epsilon_\star \rb,
\end{align}
block encoding of $D_{ijk}=\partial_{\nu_k}\log P_{i,j}$, using one controlled application each of
$U_{A^{-1}}$, $U_{A^{-1}}^\dagger$, $U_{\partial A}$ and $U_{\partial A}^\dagger$, two Hadamard gates
and one $R_z(\pi)$ gate. 

Equivalently, $U_{D}$ is a
$\lb \frac{8}{3}\kappa,\,a_{\mathrm{D}},\,\epsilon_{\bar{\mathrm{D}}}\rb$ block encoding of
$\bar D_{ijk}:=D_{ijk}/t_i$, with
\begin{align}\label{eq:eps_Dbar}
   \epsilon_{\bar{\mathrm{D}}} 
   &= \frac{8}{3} \kappa \lb \epsilon_{\mathrm{Riem}} +5 \epsilon_H + \epsilon_V +2 \epsilon_{\psi_j} \rb
    +2 \epsilon_{\mathrm{inv}} 
    +\frac{32}{3}\kappa\Lambda\sqrt{2\epsilon_H+2\epsilon_{\psi_j}}.
\end{align}
\end{lemma}
\begin{proof}
The proof follows directly by summing the two block encodings of the derivative terms, which are one the conjugate of the other; each term is the product of the output of Lemma~\ref{lem:InverseExpectValue} and Corollary~\ref{cor:DerivOverlapBE}. So first we establish the block encoding of the product, and then we sum.
We start by considering that by Eq.~\eqref{eq:pairing}, we call $D_{ijk}=z+z^\star$ with
$z:=A_{ij}^{-1}\,\partial_{\nu_k}A_{ij}$.

\emph{First branch.} 
Let $W:=U_{A^{-1}}U_{\partial A}$, acting on disjoint
ancillas and the shared Hamiltonian register, and let $\tilde w$ be its encoded block.
We express each of the two branches as a product. We obtain the product by exploiting Lemma 53~of~\cite{Gilyen2019}, from which we obtain that $W$ can be obtained as the block encoding of the product of two block encodings, which we call $\tilde w$:
\begin{equation}
  W:=\lb\identity_{a_{\partial A}}\otimes U_{A^{-1}}\rb\lb\identity_{a_\star}\otimes U_{\partial A}\rb ,
  \qquad
  \tilde w:=\lb\bra{0}^{\otimes a_W}\otimes\identity\rb W\lb\ket{0}^{\otimes a_W}\otimes\identity\rb ,
\end{equation}
a $\lb\frac43\kappa t_i,\;a_\star+a_{\partial A},\;\epsilon_W\rb$ block encoding of $A_{ij}^{-1}\,\partial_{\nu_k}A_{ij}$ with
\begin{align}
   \epsilon_W=\alpha_\star\epsilon_{\partial A}+t_i\,\epsilon_\star
   =\frac43\kappa\,\epsilon_{\partial A}+t_i\,\epsilon_\star .
\end{align}

\emph{Conjugate branch.}  The block encoding of the conjugate branch $(A^\star_{ij})^{-1}\partial_{\nu_k}A^\star_{ij}$ is similarly realised as a product, through  $\tilde w^\dagger$:
\begin{equation}
    W^\dagger=\lb\identity_{a_\star}\otimes U_{\partial A}^\dagger\rb\lb\identity_{a_{\partial A}}\otimes U_{A^{-1}}^\dagger\rb, \qquad     \tilde w^\dagger  := \lb\bra{0}^{\otimes a_W}\otimes\identity\rb W^\dagger\lb\ket{0}^{\otimes a_W}\otimes\identity\rb,
\end{equation}
acting on the same qubits as $W$ and with the same parameters.

\emph{Sum.} 
Let
$U_{D}:=\lb H\otimes\identity\rb\lb\ketbra{0}{0}\otimes W+\ketbra{1}{1}\otimes W^\dagger\rb\lb H\otimes\identity\rb$, 
so that the block of $U_D$ we are interested in is $(\tilde w+\tilde w^\dagger)/2$.

This is Lemma~7~of~\cite{Simon2024Liouv} (Lemma~\ref{lem:linCombBlocks}) with the vector of the weights of the linear combination of block encoding being $y=(1,1)$ and the state-preparation pair
$P_L=P_R=H$ (Hadamard), so its projected block is $(\tilde w+\tilde w^\star)/2$ and
\begin{align}
   \abs{D_{ijk}-\frac83\kappa t_i\,\frac{\tilde w+\tilde w^\star}{2}}
   &=\abs{(A_{ij}^{-1}\,\partial_{\nu_k}A_{ij}+ (A_{ij}^{-1}\,\partial_{\nu_k}A_{ij})^\dagger)-\frac43\kappa t_i\lb\tilde w+\tilde w^\star\rb}\\
   &\le 2\abs{A_{ij}^{-1}\,\partial_{\nu_k}A_{ij}-\frac43\kappa t_i\,\tilde w}\\
   &\le 2\epsilon_W
    =\frac83\kappa\,\epsilon_{\partial A}+2t_i\,\epsilon_\star .
\end{align}
The two branches of the LCU act on the same registers, so the ancilla count is $a_\star+a_{\partial A}+1$.
The phases $\mp i$ carried by $U_{\partial A}$ and $U_{\partial A}^\dagger$ become a relative phase once the branches are controlled; together they equal $R_z(\pi)=\mathrm{diag}(-i, i)$ on the LCU qubit,
applied between the select operation and the final Hadamard gate.
In other words, considering also the phase factor, we have that
\begin{align}
  U_{D}=\lb H \otimes \identity \rb \lb R_z(\pi) \otimes \identity \rb
        \lb \ketbra{0}{0} \otimes W' +\ketbra{1}{1} \otimes W'^\dagger \rb \lb H \otimes \identity \rb.
\end{align}
And we can define $U_{\partial A}=-i\,U'_{\partial A}$ and $W':=U_{A^{-1}}U'_{\partial A}$, so that $W=-i\,W'$ and  the sum becomes
\[\lb R_z(\pi)\otimes\identity\rb\lb\ketbra{0}{0}\otimes W'+\ketbra{1}{1}\otimes W'^\dagger\rb =\ketbra{0}{0}\otimes W+\ketbra{1}{1}\otimes W^\dagger .\]

Dividing by $t_i$ and inserting $\epsilon_{\partial A}$ of Corollary~\ref{cor:DerivOverlapBE} and
$\epsilon_\star$ of Lemma~\ref{lem:InverseExpectValue} gives Eq.~\eqref{eq:eps_Dbar}.
\end{proof}

The encoded value is real, and $\abs{D_{ijk}}\le2\kappa t_i$, so the normalization is within
a factor of $4/3$ of the trivial bound. With $\epsilon_\psi:=\max_j\epsilon_{\psi_j}$ and
$a_\psi:=\max_j a_{\psi_j}$, the pair $\lb a_{\mathrm{D}},\epsilon_{\bar{\mathrm{D}}}\rb$ is the same
for all $(i,j,k)$, with
$a_{\mathrm{D}}=\log m+2a_H+4a_{\Hc}+4a_{\psi}+a_V+n_\theta+16$.
Only the normalization $\frac83\kappa\,t_i$ depends on $i$.

In other words, $\partial_{\nu_k}\log P_{i,j}$ is the contribution of one training state at one evolution time, for one specific input state, to the log-likelihood gradient. So what we need is its average over all time steps and over all input starting states,
 
\begin{align}\label{eq:gk}
    g_k(\nuv):=\frac{\partial L(\nuv)}{\partial\nu_k}
    =\frac{1}{C}\sum_{i=0}^{N_t-1}\sum_{j=0}^{N_\psi-1}D_{ijk}
    =\sum_{i=0}^{N_t-1}\sum_{j=0}^{N_\psi-1}\frac{t_i}{C}\,\bar D_{ijk},
     \qquad C=N_\psi N_t ,
\end{align}
so that $f_{\rm qual}=\sum_{k=0}^{M-1}g_k^2$. Since $D_{ijk}=t_i\,\bar D_{ijk}$ and the block encodings
of $\bar D_{ijk}$ in Lemma~\ref{lem:LogDerivBE} all share the normalization $\frac83\kappa$, the average
in Eq.~\eqref{eq:gk} is a linear combination with coefficients $t_i/C$, whose one-norm is the mean
evolution time $\bar t:=\frac{1}{N_t}\sum_{i=0}^{N_t-1}t_i$.

\paragraph{Controlled operations} 
To implement the sums in Eq.~\eqref{eq:gk}, we need to consider controlled versions of the block encodings introduced so far. Making these operators controlled contributes to gate complexity; however, in this work we focus on oracle complexity, so we do not consider the cost of adding control. 
So here we introduce the operator $W_D=\sum_{i,j,k}\ketbra{i,j,k}{i,j,k}\otimes U_{D_{ijk}}$, which is the circuit of Lemma~\ref{lem:LogDerivBE} with $U_{\psi_j}$ and $O_k$ replaced by
$U_\psi=\sum_j\ketbra{j}{j}\otimes U_{\psi_j}$ and $O_V=\sum_k\ketbra{k}{k}\otimes O_k$, and every
simulation for time $t_i$ replaced by $\sum_i\ketbra{i}{i}\otimes e^{\pm iHt_i}$ (likewise for $\Hc$).
The latter is the simulation of $\hat t\otimes H$, with
$\hat t=\sum_i (t_i/t_{\max})\ketbra{i}{i}$, for time $t_{\max}$, as for $\hat\theta\otimes\Hc$ in
Lemma~\ref{lem:IntegralBE}; its query cost is that of one simulation for time $t_{\max}$.

We will implement the full block encoding of the quality term by exploiting the Lemma on linear combinations of block encodings.

\begin{lemma}[Block encoding of the quality term]\label{lem:QualityBE}
Let $N_t,N_\psi,M$ be powers of two, $C=N_tN_\psi$, $\bar t=\frac{1}{N_t}\sum_i t_i$ and
$\alpha_{\bar D}:=\frac83\kappa$, which is the same for all $(i,j,k)$ since $\kappa$ satisfies
Eq.~\eqref{eq:kappa}. Suppose that
$W_D=\sum_{i,j,k}\ketbra{i,j,k}{i,j,k}\otimes U_{D_{ijk}}$ is a unitary such that, for all $(i,j,k)$,
$U_{D_{ijk}}$ is an $\lb\alpha_{\bar D},a_D,\epsilon_{\bar D}\rb$ block encoding of
$\bar D_{ijk}=D_{ijk}/t_i$ (Lemma~\ref{lem:LogDerivBE}), which satisfies $\abs{\bar D_{ijk}}\le2\kappa\le\alpha_{\bar D}$ by Eq.~\eqref{eq:kappa}, and that $P_t$ is a
$\lb\bar t,\log C,\epsilon_t\rb$ state-preparation unitary for the coefficients $y_{ij}=t_i/C$,
which are the same for every $j$. Then we can build $U_{\mathrm{qual}}$, a
\begin{align}\label{eq:alpha_qual}
  \lb\alpha_{\mathrm{qual}},a_{\mathrm{qual}},\epsilon_{\mathrm{qual}}\rb
  =\lb M\alpha_g^2,\; 2\lb a_D+\log C\rb+\log M,\; 2M\alpha_g\epsilon_g\rb,
  \qquad \alpha_g:=\alpha_{\bar D}\,\bar t,\quad
  \epsilon_g:=\alpha_{\bar D}\,\epsilon_t+\bar t\,\epsilon_{\bar D},
\end{align}
block encoding of $f_{\rm qual}(\nuv)=\sum_{k=0}^{M-1}g_k^2$, using two applications of $W_D$,
two each of $P_t$ and $P_t^\dagger$, and two of $H^{\otimes\log M}$.
In terms of the underlying oracles, the two applications of $W_D$ amount to
\begin{align}\label{eq:qual_queries}
  &4\lb\Lambda+1\rb\,Q_H
    &&\text{queries to } U_H, \nonumber\\
  &4\lb\Lambda+3\rb\,Q_{\Hc}
    &&\text{queries to } U_{\Hc}, \nonumber\\
  &8\lb\Lambda+1\rb
    &&\text{queries to } U_\psi=\sum_{j}\ketbra{j}{j}\otimes U_{\psi_j} \text{ or its inverse}, \nonumber\\
  &4
    &&\text{queries to } O_V=\sum_{k}\ketbra{k}{k}\otimes O_k,
\end{align}
where
\begin{align}
  Q_H=O\lb\alpha_H t_{\max}+\log\frac{1}{\epsilon_H}\rb,\qquad
  Q_{\Hc}=O\lb\alpha_{\Hc} t_{\max}+\log\frac{1}{\epsilon_H}\rb,\qquad
  \Lambda=O\lb\kappa\log\frac{\kappa}{\epsilon_{\mathrm{inv}}}\rb ,
\end{align}
independently of $M$, $N_t$ and $N_\psi$.
\end{lemma}

\begin{proof}
The proof is a simple propagation of the error through the different sums; we first propagate the errors through the sum over $ i$ and $ j$, and then over $ k$.

Let $\tilde d_{ijk}$ be the selected block of $U_{D_{ijk}}$ and
$P_t\ket{0}^{\otimes\log C}=\sum_{i,j}c_{ij}\ket{i,j}$, so that
$\sum_{i,j}\abs{\bar t\abs{c_{ij}}^2-t_i/C}\le\epsilon_t$ (Definition~10 of \cite{Simon2024Liouv}, also see~\ref{def:state_prep_pair}).
For fixed $k$, $U_{g_k}:=(P_t^\dagger\otimes\identity)\; W_D \; (P_t\otimes\identity)$
has block $\tilde g_k=\sum_{i,j}\abs{c_{ij}}^2\tilde d_{ijk}$, with $\norm{\tilde d_{ijk}} \leq 1$ (average and square preserve it). We will also make use of  
the definitions
$$\tilde d_{ijk}:=\lb\bra{0}^{\otimes a_D}\otimes\identity\rb U_{D_{ijk}}\lb\ket{0}^{\otimes a_D}\otimes\identity\rb,
\qquad
\tilde g_k:=\sum_{i,j}\abs{c_{ij}}^2\,\tilde d_{ijk}.$$

\emph{Sum over $(i,j)$.} 

We start by considering that since $P_t$ is unitary, $\sum_{i,j}\abs{c_{ij}}^2=1$, and each $\tilde d_{ijk}$ encodes $\bar D_{ijk}/\alpha_{\bar D}$, so $\tilde g_k=\sum_{i,j}\abs{c_{ij}}^2\tilde d_{ijk}$
encodes $g_k/\lb\alpha_{\bar D}\,\bar t\rb$: the normalization for the block encoding of $g_k$ is the product of the branch normalization $\alpha_{\bar D}$ and the one-norm of the coefficients $\sum_{i,j}t_i/C=\bar t$. We write $\alpha_g:=\alpha_{\bar D}\,\bar t$ and bound the error
 using Lemma~\ref{lem:LogDerivBE}, the triangle inequality, the  $\sum_{i,j}t_i/C=\bar t$ and Lemma~7~of~\cite{Simon2024Liouv},  obtaining
\begin{align}
\MoveEqLeft\norm{g_k-\alpha_g\,\brai\,U_{g_k}\,\keti}\\
&=\norm{g_k - \alpha_g\lb\bra{0}^{\otimes\log C}P_t^\dagger\otimes\bra{0}^{\otimes a_D}\otimes\identity\rb
   W_{D,k}\lb P_t\ket{0}^{\otimes\log C}\otimes\ket{0}^{\otimes a_D}\otimes\identity\rb}\\
&=\norm{g_k-\alpha_g\sum_{i,j}\abs{c_{ij}}^2
   \lb\bra{0}^{\otimes a_D}\otimes\identity\rb U_{D_{ijk}}\lb\ket{0}^{\otimes a_D}\otimes\identity\rb}\\
&=\norm{g_k-\alpha_g\tilde g_k}
=\norm{\sum_{i,j}\frac{t_i}{C}\bar D_{ijk}-\alpha_{\bar D}\sum_{i,j}\bar t\abs{c_{ij}}^2\tilde d_{ijk}}\\
&=\norm{\sum_{i,j}\frac{t_i}{C}\lb\bar D_{ijk}-\alpha_{\bar D}\tilde d_{ijk}\rb
   +\alpha_{\bar D}\sum_{i,j}\lb\frac{t_i}{C}-\bar t\abs{c_{ij}}^2\rb\tilde d_{ijk}}\\
&\le\norm{\sum_{i,j}\frac{t_i}{C}\lb\bar D_{ijk}-\alpha_{\bar D}\tilde d_{ijk}\rb}
   +\alpha_{\bar D}\sum_{i,j}\abs{\frac{t_i}{C}-\bar t\abs{c_{ij}}^2}\\
&\le\sum_{i,j}\frac{t_i}{C}\norm{\bar D_{ijk}-\alpha_{\bar D}\tilde d_{ijk}}+\alpha_{\bar D}\epsilon_t\\
&\le\sum_{i,j}\frac{t_i}{C}\,\epsilon_{\bar D}+\alpha_{\bar D}\epsilon_t
 =\bar t\,\epsilon_{\bar D}+\alpha_{\bar D}\epsilon_t=\epsilon_g ,
\end{align}

\emph{Square and sum over $k$.}

To make the squared take two copies $U^{(1)}_{g_k},U^{(2)}_{g_k}$ on disjoint ancillas (in our case $U^{(1)}_{g_k}=U^{(2)}_{g_k}$ so they implement the same circuit) and
$(i,j)$ registers, sharing the $k$ and Hamiltonian registers, and
$U_{\mathrm{qual}}:=(H^{\otimes\log M}\otimes\identity)
\lbs\sum_k\ketbra{k}{k}\otimes U^{(1)}_{g_k}U^{(2)}_{g_k}\rbs(H^{\otimes\log M}\otimes\identity)$,
whose block is $\frac{1}{M}\sum_k\tilde g_k^2$. 
The block of $U^{(1)}_{g_k}U^{(2)}_{g_k}$ is $\tilde g_k^{\,2}$, which encodes $g_k^2/\alpha_g^2$
(Lemma Product of Block encodings), and $H^{\otimes\log M}$ is an exact $(M,\log M,0)$
state-preparation pair for the coefficients $y_k=1$, so by Lemma~\ref{lem:linCombBlocks} the
normalization is $\alpha_{\mathrm{qual}}=M\alpha_g^2$.

Then

\begin{align}
\norm{f_{\rm qual}-\alpha_{\mathrm{qual}}\,\brai\,U_{\mathrm{qual}}\,\keti}
&=\norm{\sum_{k}g_k^2- M \alpha_g^2\,\frac1M\sum_{k}
   \brai\,U^{(1)}_{g_k}U^{(2)}_{g_k}\,\keti}\\
&=\norm{\sum_{k}g_k^2-M\alpha_g^2\,\frac1M\sum_{k}\tilde g_k^{\,2}}
\end{align}

\begin{align}
\norm{f_{\rm qual}-M\alpha_g^2\,\frac{1}{M}\sum_k\tilde g_k^2}
&\le\sum_k\norm{g_k^2-\alpha_g^2\tilde g_k^2}\\
&=\sum_k\norm{\lb g_k-\alpha_g\tilde g_k\rb g_k+\alpha_g\tilde g_k\lb g_k-\alpha_g\tilde g_k\rb}\\
&\le\sum_k\epsilon_g\lb\abs{g_k}+\alpha_g\rb\\
&\le 2M\alpha_g\epsilon_g ,
\end{align}
using $\norm{\tilde g_k}\le1$ and
$\abs{g_k}\le\frac{1}{C}\sum_{i,j}\abs{D_{ijk}}\le2\kappa\bar t\le\alpha_g$.

\emph{Resources.} Each copy uses $a_D+\log C$ ancillas, plus $\log M$ shared index qubits. Each $W_D$
uses one each of $U_{A^{-1}}$, $U_{A^{-1}}^\dagger$, $U_{\partial A}$, $U_{\partial A}^\dagger$
(Lemma~\ref{lem:LogDerivBE}), whose costs are given in Lemma~\ref{lem:InverseExpectValue} and
Corollary~\ref{cor:DerivOverlapBE} with $t_i\to t_{\max}$.

Each $U_{A^{-1}}$ uses $\Lambda$ simulations under $H$ and under $\Hc$ and $2\Lambda$ state
preparations; each $U_{\partial A}$ uses one simulation under $H$, three under $\Hc$, two state
preparations and one $O_k$. With two applications of $W_D$,
\begin{align}
  U_H:\; 2\cdot2\lb\Lambda+1\rb Q_H, \qquad
  U_{\Hc}:\; 2\cdot2\lb\Lambda+3\rb Q_{\Hc}, \qquad
  U_\psi:\; 2\cdot2\lb2\Lambda+2\rb, \qquad
  O_V:\; 2\cdot2 .
\end{align}

\end{proof}

\subsection{Block encoding of the cost term}\label{subsec:cost}

Following Eq.~\eqref{eq:cost} and Eq.~\eqref{eq:Object_Fun_Def}, the cost term is the square of the coefficient one-norm:
\begin{equation}\label{eq:fcost}
    f_{\rm cost}(\nuv)=\lambda(\nuv)^2=\lb\sum_{k=0}^{M-1}\abs{\nu_k}\rb^{2}.
\end{equation}
  The cost term therefore needs no Hamiltonian simulation, no state preparation and no queries to the block encodings built above: it is pure reversible arithmetic, and its only inexact step is the rounding of the rotation angle to $b'$ bits; a version with no rotations that has $\epsilon_{\rm cost}=0$ is presented in App.~\ref{app:Exact_cost}.

Let $\mathcal G$ be the grid of Eq.~\eqref{eq:grid}, we have the integer $z_k\in\{0,1,\dots,2^{b}-1\}$  in the $k-th$ $b-$qubit block of the
parameter register, i.e.\ the $k$-th component of $\vec z$ which is mapped into the quantum computer is represented as the computational basis state $\ket{\nuv}=\ket{z_0}\otimes\cdots\otimes\ket{z_{M-1}}$.
With $c_k=-\nu_{\max}$ and $h_\nu=\nu_{\max}2^{1-b}$,
\begin{equation}
  \nu_k=c_k+h_\nu z_k=h_\nu\lb z_k-2^{b-1}\rb
  \in\lbc-\nu_{\max},\,-\nu_{\max}+h_\nu,\,\dots,\,\nu_{\max}-h_\nu\rbc ,
\end{equation}
so $\abs{\nu_k}=h_\nu\abs{z_k-2^{b-1}}\le\nu_{\max}$. We define
\begin{equation}
  s(\nuv):=\sum_{k=0}^{M-1}\abs{z_k-2^{b-1}}\in\{0,\dots,S\},\qquad S:=M2^{b-1},
\end{equation}
so that we have
\begin{equation}\label{eq:lambda_max}
  \lambda(\nuv)=h_\nu\,s(\nuv),\qquad
  \lambda_{\mathcal{G}}:=\max_{\nuv\in\mathcal G}\lambda(\nuv)=h_\nu S=M\nu_{\max},\qquad
  \frac{f_{\rm cost}(\nuv)}{\lambda_{\mathcal{G}}^{2}}=\frac{s(\nuv)^{2}}{S^{2}}\in[0,1],
\end{equation}
the maximum being attained at $\vec z=\vec 0$.

\begin{lemma}[Block encoding of the cost term]\label{lem:CostBE}
Let $\mathcal G$ be the grid of Eq.~\eqref{eq:grid}, let $s(\nuv)$, $S$ and $\lambda_{\mathcal G}$ be as in
Eq.~\eqref{eq:lambda_max}, and let
$y(\nuv):=\arccos\lb s(\nuv)^{2}/S^{2}\rb\in[0,\pi/2]$, so that
$f_{\rm cost}(\nuv)=\lambda_{\mathcal G}^{2}\cos y(\nuv)$.
Let $b'\in\NN$ and suppose that $\mathrm{PREP}_\theta$ is a unitary, controlled on the parameter
register, such that for all $\nuv\in\mathcal G$
\begin{equation}\label{eq:PREP_theta}
  \mathrm{PREP}_\theta\,\ket{\nuv}\ket{0}^{\otimes(b'+1)}\ket{0}^{\otimes w}
  =\ket{\nuv}\ket{j(\nuv)}\ket{0}^{\otimes w},
  \qquad
  \tilde y(\nuv):=\frac{\pi}{2}\,2^{-b'}j(\nuv),
  \qquad
  \abs{\tilde y(\nuv)-y(\nuv)}\le\frac{\pi}{2}\,2^{-b'} ,
\end{equation}
where $j(\nuv)\in\{0,\dots,2^{b'}\}$ is held in a $(b'+1)$-qubit angle register and $w$ is the number
of workspace qubits. Let
\begin{equation}\label{eq:SEL_theta}
  \mathrm{SEL}_\theta:=\sum_{j=0}^{2^{b'+1}-1}\ketbra{j}{j}\otimes R_y\lb\pi 2^{-b'}j\rb\otimes C_0,
  \qquad
  C_0:=\identity\otimes\ketbra{0}{0}^{\otimes n}+X\otimes\lb\identity-\ketbra{0}{0}^{\otimes n}\rb ,
\end{equation}
where $R_y(2\vartheta)\ket{0}=\cos\vartheta\ket{0}+\sin\vartheta\ket{1}$ acts on one rotation qubit and
$C_0$ flips one flag qubit unless the $n$-qubit Hamiltonian register is in $\ket{0}^{\otimes n}$.
Then
\begin{equation}\label{eq:U_cost}
  U_{\mathrm{cost}}:=\mathrm{PREP}_\theta^\dagger\;\mathrm{SEL}_\theta\;\mathrm{PREP}_\theta
  =\sum_{\nuv\in\mathcal G}\ketbra{\nuv}{\nuv}\otimes U_{\mathrm{cost}}(\nuv)
\end{equation}
is such that, for all $\nuv\in\mathcal G$, $U_{\mathrm{cost}}(\nuv)$ is a
\begin{align}\label{eq:alpha_cost}
  \lb\alpha_{\mathrm{cost}},\,a_{\mathrm{cost}},\,\epsilon_{\mathrm{cost}}\rb
  =\lb\lambda_{\mathcal G}^{2},\;\; b'+w+3,\;\; \frac{\pi}{2}\,\lambda_{\mathcal G}^{2}\,2^{-b'}\rb
\end{align}
block encoding of $f_{\rm cost}(\nuv)$ in the sense of Eq.~\eqref{eq:BE_of_scalar}, using one
application each of $\mathrm{PREP}_\theta$, $\mathrm{PREP}_\theta^\dagger$ and $\mathrm{SEL}_\theta$,
and no queries to $U_H$, $U_{\Hc}$, $U_\psi$ or $O_V$.
In particular, for a target error $\epsilon\in(0,\lambda_{\mathcal G}^{2}]$, the choice
$b'=\left\lceil\log_2\frac{\pi\lambda_{\mathcal G}^{2}}{2\epsilon}\right\rceil$ gives
$\epsilon_{\mathrm{cost}}\le\epsilon$.
\end{lemma}

\begin{proof}
We show that $U_{\mathrm{cost}}(\nuv)$ of Eq.~\eqref{eq:U_cost} is the claimed block encoding for
every $\nuv\in\mathcal G$. $\mathrm{SEL}_\theta$ does not change $\ket{j}$, so
$\mathrm{PREP}_\theta^\dagger$ returns the angle and workspace registers to $\ket{0}$. Writing
$a=a_{\mathrm{cost}}$ and $j=j(\nuv)$,
\begin{align}
  \lb\bra{0}^{\otimes a}\otimes\identity\rb U_{\mathrm{cost}}(\nuv)\lb\ket{0}^{\otimes a}\otimes\identity\rb
  &=\bra{0}R_y\lb\pi 2^{-b'}j\rb\ket{0}\;
    \lb\bra{0}\otimes\identity\rb C_0\lb\ket{0}\otimes\identity\rb \nonumber\\
  &=\cos\tilde y(\nuv)\;\ketbra{0}{0}^{\otimes n}. \label{eq:cost_block}
\end{align}
Since $f_{\rm cost}=\lambda_{\mathcal G}^{2}\cos y$,
\begin{align}
\norm{f_{\rm cost}\,\ketbra{0}{0}^{\otimes n}
  -\lambda_{\mathcal G}^{2}\lb\bra{0}^{\otimes a}\otimes\identity\rb U_{\mathrm{cost}}(\nuv)
   \lb\ket{0}^{\otimes a}\otimes\identity\rb}
&=\norm{\lb\lambda_{\mathcal G}^{2}\cos y-\lambda_{\mathcal G}^{2}\cos\tilde y\rb\ketbra{0}{0}^{\otimes n}} \nonumber\\
&=\lambda_{\mathcal G}^{2}\abs{\cos y-\cos\tilde y} \nonumber\\
&\le\lambda_{\mathcal G}^{2}\abs{y-\tilde y} \nonumber\\
&\le\frac{\pi}{2}\,\lambda_{\mathcal G}^{2}\,2^{-b'} ,
\end{align}
using Eq.~\eqref{eq:cost_block}, that $\cos$ is $1$-Lipschitz, and Eq.~\eqref{eq:PREP_theta}.
The normalization is $\alpha_{\mathrm{cost}}=\lambda_{\mathcal G}^{2}$ because the block is
$\cos\tilde y\approx f_{\rm cost}/\lambda_{\mathcal G}^{2}$. The $a_{\mathrm{cost}}=b'+w+3$ ancillas are
the $b'+1$ angle qubits, the $w$ workspace qubits, the rotation qubit and the flag qubit.
$\mathrm{SEL}_\theta$ consists of one rotation $R_y\lb\pi 2^{l-b'}\rb$ controlled on each bit $l$ of $j$
and one NOT gate controlled on the Hamiltonian register, and neither it nor $\mathrm{PREP}_\theta$
queries an oracle.
\end{proof}

Unlike the state preparations used so far, $\mathrm{PREP}_\theta$ creates no superposition: it
computes the single index $j(\nuv)$ from the integers $z_k$ of Eq.~\eqref{eq:paramregister}, so that
$U_{\mathrm{cost}}$ is Lemma~\ref{lem:linCombBlocks} with the one-hot coefficient vector
$e_{j(\nuv)}$ and $\beta=1$, and all the dependence on $\nuv$ is in $\mathrm{PREP}_\theta$.
Such a circuit exists: take $j(\nuv)$ to be the integer nearest to $2^{b'}y(\nuv)/(\pi/2)$, which is a
classical function of $\vec z$ and can be computed by reversible
arithmetic~\cite{GroverRudolph2002,Haner2018Arithmetic}.

This version of the block encoding of the cost term was built explicitly to introduce an error in the cost term. However, when the weights are accessible as binary numbers (as in this case), it is possible to build the same block encoding exactly, i.e., with $\epsilon_{\rm cost}=0$. In App.~\ref{app:Exact_cost} we build an example of such block encoding, using just adders and comparators (Lemma~\ref{lem:CostBE_exact}). The computational cost in terms of oracular calls is the same as the result reported in Lemma~\ref{lem:CostBE}

\subsection{Block encoding of the complete objective function}\label{subsec:objective}

We now combine $U_{\mathrm{qual}}$ (Lemma~\ref{lem:QualityBE}) and $U_{\mathrm{cost}}$
(Lemma~\ref{lem:CostBE}) into a block encoding of the diagonal operator $F$ of
Eq.~\eqref{eq:Fdiag}, which is the only access to $f_{\rm obj}$ used in
Sec.~\ref{section:HamOptimiz}. We do so by exploiting the linear-combination construction of Lemma~7~of~\cite{Simon2024Liouv} (Lemma~\ref{lem:linCombBlocks}).
In our case we have only two unitaries, and both of them read the parameter register coherently,
\begin{equation}\label{eq:Ux_controlled}
  U_x=\sum_{\nuv\in\mathcal G}\ketbra{\nuv}{\nuv}\otimes U_x(\nuv),
  \qquad x\in\{\mathrm{qual},\mathrm{cost}\},
\end{equation}
$U_{\mathrm{qual}}$ through $U_{\Hc}$ (Eq.~\eqref{eq:controlledHc}) and $U_{\mathrm{cost}}$ through
$\mathrm{PREP}_\theta$ (Eq.~\eqref{eq:U_cost}), and their normalizations
$\alpha_{\mathrm{qual}}=M\alpha_g^2$ and $\alpha_{\mathrm{cost}}=\lambda_{\mathcal G}^2$ do not
depend on $\nuv$. Theorem~\ref{thm:objective-block-encoding} combines them at each grid point.
Then we observe that a block encoding of a scalar function controlled on $\ket{\nuv}$ is the same object, in the sense of Definition~\ref{def:BEstandardForm}, as a block encoding of the corresponding diagonal operator on the parameter register. Exploiting this observation, Corollary~\ref{cor:F-BE} shows that the resulting unitary from Theorem~\ref{thm:objective-block-encoding} block encodes $F$.

\begin{thm}[Block encoding of $f_{\mathrm{obj}}$]\label{thm:objective-block-encoding}
Let $\eta\in[0,\pi/2]$ and let $U_{\mathrm{qual}}$, $U_{\mathrm{cost}}$ be as in
Eq.~\eqref{eq:Ux_controlled}, such that for all $\nuv\in\mathcal G$ and
$x\in\{\mathrm{qual},\mathrm{cost}\}$, $U_x(\nuv)$ is an $(\alpha_x,a_x,\epsilon_x)$ block encoding
of the scalar $f_x(\nuv)$ in the sense of Eq.~\eqref{eq:BE_of_scalar}, with $\alpha_x>0$
independent of $\nuv$ and both $U_x(\nuv)$ act on the same $a:=\max\{a_{\rm qual},a_{\rm cost}\}$ ancillas. Let
\begin{equation}\label{eq:P_obj}
  \alpha_{\mathrm{obj}}:=\cos^2\lb\eta\rb\,\alpha_{\mathrm{qual}}+\sin^2\lb\eta\rb\,\alpha_{\mathrm{cost}},
  \qquad
  P\ket{0}=\sqrt{\frac{\cos^2\lb\eta\rb\,\alpha_{\mathrm{qual}}}{\alpha_{\mathrm{obj}}}}\,\ket{0}
          +\sqrt{\frac{\sin^2\lb\eta\rb\,\alpha_{\mathrm{cost}}}{\alpha_{\mathrm{obj}}}}\,\ket{1},
\end{equation}
with $P$ a single-qubit unitary.
  Then
\begin{equation}\label{eq:U_obj}
  U_{\mathrm{obj}}:=\lb P^\dagger\otimes\identity\rb
  \lb\ketbra{0}{0}\otimes U_{\mathrm{qual}}+\ketbra{1}{1}\otimes U_{\mathrm{cost}}\rb
  \lb P\otimes\identity\rb
  =\sum_{\nuv\in\mathcal G}\ketbra{\nuv}{\nuv}\otimes U_{\mathrm{obj}}(\nuv)
\end{equation}
(in the sense of Eq.~\eqref{eq:Ux_controlled}) is such that, for all $\nuv\in\mathcal G$, $U_{\mathrm{obj}}(\nuv)$ is an
\begin{equation}\label{eq:obj-parameters}
  \lb\alpha_{\mathrm{obj}}, a_{\mathrm{obj}}, \epsilon_{\mathrm{obj}}\rb
  =\lb\cos^2\lb\eta\rb \alpha_{\mathrm{qual}}+\sin^2\lb\eta\rb \alpha_{\mathrm{cost}},\;
      \max\{a_{\mathrm{qual}},a_{\mathrm{cost}}\}+1,\;\;
      \cos^2\lb\eta\rb\,\epsilon_{\mathrm{qual}}+\sin^2\lb\eta\rb\,\epsilon_{\mathrm{cost}}\rb
\end{equation}
block encoding of $f_{\mathrm{obj}}(\nuv)$ of Eq.~\eqref{eq:Object_Fun_Def}. One application of
$U_{\mathrm{obj}}$ uses one controlled $U_{\mathrm{qual}}$ and one controlled $U_{\mathrm{cost}}$,
that is, the queries of Eq.~\eqref{eq:qual_queries} with each oracle controlled on one qubit, one $P$ and one $P^\dagger$, 
and no further queries.
\end{thm}

\begin{proof}
The proof is inspired by Lemma~7, \emph{Linear combination of block encoded matrices}, in~\cite {Simon2024Liouv}, adapted to our specific case, with $\alpha_x$ absorbed into $y$. The upper bound on the error follows similarly to the previous proofs. 

Fix $\nuv\in\mathcal G$ and write $c_\eta:=\cos^2
\lb\eta\rb$, $s_\eta:=\sin^2\lb\eta\rb$, and
$a:=\max\{a_{\mathrm{qual}},a_{\mathrm{cost}}\}$.
Let both
$U_x(\nuv)$ act on the same $a$ ancillas, and let
$\widetilde U_x:=\lb\bra{0}^{\otimes a}\otimes\identity\rb U_x(\nuv)\lb\ket{0}^{\otimes a}\otimes\identity\rb$,
so that $\norm{f_x -\alpha_x\widetilde U_x}\le\epsilon_x$. By Eq.~\eqref{eq:P_obj}, $(P,P)$ is an
$(\alpha_{\mathrm{obj}},1,0)$ state-preparation pair (Definition 10 of~\cite{Simon2024Liouv}, here~\ref{def:state_prep_pair}) with
$y=\lb c_\eta\,\alpha_{\mathrm{qual}}, s_\eta\,\alpha_{\mathrm{cost}}\rb$, and $U_{\mathrm{obj}}(\nuv)$ is the
circuit of Lemma~7~\cite{Simon2024Liouv}. 
As in Eq.~\eqref{eq:BE_of_scalar}, a scalar inside a norm stands for that scalar times
$\ketbra{0}{0}^{\otimes n}$. Then
\begin{align}
\MoveEqLeft\norm{f_{\mathrm{obj}}-\alpha_{\mathrm{obj}}\lb\bra{0}^{\otimes(a+1)}\otimes\identity\rb
  U_{\mathrm{obj}}(\nuv)\lb\ket{0}^{\otimes(a+1)}\otimes\identity\rb} \nonumber\\
&=\norm{f_{\mathrm{obj}}-\alpha_{\mathrm{obj}}\lb
  \frac{c_\eta\,\alpha_{\mathrm{qual}}}{\alpha_{\mathrm{obj}}}\widetilde U_{\mathrm{qual}}
  +\frac{s_\eta\,\alpha_{\mathrm{cost}}}{\alpha_{\mathrm{obj}}}\widetilde U_{\mathrm{cost}}\rb} \nonumber \\
&=\norm{f_{\mathrm{obj}}-c_\eta\,\alpha_{\mathrm{qual}}\widetilde U_{\mathrm{qual}}
  -s_\eta\,\alpha_{\mathrm{cost}}\widetilde U_{\mathrm{cost}}} \nonumber\\
&=\norm{c_\eta\lb f_{\mathrm{qual}}-\alpha_{\mathrm{qual}}\widetilde U_{\mathrm{qual}}\rb
  +s_\eta\lb f_{\mathrm{cost}}-\alpha_{\mathrm{cost}}\widetilde U_{\mathrm{cost}}\rb} \nonumber\\
&\le c_\eta\,\norm{f_{\mathrm{qual}}-\alpha_{\mathrm{qual}}\widetilde U_{\mathrm{qual}}}
  +s_\eta\,\norm{f_{\mathrm{cost}}-\alpha_{\mathrm{cost}}\widetilde U_{\mathrm{cost}}} \nonumber\\
&\le c_\eta\,\epsilon_{\mathrm{qual}}+s_\eta\,\epsilon_{\mathrm{cost}} ,
\end{align}
using, in this order, the block of $P^\dagger(\cdot)P$, Eq.~\eqref{eq:Object_Fun_Def}, the triangle
inequality and the hypothesis on $U_x(\nuv)$. The $a_{\mathrm{obj}}=a+1$ ancillas are the $a$
shared ancillas and the selection qubit.
\end{proof}

The algorithm of Ref.~\cite{Catli2025_Optimization} acts on the parameter register in superposition, so
it needs the objective function controlled on $\ket{\nuv}$. This is what
Theorem~\ref{thm:objective-block-encoding} provides:
$U_{\mathrm{obj}}=\sum_{\nuv\in\mathcal G}\ketbra{\nuv}{\nuv}\otimes U_{\mathrm{obj}}(\nuv)$ reads $\nuv$
coherently, through $U_{\Hc}$ (Eq.~\eqref{eq:controlledHc}) in the quality term and through
$\mathrm{PREP}_\theta$ (Eq.~\eqref{eq:U_cost}) in the cost term, while $U_H$, $U_\psi$, $O_V$ and $P$ do not
depend on $\nuv$. Hence, for every state $\sum_{\nuv}c_{\nuv}\ket{\nuv}$ of the parameter register,
\begin{equation}\label{eq:Uobj_on_superposition}
  \lb\bra{0}^{\otimes(a_{\mathrm{obj}}+n)}\otimes\identity\rb U_{\mathrm{obj}}
  \lb\ket{0}^{\otimes(a_{\mathrm{obj}}+n)}\otimes\sum_{\nuv\in\mathcal G}c_{\nuv}\ket{\nuv}\rb
  =\sum_{\nuv\in\mathcal G}c_{\nuv}\,b_{\nuv}\ket{\nuv},
  \qquad \abs{f_{\mathrm{obj}}(\nuv)-\alpha_{\mathrm{obj}}\,b_{\nuv}}\le\epsilon_{\mathrm{obj}},
\end{equation}
where $b_{\nuv}$ is the encoded value at the grid point $\nuv$. The normalization
$\alpha_{\mathrm{obj}}$ is the same for all $\nuv$, because $\kappa$ and $\lambda_{\mathcal G}$ are bounds
over the whole grid; this is what makes the right-hand side proportional to $F$ applied to the state.
A $\nuv$-controlled block encoding of the scalar $f_{\mathrm{obj}}(\nuv)$ is therefore the same object as
a block encoding of the diagonal operator $F$, as Corollary~\ref{cor:F-BE} states; no further operation
on $U_{\mathrm{obj}}$ is needed.

Now that we have defined the block encoding of the objective function as an amplitude (a scalar), we present our main result, which shows how to build a BE of a block-diagonal operator from the block encoding of a single scalar.
 Next, we show that we already have a block encoding of the operator $F$, but to fit the form required by the optimization algorithm, we need to renormalize.

    \begin{corollary}[Block encoding of the diagonal operator $F$]\label{cor:F-BE}
Let $U_{\mathrm{obj}}$ and $\lb\alpha_{\mathrm{obj}},a_{\mathrm{obj}},\epsilon_{\mathrm{obj}}\rb$ be as
in Theorem~\ref{thm:objective-block-encoding}, let
$f_{\max}\ge\max_{\nuv\in\mathcal G}\abs{f_{\mathrm{obj}}(\nuv)}$ and let
\begin{equation}
    F=\sum_{\nuv\in\mathcal G}\frac{f_{\mathrm{obj}}(\nuv)}{2f_{\max}}\ketbra{\nuv}{\nuv}    
\end{equation}
 be the operator
of Eq.~\eqref{eq:Fdiag}, which is a real and diagonal operator acting on the $Mb$-qubit parameter register. Then $U_F:=U_{\mathrm{obj}}$  is an
\begin{equation}\label{eq:F-parameters}
  \lb\alpha_F,\,a_F,\,\epsilon_F\rb
  =\lb\frac{\alpha_{\mathrm{obj}}}{2f_{\max}},\;\;a_{\mathrm{obj}}+n,\;\;
      \frac{\epsilon_{\mathrm{obj}}}{2f_{\max}}\rb
\end{equation}
block encoding of $F$ in the sense of Definition~\ref{def:BEstandardForm}, where the $n$-qubit
Hamiltonian register is counted among the ancillas.  The block-encoded part of $F$ is diagonal; if moreover $U_{\mathrm{qual}}$ and $U_{\mathrm{cost}}$ are the circuits of Lemmas~\ref{lem:QualityBE} and~\ref{lem:CostBE}, it is Hermitian, hence real and diagonal like the exact operator. 
One application of $U_F$ is one application of
$U_{\mathrm{obj}}$.
\end{corollary}

\begin{proof}
Basically we want to show that 
$$\tilde F := \alpha_F \big(\bra0^{\otimes a_F} \! \otimes \! \identity\big) \, U_F \, \big(\ket0^{\otimes a_F}\!\otimes\!\identity\big)=\alpha_F\sum_{\nu\in\mathcal G}\bra0^{\otimes a_F}U_{\rm obj}(\nu)\ket0^{\otimes a_F}\,\ketbra{\nu}{\nu},$$
with $\norm{F-\tilde F} \leq \epsilon_F $. We also clarify that, for $F$, the encoded operator lives on the parameter register, so $s=Mb$. The block-encoded part we want to use is $\bra0^{\otimes(a_{\rm obj}+n)}\,U_{\rm obj}(\nu)\,\ket0^{\otimes(a_{\rm obj}+n)}.$
The block $\tilde F$ is diagonal because $U_F$ acts on the parameter register only as a control on $\ket{\nuv}$. When $U_{\mathrm{qual}}$ and $U_{\mathrm{cost}}$ are the circuits of Lemmas~\ref{lem:QualityBE} and~\ref{lem:CostBE}, it is moreover Hermitian, hence real: the blocks of Lemma~\ref{lem:LogDerivBE} are of the form $(B+B^\dagger)/2$, linear combinations with weights $\abs{c_j}^2$ and squaring preserve Hermiticity, and the block of $U_{\mathrm{cost}}$ is $\cos\tilde y\,\ketbra{0}{0}$.

For $\nuv\in\mathcal G$ let
$B_{\nuv}:=\lb\bra{0}^{\otimes a_{\mathrm{obj}}}\otimes\identity\rb U_{\mathrm{obj}}(\nuv)
\lb\ket{0}^{\otimes a_{\mathrm{obj}}}\otimes\identity\rb$,  with block encoding constants $a_F=a_{\rm obj}+n$, $\alpha_F=\alpha_{\rm obj}/(2f_{\max})$, and $\Pi := \ketbra{0}{0}^{\otimes n}$, so that
$\norm{f_{\mathrm{obj}}(\nuv)\Pi-\alpha_{\mathrm{obj}}B_{\nuv}}\le\epsilon_{\mathrm{obj}}$ by
Theorem~\ref{thm:objective-block-encoding}. 
Then,  considering that $a_F=n+a_{obj}$ and that, 
for orthonormal $\ket \nuv$ we have
$\norm{\sum_{\nuv} c_{\nuv}\ketbra{\nuv}{\nuv}}=\max_{\nuv} \abs{c_{\nuv}}$  the following holds:
\begin{align}
\norm{F-\alpha_F\lb\bra{0}^{\otimes a_F}\otimes\identity\rb U_F\lb\ket{0}^{\otimes a_F}\otimes\identity\rb}
&=\norm{\sum_{\nuv\in\mathcal G}\lb\frac{f_{\mathrm{obj}}(\nuv)}{2f_{\max}}
   -\alpha_F\bra{0}^{\otimes n}B_{\nuv}\ket{0}^{\otimes n}\rb\ketbra{\nuv}{\nuv}} \nonumber\\
&=\frac{1}{2f_{\max}}\max_{\nuv\in\mathcal G}
   \abs{f_{\mathrm{obj}}(\nuv)-\alpha_{\mathrm{obj}}\bra{0}^{\otimes n}B_{\nuv}\ket{0}^{\otimes n}} \nonumber\\
&=\frac{1}{2f_{\max}}\max_{\nuv\in\mathcal G}
   \abs{\bra{0}^{\otimes n}\lb f_{\mathrm{obj}}(\nuv)\Pi-\alpha_{\mathrm{obj}}B_{\nuv}\rb\ket{0}^{\otimes n}} \nonumber\\
&\le\frac{1}{2f_{\max}}\max_{\nuv\in\mathcal G}
   \norm{f_{\mathrm{obj}}(\nuv)\Pi-\alpha_{\mathrm{obj}}B_{\nuv}} \nonumber\\
&\le\frac{\epsilon_{\mathrm{obj}}}{2f_{\max}} ,
\end{align}
using, in this order, that $U_{\mathrm{obj}}$ is block diagonal in $\nuv$ (Eq.~\eqref{eq:U_obj}),
that the norm of a diagonal operator is its largest entry in modulus together with
$\alpha_F=\alpha_{\mathrm{obj}}/(2f_{\max})$, that $\bra{0}^{\otimes n}\Pi\ket{0}^{\otimes n}=1$, that
$\abs{\bra{\phi}X\ket{\phi}}\le\norm{X}$, and Theorem~\ref{thm:objective-block-encoding}.
\end{proof}

\paragraph{What Sec.~\ref{section:HamOptimiz} receives.}
\emph{The block encoding.}
Since $0\le f_{\mathrm{qual}}\le\alpha_{\mathrm{qual}}$ (because $\abs{g_k}\le\alpha_g$, see the proof of
Lemma~\ref{lem:QualityBE}) and $0\le f_{\mathrm{cost}}\le\alpha_{\mathrm{cost}}$ (Eq.~\eqref{eq:lambda_max})
on $\mathcal G$, we have $0\le f_{\mathrm{obj}}\le\alpha_{\mathrm{obj}}$, and from here on we fix
$f_{\max}:=\alpha_{\mathrm{obj}}$ in Eq.~\eqref{eq:Fdiag}. By Corollary~\ref{cor:F-BE},
$U_F=U_{\mathrm{obj}}$ is then a
\begin{equation}\label{eq:F-parameters-fixed}
  \lb\alpha_F,\,a_F,\,\epsilon_F\rb
  =\lb\frac12,\;\;a_{\mathrm{obj}}+n,\;\;\frac{\epsilon_{\mathrm{obj}}}{2\alpha_{\mathrm{obj}}}\rb
\end{equation}
block encoding of $F$. Inserting Lemmas~\ref{lem:QualityBE} and~\ref{lem:CostBE} into
Theorem~\ref{thm:objective-block-encoding} gives
\begin{align}
  \alpha_{\mathrm{obj}}&=\cos^2\!\eta\;\frac{64}{9}\,M\kappa^2\,\bar t^{\,2}
     +\sin^2\!\eta\;M^2\nu_{\max}^2, \label{eq:alpha_obj_explicit}\\
  \epsilon_{\mathrm{obj}}&=\cos^2\!\eta\;2M\alpha_g\,\epsilon_g
     +\sin^2\!\eta\;\frac{\pi}{2}\,M^2\nu_{\max}^2\,2^{-b'} . \label{eq:eps_obj_explicit}
\end{align}
One application of $U_F$, of $U_F^\dagger$ or of controlled-$U_F$ costs the queries of
Eq.~\eqref{eq:qual_queries}, made to the oracles, to their inverses or to their controlled versions;
$U_{\mathrm{cost}}$ adds no queries.

\emph{How it is used.}
$U_F$ enters the optimization only through the potential term
$B_H(s)=e^{\beta s/m}\,2f_{\max}F$ of Definition~\ref{def:discretized_ham}, that is, through evolutions
$e^{-i\tau\,2f_{\max}F}$ with $\tau\in\RR$. We obtain them from $U_F$ by robust block-Hamiltonian
simulation (Corollary~62 of~\cite{Gilyen2019}), applied to the Hermitian operator $F$ with normalization
$\alpha_F$ and simulation time $t_F:=-2f_{\max}\tau$, so that $e^{it_FF}=e^{-i\tau\,2f_{\max}F}$.
For every $\epsilon'\in(0,1)$ it gives a unitary $V_\tau$ which is a
\begin{equation}\label{eq:V_tau}
  \lb 1,\;a_F+2,\;\epsilon'\rb\ \text{block encoding of}\ e^{-i\tau\,2f_{\max}F},
\end{equation}
using
\begin{equation}\label{eq:F_sim_cost}
  6\,\alpha_F\abs{t_F}+9\ln\lb 12/\epsilon'\rb
  \;=\;6\,\alpha_{\mathrm{obj}}\abs{\tau}+9\ln\lb 12/\epsilon'\rb
\end{equation}
applications of $U_F$ or its inverse and three of controlled-$U_F$ or its inverse, provided that
$\epsilon_F \leq \epsilon'/(2\abs{t_F})$ (like in Cor~62~of\cite{Gilyen2019}), that is,
\begin{equation}\label{eq:eps_obj_requirement}
  \epsilon_{\mathrm{obj}}
  =\cos^2\!\eta\,\epsilon_{\mathrm{qual}}+\sin^2\!\eta\,\epsilon_{\mathrm{cost}}
  \le\frac{\epsilon'}{2\abs{\tau}} .
\end{equation}

The tuples of Eqs.~\eqref{eq:F-parameters-fixed} and~\eqref{eq:V_tau} describe different operators.
The first belongs to the Hermitian operator $F$, which $U_F$ encodes with normalization $\alpha_F=1/2$.
The second belongs to the evolution $e^{-i\tau\,2f_{\max}F}$: its normalization is $1$ because the evolution
is unitary, so that the encoded block of $V_\tau$ is $\epsilon'$-close to it. Its two additional ancillas
are those of the simulation circuit (Theorem~58 of~\cite{Gilyen2019}). We never need, and never build, a
block encoding of $F$ itself with normalization $1$.

Corollary~62 of~\cite{Gilyen2019} holds for every normalization $\alpha>0$. The simulation circuit acts on the
encoded block, which is $F/\alpha_F$ up to the error $\epsilon_F/\alpha_F$ and whose eigenvalues $x$ lie in
$[-1,1]$, with polynomials that approximate $\cos\lb\alpha_Ft_F\,x\rb$ and $\sin\lb\alpha_Ft_F\,x\rb$
(Lemma~57 of~\cite{Gilyen2019}). Each eigenvalue $\alpha_Fx$ of $F$ is thus mapped to $e^{it_F\alpha_Fx}$,
which gives $e^{it_FF}$: the normalization only rescales the time. Its only effect is on the cost, because the
degree of the polynomials, and hence the number of applications of $U_F$, grows with $\alpha_F\abs{t_F}$
rather than with $\norm{F}\abs{t_F}$. In Ref.~\cite{Catli2025_Optimization} the same step is carried out with
normalization $2/\pi$.
For the same reason $f_{\max}$ is only a convention: Eqs.~\eqref{eq:F_sim_cost}
and~\eqref{eq:eps_obj_requirement} contain $\alpha_F\cdot2f_{\max}=\alpha_{\mathrm{obj}}$ and
$\epsilon_F\cdot2f_{\max}=\epsilon_{\mathrm{obj}}$ only, for every admissible $f_{\max}$.
Amplifying $U_F$ would not help either: uniform singular value amplification by a factor $\gamma$
(Theorem~30 of~\cite{Gilyen2019}) uses $O\lb\gamma\log(\gamma/\epsilon)\rb$ applications of $U_F$, which
cancels the gain, and the dependence on $\alpha_F\abs{t_F}$ cannot be improved in this access model
(Corollary~60 of~\cite{Gilyen2019}). The price of the construction is therefore that the cost scales with
$\alpha_{\mathrm{obj}}$, and not with $\max_{\nuv\in\mathcal G}f_{\mathrm{obj}}(\nuv)\le\alpha_{\mathrm{obj}}$.

\emph{Precision.}
In the algorithm of Catli et al.~\cite{Catli2025_Optimization} the value of $\tau$ is read from a register, and the
evolution is applied as
$\widetilde Q\in O\lb\log\lb\frac{m}{\beta}e^{\beta t/m}\,\alpha_{\mathrm{obj}}\,\alpha_{A_H}S/\epsilon\rb\rb$
controlled pieces $V_{\tau_q}$, one for each bit of that register, whose $\tau_q$ sum to
$O\lb\frac{m}{\beta}e^{\beta t/m}\rb$ and whose product is implemented to error
$\epsilon'\in\Theta\lb\epsilon/(\alpha_{A_H}S)\rb$ (proof of Lemma~20 there). The errors of the pieces add up: the part due to $\epsilon_{\mathrm{obj}}$ is at most $\epsilon_{\mathrm{obj}}\sum_q\abs{\tau_q}\le\epsilon_{\mathrm{obj}}\tau_{\max}$, as for a single evolution, while the simulation part of each piece must be accurate to $\epsilon'/(2\widetilde Q)$ (Theorem~58 of~\cite{Gilyen2019} with that precision), which costs $9\ln(12\widetilde Q/\epsilon')$ instead of $9\ln(12/\epsilon')$ queries per piece; here $t$ and $\epsilon$ are the
evolution time and the error of the friction dynamics and $S\in\Theta\lb\alpha_{A_H}t\rb$ is its number of
time segments. Eq.~\eqref{eq:eps_obj_requirement} then becomes the condition on
$\epsilon_{\mathrm{obj}}$ of Eq.~\eqref{eq:eps_F_requirement}.
Meeting it constrains the inputs: by Eqs.~\eqref{eq:alpha_qual} and~\eqref{eq:eps_Dbar},
\begin{equation}\label{eq:eps_obj_inputs}
  \epsilon_{\mathrm{obj}}\;\ge\;\cos^2\!\eta\;\frac{512}{9}\,M\kappa^2\,\bar t^{\,2}\,
  \Lambda\sqrt{2\epsilon_H+2\epsilon_\psi}\,,
\end{equation}
so for $\eta<\pi/2$ a target $\epsilon_{\mathrm{obj}}$ requires
$\epsilon_H,\epsilon_\psi\in O\lb\lb\epsilon_{\mathrm{obj}}/(M\kappa^2\bar t^{\,2}\Lambda)\rb^{2}\rb$,
while $\epsilon_{\mathrm{inv}}$, $\epsilon_{\mathrm{Riem}}$, $\epsilon_V$, $\epsilon_t$ and $2^{-b'}$ enter
linearly. Of these, $\epsilon_H$ and $\epsilon_{\mathrm{inv}}$ affect the query counts of
Eq.~\eqref{eq:qual_queries}, and only through $\log(1/\epsilon_H)$ and
$\Lambda=O\lb\kappa\log(\kappa/\epsilon_{\mathrm{inv}})\rb$; $\epsilon_{\mathrm{Riem}}$ and $2^{-b'}$ cost
qubits but no queries; and $\epsilon_\psi$, $\epsilon_V$ and $\epsilon_t$ are requirements on the given
$U_\psi$, $O_V$ and $P_t$. The resulting counts are stated in Corollary~\ref{cor:Optimization-H} and derived also in App.~\ref{app:Optim_with_F}.

\section{Coherent Hamiltonian Optimization}\label{section:HamOptimiz}

We now go further by explicitly expressing the Hamiltonian optimization protocol.  It combines the cost of one application of $U_F$ (Corollary~\ref{cor:F-BE} and Eq.~\eqref{eq:qual_queries}) with the number of applications that the coherent optimizer of Catli et al.\ needs for a convex quadratic objective (Theorem~38 of~\cite{Catli2025_Optimization}).
We count calls to the block encoding $U_F$ rather than to a phase oracle $O^{(\mathrm{p})}_{f}$. App.~\ref{app:Optim_with_F} shows that Catli et al. \'s bound then holds with the same $\widetilde O$ scaling, with their bound on $f_{\max}$ replaced by $\alpha_{\mathrm{obj}}$.

\begin{corollary}[Coherent optimization of Hamiltonian dynamics]\label{cor:Optimization-H}
Let $\mathcal G$, $h_\nu$, $\nu_{\max}$ be as in Eq.~\eqref{eq:grid} and assume, as in Problem~\ref{prob:main}, that on the search box we have
\begin{equation}\label{eq:quadratic-form}
  f_{\rm obj}(\nuv)=f_{\rm obj}(\nuv^*)+\lb\nuv-\nuv^*\rb^{\intercal}A\lb\nuv-\nuv^*\rb,
  \quad  \textrm{with } \quad A:=\tfrac12\nabla^2_{\nuv}f_{\rm obj}\succ0 ,
\end{equation}
where $\nabla^2_{\nuv}f_{\rm obj}$ has smallest and largest eigenvalues $\sigma_{\min}$ and $\sigma_{\max}$, both real and positive, known up to constant factors.
Let $U_F$ be the block encoding of $F$ of Eq.~\eqref{eq:F-parameters-fixed},
\begin{equation}
  \lb\alpha_F,a_F,\epsilon_F\rb=\lb\tfrac12,\;a_{\mathrm{obj}}+n,\;\frac{\epsilon_{\mathrm{obj}}}{2\alpha_{\mathrm{obj}}}\rb,
  \qquad f_{\max}=\alpha_{\mathrm{obj}} .
\end{equation}
Let the initial state of the parameter register, with mean $\nuv_0=\muv$, satisfy the two discretization conditions of Theorem~38 of~\cite{Catli2025_Optimization}, let $\chi_0$ be as in Definition~35 there, and let $\alpha_{A_H}$ be as in Definition~\ref{def:discretized_ham} with $m=1$.
Let $\epsilon>0$, $\delta\in(0,1)$ and suppose that
\begin{equation}\label{eq:eps_obj_final}
\epsilon_{\mathrm{obj}}\le\epsilon_{\mathrm{obj}}^{\star},\qquad
  \frac{1}{\epsilon_{\mathrm{obj}}^{\star}}\in\widetilde O\lb \frac{\alpha_{A_H}^2\,M\,\sigma_{\max}^2\,\nu_{\max}^2\,\chi_0}{\epsilon^2\,\sigma_{\min}^2}\rb,
\end{equation}
where $\epsilon_{\mathrm{obj}}^{\star}:=\frac{\tilde\epsilon}{32\,\alpha_{A_H}S\,\tau_{\max}}$,
in which $\tilde\epsilon$ is the error allowed for the whole time-dependent simulation in Lemma~20 of~\cite{Catli2025_Optimization} (denoted $\epsilon$ there), $S$ is the number of time segments of the time-dependent Hamiltonian simulation, as in their Lemma~13, and $\tau_{\max}$ is the upper bound of the time-integrated weight of the potential component in the friction Hamiltonian and is formally defined in the proof. 
Then there is a quantum algorithm that outputs $\nuv'\in\mathcal G$ such that
$\abs{f_{\rm obj}(\nuv')-f_{\rm obj}(\nuv^*)}\le\epsilon$ with probability at least $1-\delta$, using
\begin{equation}\label{eq:N-opt}
  N_{\rm opt}\in\widetilde O\lb\frac{\alpha_{\mathrm{obj}}}{\epsilon}\,
  \frac{\sigma_{\max}}{\sigma_{\min}^2}\,\alpha_{A_H}\,\chi_0\,\log\frac1\delta\rb
\end{equation}
calls to controlled-$U_F$ and its inverse. With $\alpha_{A_H}\in O\lb M/h_\nu^2\rb$ and
$\chi_0\in\Theta\lb\sigma_{\min}\norm{\nuv_0-\nuv^*}^2\rb$,
\begin{equation}\label{eq:N-opt-simple}
  N_{\rm opt}\in\widetilde O\lb\frac{M\,\alpha_{\mathrm{obj}}}{h_\nu^2\,\epsilon}\,
  \frac{\sigma_{\max}}{\sigma_{\min}}\,\norm{\nuv_0-\nuv^*}^2\log\frac1\delta\rb .
\end{equation}
By Eq.~\eqref{eq:qual_queries}, this amounts to
$\widetilde O\lb\kappa\lb1+\alpha_H t_{\max}\rb N_{\rm opt}\rb$ calls to $U_H$,
$\widetilde O\lb\kappa\lb1+\alpha_{\Hc} t_{\max}\rb N_{\rm opt}\rb$ to $U_{\Hc}$,
$\widetilde O\lb\kappa N_{\rm opt}\rb$ to $U_\psi$ and $O\lb N_{\rm opt}\rb$ to $O_V$ and $P_t$,
with $\alpha_{\mathrm{obj}}$ given in Eq.~\eqref{eq:alpha_obj_explicit}.
\end{corollary}

\begin{proof}
    We apply Theorem~38 of~\cite{Catli2025_Optimization} with the following naming adapted to out own $N\to M$, $n\to b$, $\bx\to\nuv$,
$h_x\to h_\nu$, $x_{\max}\to\nu_{\max}$, $c=f_{\rm obj}(\nuv^*)$, also they use $\lambda$ instead of $\sigma$ where $$\lambda_{\min/\max} = \tfrac{1}{2}\,\sigma_{\min/\max},$$ $m=1$ and $\beta\in\Theta\lb\sqrt{\lambda_{\min}}\rb$,
and change one step only: the block encoding of $F$.

\emph{Block encoding.}

 In the proof of Lemma~20 of~\cite{Catli2025_Optimization}, $f$ enters only through
the evolutions $e^{-i\tau\,2f_{\max}F}$ with $\abs{\tau}\le\tau_{\max}:=\frac{m}{\beta}e^{\beta t^*/m}$, each
needed to error $\epsilon':=\tilde\epsilon/(16\alpha_{A_H}S)$, where $\tilde\epsilon$ is the error of the
simulated friction dynamics and $S\in\Theta\lb\alpha_{A_H}t^*\rb$. There they are built from a
$\lb 2/\pi,2,\cdot\rb$ block encoding of $F$; we use $U_F$ instead.
For $\tau\in\RR$ let $t_F:=-2f_{\max}\tau$, so that $e^{it_FF}=e^{-i\tau\,2f_{\max}F}$, and let $V_\tau$ be
the unitary on the parameter register and $a_F+2$ ancillas given by the circuit of Corollary~62
of~\cite{Gilyen2019}, applied to $U_F$ with time $t_F$ and precision $\epsilon'$
(Eq.~\eqref{eq:V_tau}). It uses
\begin{equation}
  6\,\alpha_F\abs{t_F}+9\ln\frac{12}{\epsilon'}
  =6\,\alpha_{\mathrm{obj}}\abs{\tau}+9\ln\frac{12}{\epsilon'}
\end{equation}
calls to $U_F$ or $U_F^\dagger$ (Eq.~\eqref{eq:F_sim_cost}). We now show that $V_\tau$ is a
$\lb 1,\,a_F+2,\,\epsilon'\rb$ block encoding of $e^{it_FF}$.

\emph{Error} 
\begin{equation}
  \widetilde F:=\alpha_F\lb\bra{0}^{\otimes a_F}\otimes\identity\rb U_F\lb\ket{0}^{\otimes a_F}\otimes\identity\rb,
  \qquad
  \widetilde V_\tau:=\lb\bra{0}^{\otimes(a_F+2)}\otimes\identity\rb V_\tau\lb\ket{0}^{\otimes(a_F+2)}\otimes\identity\rb
\end{equation}
be the encoded blocks of $U_F$ and $V_\tau$, where $\identity$ acts on the parameter register. By
Corollary~\ref{cor:F-BE}, $\widetilde F$ is Hermitian (real and diagonal) and $\norm{F-\widetilde F}\le\epsilon_F$.
Then

\begin{align}
  \norm{\widetilde V_\tau-e^{it_FF}}
  &\le\norm{\widetilde V_\tau-e^{it_F\widetilde F}}+\norm{e^{it_F\widetilde F}-e^{it_FF}} \nonumber\\
  &\le\frac{\epsilon'}{2}+\abs{t_F}\,\norm{\widetilde F-F} \nonumber\\
  &\le\frac{\epsilon'}{2}+2f_{\max}\abs{\tau}\,\epsilon_F \nonumber\\
  &=\frac{\epsilon'}{2}+\abs{\tau}\,\epsilon_{\mathrm{obj}}
  \;\le\;\epsilon'
  \qquad\text{if}\quad\epsilon_{\mathrm{obj}}\le\frac{\epsilon'}{2\tau_{\max}} ,
\end{align}
using, in this order, the analyst trick (adding and subtracting $e^{it_F\widetilde F}$) with the triangle inequality, Theorem~58 of~\cite{Gilyen2019} applied to the Hermitian $\widetilde F$ with precision $\epsilon'/2$ together with Lemma~61 of~\cite{Gilyen2019} for the Hermitian pair $\widetilde F, F$,
Corollary~\ref{cor:F-BE}, and $2f_{\max}\epsilon_F=\epsilon_{\mathrm{obj}}$.
With $\tilde\epsilon\in\Theta\lb\epsilon/(\lambda_{\max}M\nu_{\max}^2)\rb$ (for $\epsilon$ small enough, Eq.~(G25) there),
$t^*\in\widetilde O\lb\lambda_{\min}^{-1/2}\rb$ and
$e^{\beta t^*/m}\in\widetilde O\lb\lambda_{\max}\chi_0/(\lambda_{\min}\epsilon)\rb$
(proof of Theorem~38 of~\cite{Catli2025_Optimization}), it suffices that
\begin{equation}
  \frac{1}{\epsilon_{\mathrm{obj}}}\ge\frac{32\,\alpha_{A_H}S\,\tau_{\max}}{\tilde\epsilon}
  \in\widetilde O\lb\alpha_{A_H}^2\cdot\frac{1}{\lambda_{\min}}\cdot
  \frac{\lambda_{\max}\chi_0}{\lambda_{\min}\epsilon}\cdot
  \frac{\lambda_{\max}M\nu_{\max}^2}{\epsilon}\rb ,
\end{equation}
which is Eq.~\eqref{eq:eps_obj_final}; before inserting the bounds on $S$, $\tau_{\max}$ and
$\tilde\epsilon$ it is the condition of Eq.~\eqref{eq:eps_F_requirement} in
App.~\ref{app:Optim_with_F}. All other error terms are those of Theorem~38.

\emph{Queries.} 

The friction dynamics uses $\widetilde O\lb\alpha_{A_H}t^*\rb$ oracles
$\widetilde{\hamt}_j$ (Lemmas~13 and~22 of~\cite{Catli2025_Optimization}), each of which uses
$6\alpha_{\mathrm{obj}}\tau_{\max}+9\widetilde Q\ln\lb12\widetilde Q/\epsilon'\rb\in\widetilde O\lb\alpha_{\mathrm{obj}}\,\tau_{\max}\rb$ calls to controlled-$U_F$ (for $\alpha_{\mathrm{obj}}\tau_{\max}\ge1$), and it
is repeated $O\lb\log(1/\delta)\rb$ times:
\begin{align}
  N_{\rm opt}
  &\in\widetilde O\lb\alpha_{A_H}t^*\cdot\alpha_{\mathrm{obj}}\,\frac{m}{\beta}e^{\beta t^*/m}
     \cdot\log\frac1\delta\rb \nonumber\\
  &\subseteq\widetilde O\lb\alpha_{A_H}\cdot\frac{1}{\lambda_{\min}}\cdot\alpha_{\mathrm{obj}}\cdot
     \frac{\lambda_{\max}\chi_0}{\lambda_{\min}\epsilon}\cdot\log\frac1\delta\rb ,
\end{align}
which is Eq.~\eqref{eq:N-opt} and coincides with Eq.~\eqref{eq:N_opt_alpha_obj} of
App.~\ref{app:Optim_with_F}: the bound of Theorem~38 with its last substitution
$f_{\max}\in O\lb N\lambda_{\max}x_{\max}^2\rb$ replaced by $2\alpha_Ff_{\max}=\alpha_{\mathrm{obj}}$.
Each $U_F$ is one $U_{\mathrm{obj}}$ (Corollary~\ref{cor:F-BE}), whose oracle cost is
Eq.~\eqref{eq:qual_queries}.

\end{proof}

The form of Eq.~\eqref{eq:quadratic-form} is an assumption on $f_{\rm obj}$, not a consequence of the
block encoding, which holds for any $f_{\rm obj}$. It is the leading order of $f_{\rm obj}$ around a
stationary point $\nuv_L$ of $L$ inside one ortant with signs $\vec s$, where
$A=\cos^2(\eta) H_L^2 + \sin^2(\eta) \vec s \, \vec{s}^{\intercal}$ and $H_L=\nabla^2_{\nuv}L(\nuv_L)$.

\paragraph{Explicit scaling.}
Inserting Eq.~\eqref{eq:alpha_obj_explicit} and $\nuv_0=\muv$ (assuming $M_c=M$) into Eq.~\eqref{eq:N-opt-simple} gives, for $\alpha_Ht_{\max}\ge1$, the total number of calls to $U_H$,
\begin{equation}\label{eq:QH-total}
  \widetilde O\lb\kappa\,\alpha_Ht_{\max}\,N_{\rm opt}\rb
  =\widetilde O\lb\frac{M^2\,\alpha_Ht_{\max}}{h_\nu^2\,\epsilon}\,
  \frac{\sigma_{\max}}{\sigma_{\min}}\,\norm{\muv-\nuv^*}^2
  \lbs\cos^2\!\eta\;\kappa^3\,\bar t^{\,2}+\sin^2\!\eta\;\kappa\,M\nu_{\max}^2\rbs\log\frac1\delta\rb ,
\end{equation}
and the same expression with $\alpha_H$ replaced by $\alpha_{\Hc}$ for $U_{\Hc}$.
Three worst-case quantities enter. The bound $\kappa$ of Eq.~\eqref{eq:kappa} holds on the whole grid and contributes $\kappa^3$ when the quality term dominates $\alpha_{\mathrm{obj}}$, and $\kappa$ otherwise. The normalization $\alpha_{\Hc}$ is the largest one-norm on the grid (Eq.~\eqref{eq:controlledHc}), so the query count of every candidate evolution is set by $\alpha_{\Hc}t_{\max}\ge M\nu_{\max}t_{\max}\ge\lambda(\muv)\,t_{\max}$ and not by the one-norm of the candidate. The grid spacing enters as $1/h_\nu^2=4^{b-1}/\nu_{\max}^2$ (Eq.~\eqref{eq:grid}). The quantities $\sigma_{\min}$, $\sigma_{\max}$ and $\norm{\muv-\nuv^*}$ are properties of $f_{\rm obj}$ that we do not bound here.

\paragraph{Break-even.}
Compression is a one-time cost, and it pays off only if later simulations save more queries than the optimization uses. Suppose that the application runs $N_{\rm orc}$ evolutions of duration $\abs{t}$ under $\Hc(\nuv')$ instead of $H$, on states for which $\Hc(\nuv')$ remains accurate, and let $r:=1-\lambda(\nuv')/\lambda(\muv)$ be the relative reduction of the one-norm. By Eq.~\eqref{eq:cost} the saving is of order $N_{\rm orc}\,r\,\lambda(\muv)\abs{t}$ queries. By Corollary~\ref{cor:Optimization-H} the optimization uses $\widetilde O\lb\kappa\lb\alpha_H+\alpha_{\Hc}\rb t_{\max}N_{\rm opt}\rb$ queries to $U_H$ and $U_{\Hc}$ for $\alpha_Ht_{\max}\ge1$. Counting a query to $U_H$, to $U_{\Hc}$ and to the block encoding used by the application as the same unit, the compression pays for itself once
\begin{equation}\label{eq:crossover}
  N_{\mathrm{orc}}\;\gtrsim\;\frac{\kappa\,N_{\rm opt}}{r}\;
  \frac{\lb\alpha_H+\alpha_{\Hc}\rb t_{\max}}{\lambda(\muv)\abs{t}} ,
\end{equation}
up to the logarithmic factors hidden in $\widetilde O$. If $U_H$ is the LCU block encoding of Eq.~\eqref{eq:full_H}, then $\alpha_H=\lambda(\muv)$, and since $\alpha_{\Hc}\ge M\nu_{\max}\ge\lambda(\muv)$ the right-hand side is at least $2\kappa N_{\rm opt}t_{\max}/\lb r\abs{t}\rb$. Corollary~\ref{cor:Optimization-H} does not determine $r$; App.~\ref{app:numerics} numerically estimates $r$ for some small systems.

\section{Conclusion}
The one-norm of the Hamiltonian sets the cost of many quantum simulation algorithms, and its reduction is of central importance also for dynamics simulation. 
Here, we have shown that Hamiltonian one-norm compression can be formulated as a coherent optimization problem, and we have bounded its end-to-end query cost in Corollary~\ref{cor:Optimization-H}, which gives an $\tilde O$ scaling cost inversely proportional to the error $\epsilon $ and directly dependent on the size of the compressed space $M$, while keeping it independent from the number of states in the training set $N_\psi$ and the number of training times $N_t$. 
The gradient in the loss function of Theorem~\ref{thm:objective-block-encoding} is obtained without finite differences: Duhamel's formula writes the derivative of each echo amplitude as an integral over the time evolution, and collecting the quadrature nodes in a clock register (Lemma~\ref{lem:IntegralBE} and Corollary~\ref{cor:DerivOverlapBE}) block encodes it with one evolution under $H$ and three under $\Hc$, independently of the number of nodes, expressing it in terms of products and sums of block encodings, as in~\cite{Huang2025_alchemist}. Our result assumes that the overlap amplitudes are bounded below, $\abs{A_{i,j}} \geq 1/\kappa$, for all training times, training states, and points on the optimization grid.  This assumption becomes increasingly restrictive as $t_{\max}$ grows, since the overlap $\abs{A_{i,j}}$ is a Loschmidt echo and may become small at longer evolution times.
Moreover, when the quality term dominates the normalization, the resulting query complexity scales as $\kappa^3$, making even moderate deterioration of the lower bound expensive; otherwise it is linear in $\kappa$. What remains unresolved is how tight this sufficient condition is for physically relevant Hamiltonians, how $\kappa$ behaves over practically useful model classes and whether weaker constructions can avoid requiring a single grid-wide lower bound. 
A further caveat needs to be made about one component of the speed up which is established by the assumed structure of the optimization landscape~\cite{Wesolswki2026_SpeeLim}.
The Catli et al. assumption that $f_{\rm obj}$ is strictly convex and quadratic, is unlikely to hold in its current formulation for problems of practical interest. 
The cost term adds curvature along a single direction only, so if two or more independent coefficient changes leave the training echoes unchanged to leading order (the very freedom that compression exploits), the Hessian is singular, $\sigma_{\min}=0$, and the bound of Corollary~\ref{cor:Optimization-H} no longer applies. Our small-system numerics do not test this assumption; a strictly convex regularizer, such as $\gamma\norm{\muv-\nuv}_2^2$, would restore strict convexity near the optimum, at the cost of bias toward $\muv$~\cite{Hoerl1970Ridge, Zou2005ElasticNet, Rockafellar1976Prox}. The present model class also limits what can be claimed about compression: we fix $V_k=U_k$ and optimize only the associated coefficients. 
A natural next step is thus a change of representation, which would address these limitations and the convexity issue at once. For example, a basis adapted to the training states, built from factorized or symmetry-adapted operators~\cite{Berry2019DF, Lee2021THC, Loaiza2023BLISS, Patel2025BLISSLP}, would leave fewer coefficients that the training amplitudes cannot resolve, and therefore fewer flat directions in $f_{\rm obj}$.
In this form, our coherent optimization scheme would compose with established classical compression techniques rather than compete with them: classical structure would define an efficient parameterized representation. In contrast, the coherent loss would optimize that representation for the application's relevant dynamics. Two developments would most directly strengthen our method's practicality. First, an end-to-end resource estimate for a standard benchmark problem that reports both Toffoli and logical-qubit counts for the compression and compares them with the resources saved in the target application. This would turn the asymptotic break-even condition of Eq.~\eqref{eq:crossover} into numbers and determine whether it is met at relevant problem sizes~\cite{Santagati2024_drug}. Second, the coherent oracle chain developed here is not specific to Hamiltonian compression. The same primitives can evaluate more general dynamics-based losses, including those arising in Hamiltonian learning~\cite{Abbas2025, wang2017experimental, Zhang2014HamIdent}, or an automated exploration of new representations of the Hamiltonian we want to compress~\cite{Flynn_2022, Gentile2020LearningExperiments}. A related direction is directly learning quantum circuits for accelerated simulation, recently demonstrated on hardware~\cite{Huang2025_Gen}.

Regarding applications, the method's value depends on the one-norm reduction it achieves. Several protocols, ranging from molecular dynamics to the computation of thermodynamic properties and molecular observables, call a Hamiltonian simulation oracle many times~\cite{Simon2024Liouv, Gonzalez-Conde2023MixedQuantumSemiclassical, Huang2025_alchemist, Gunther2026BioFreeEnergy, Steudtner2023faulttolerant, Obrien2022_forces, Santagati2024_drug}. In such protocols, the one-time optimization cost is spread over these calls, and Eq.~\eqref{eq:crossover} shows that the break-even number of calls is inversely proportional to the relative one-norm reduction. Because $\Hc$ is constrained only by the overlaps of the training states, the method fits applications that evolve a known, restricted family of states for a bounded time. Our small-system numerics in App.~\ref{app:numerics} are consistent with this: training states spanned by the two lowest eigenstates allow the largest reductions, Hartree--Fock-based states smaller ones, and product states that populate many eigenstates of the spin chains almost none. The most natural first targets are therefore real-time simulations that start from a structured, easily prepared state, such as chemical and electron dynamics~\cite{Kassal2008ChemDynamics, Ollitrault2020Nonadiabatic, Babbush2023ElectronDynamics} or stopping-power calculations~\cite{Rubin2024StoppingPower}, in which the same evolution is repeated many times to estimate observables. We expect less compression in thermal-state preparation~\cite{Temme2011QuantumMetropolis, Chowdhury2017Gibbs, Chen2023ThermalPrep, Holmes2022quantumalgorithms}, which explores many eigenstates over a wide energy range, and in phase estimation~\cite{Lee2021THC,vonBurg2021Catalysis}, which needs a long training window and for which the echo fixes the spectrum on the training states only up to a constant shift. Coupled quantum--classical dynamics~\cite{Simon2024Liouv} would require extending the compression from a single Hamiltonian to a family parameterized by the nuclear coordinates.
In short, the main value of this approach is that it trades a worst-case guarantee for a lower cost of Hamiltonian simulation when we know which states and at what times we want to perform the evolution.

\begin{acknowledgments}
The authors thank Clemens Utschig-Utschig for useful comments and feedback on this work.
N.W. thanks the U.S. Department of Energy, Office of Science, National Quantum Information Science Research Centers, Codesign Center for Quantum Advantage (C2QA) under Contract No. DE- SC0012704 (PNNL FWP 76274).
N.W. is also supported by PNNL’s Quantum Algorithms and Architecture for Domain Science
(QuAADS) Laboratory Directed Research and Development (LDRD) Initiative. The Pacific Northwest National Laboratory is operated by Battelle for the U.S. Department of Energy under Contract DE-AC05 76RL01830. 
N.W. also acknowledges support from Google Inc., and N.W. and S.S. acknowledge support from Boehringer Ingelheim Inc. 

\textbf{Disclaimer}
This paper, including the formal statements and their proofs have been written by humans, however AI models Fable 5.2 and Opus 5.5 have been used to verify the proofs, translate them into LEAN, review the manuscript and to generate the code used in the numerics section. LEAN code and report will be made available with future versions of the manuscript. 
\end{acknowledgments}

\bibliographystyle{unsrt}
\bibliography{biblio}

\newpage
\addtocontents{toc}{\protect\setcounter{tocdepth}{-1}}
\clearpage 
\appendix

\section{Calculation of the quality part of the objective function}\label{ap:QualityObjFunc}

\subsection{Likelihood and log-likelihood}

The log-likelihood indicates how well our compressed Hamiltonian evolution approximates the state evolved using the full Hamiltonian. Of course, we will have a different likelihood value for each initial state $\ket{\psi_j}$ for all $0<j\leq N_\psi$. 
We define a time evolution $t_i$ and for each of these:
\begin{align}
        e^{-i H (\vec{\mu})  t_i} \ket{\psi_j} \rightarrow & \textrm{state evolved with the full Hamiltonian}  \\
        e^{-i H_\mathrm{c}(\vec{\nu}) t_i} \ket{\psi_j}\rightarrow & \textrm{state evolved with the compressed Hamiltonian}
\end{align}

Now we can define the likelihood function for the $i-th$ time  with $i \in \lbs 0, 1,  \ldots, N_{t}-1 \rbs$ and for a specific compressed representation $\vec{\nu}= \lbc \nu_0, \ldots \nu_{M-1}\rbc $:
\begin{equation}\label{eq:loglikcomponent}
    P_{ij}(\vec{\nu}) = |
\bra{\psi_j}  e^{i H_\mathrm{c}(\vec{\nu}) t_i}e^{-i H(\vec{\mu})   t_i}    \ket{\psi_j}|^2 =  | \expvali|^2 .
\end{equation}
So now, if we consider the cumulative likelihood for all the time steps, assuming that the likelihoods $    P (\vec{\nu}, t_i) $ are independent for all $i$, and consider also all the observations at different time steps to be independent from each other:
$$
P_j(\vec{\nu})= \prod_{i=0}^{N_t-1} P_{ij}(\vec{\nu}).
$$

So maximizing the cumulative likelihood means we are not optimizing for a single specific evolution time. Still, we are optimizing the product of all likelihoods for the $N$ time steps we are interested in.

With this notation, we mean that the likelihood function is dependent on all the parameters of our reduced/compressed Hamiltonian 
$$ P_{ij} (\vec{\nu}) = P_{ij} (\nu_0,\nu_1, \ldots, \nu_{M-1}).$$

We use the logarithm because it turns the product of likelihoods into a sum and keeps the gradient well scaled where the likelihood is small.

We can write the cumulative log-likelihood:
\begin{equation}\label{eq:loglikel}
    \log P_j(\vec{\nu}) = \sum_{i=0}^{N_t-1} \log \lb| \expvali|^2  \rb.
\end{equation} 
This logarithm can be problematic to compute on a quantum computer. Still, we have two possible routes: either we simplify it, or we exploit a series expansion to represent it in polynomial form.

A better approach, which does not involve the computation of the logarithm, will be to look at the derivative of the log likelihood, which is well defined because $P_{ij}>0$ on the grid (Eq.~\eqref{eq:kappa}):
\begin{equation}
    \vec{\nabla}_{\nu} (\log P_{ij} (\vec{\nu})) = \lbc \frac{\partial \log P}{\partial \nu_0}, \cdots   \frac{\partial \log P}{\partial \nu_k} \cdots  \frac{\partial \log P}{\partial \nu_{M}} \rbc.
\end{equation}

\newpage

\newpage

\subsection{Squared derivative of the log-likelihood}\label{app:sq_der_LogLikel}

The quality part of the objective function measures how well the compressed Hamiltonian $\Hc (\vec{\nu})$ reproduces the dynamics of the true Hamiltonian $H$. For the averaged log-likelihood $L(\vec{\nu})= \mathbb{E}_{i,j}\log(P_{i,j})$  we express the quality term as the squared $2$-norm of the gradient of the averaged log-likelihood $L(\vec{\nu}) $:

\begin{align}
\norm{\nabla_{\nuv}L(\nuv)}_2^{2} \nonumber
&=\norm{\nabla_{\vec{\nu}}\,\mathbb{E}_{i,j}\log\lb\abs{
   \bra{\psi_j} e^{i H t_i}\, e^{-i H_\mathrm{c}(\vec{\nu}) t_i}\ket{\psi_j}}^2\rb}_2^2 \\
&= \norm{\frac{1}{C}\lbc \sum_{j=0}^{N_\psi -1}\sum_{i=0}^{N_t-1}
   \frac{\partial \log(P_{i,j})}{\partial \nu_0}, \cdots,
   \sum_{j=0}^{N_\psi -1}\sum_{i=0}^{N_t-1}
   \frac{\partial \log(P_{i,j})}{\partial \nu_{M-1}} \rbc}_2^2 \\
&=\frac{1}{C^2}\sum_{k=0}^{M-1}\abs{\sum_{j=0}^{N_\psi -1}
   \sum_{i=0}^{N_t-1}\frac{\partial\log(P_{i,j})}{\partial \nu_k}}^2,
\end{align}
where$C^2=  N_\psi^2 N_t^2$ is a normalization constant arising from the average $\mathbb{E}_{i,j}$ over the $N_\psi$ reference states and the $N_t$ time points, and $M$ is the number of parameters of the compressed Hamiltonian. In this section, we derive a closed, block-encodable expression for a single term in the sum; that is, we derive the derivative of the log-likelihood, $\frac{\partial}{\partial \nu_k } \log(P_{i,j})$,
with respect to a single parameter $\nu_k$ of the compressed Hamiltonian
$\Hc (\vec{\nu})$. The probability $P_{ij}$ measures how well the compressed
dynamics reproduces the true dynamics: it is the overlap, at time $t_i$,
between the reference state $\ket{\psi_j}$ evolved under the true Hamiltonian
$H$ and the same state evolved under $\Hc (\vec{\nu})$.
Expanding $P_{ij}$ yields
\begin{align}
    P_{ij} &= \abs{\bra{\psi_j} e^{iHt_i} \; e^{-i\Hc (\vec{\nu}) t_i} \ket{\psi_j}}^2
    \label{eq:P_def}\\
    &= \bra{\psi_j} e^{i\Hc  (\vec{\nu})t_i} e^{-iHt_i} \ketbra{\psi_j}{\psi_j}
       e^{iHt_i} e^{-i\Hc  (\vec{\nu})t_i} \ket{\psi_j}.
    \label{eq:P_expanded}
\end{align}
We introduce the transition amplitude and its complex conjugate,
\begin{align}
    A_{ij} = \bra{\psi_j}\, e^{iHt_i}\, e^{-i\Hc  (\vec{\nu})t_i}\, \ket{\psi_j},
    & &
    A_{ij}^\star = \bra{\psi_j}\, e^{i\Hc  (\vec{\nu})t_i}\, e^{-iHt_i}\, \ket{\psi_j},
\end{align}
so that $P_{ij} = A_{ij}^\star A_{ij} = \abs{A_{ij}}^2$.
The corresponding log-likelihood is
\begin{equation}\label{eq:logP}
    \log(P_{ij}) =\log( A_{ij}^\star A_{ij}) = \log \lb\bra{\psi_j} e^{i\Hc  (\vec{\nu})t_i} e^{-iHt_i}
    \ketbra{\psi_j}{\psi_j}e^{iHt_i} e^{-i\Hc  (\vec{\nu})t_i}\ket{\psi_j} \rb.
\end{equation}

Taking the derivative, applying the chain rule for the logarithm and then the
product rule to the two scalar factors, yields
\begin{align}
    \frac{\partial}{\partial \nu_k } \log(P_{i,j})
    =& \frac{\partial}{\partial \nu_k } \log \lb\bra{\psi_j} e^{i\Hc  (\vec{\nu})t_i}
       e^{-iHt_i}\ketbra{\psi_j}{\psi_j}e^{iHt_i} e^{-i\Hc  (\vec{\nu})t_i}\ket{\psi_j} \rb \\
    =& \frac{1}{P_{ij}}\frac{\partial}{\partial \nu_k } \lb\bra{\psi_j}
       e^{i\Hc  (\vec{\nu})t_i} e^{-iHt_i}\ketbra{\psi_j}{\psi_j}e^{iHt_i}
       e^{-i\Hc  (\vec{\nu})t_i}\ket{\psi_j} \rb \\
    =& \frac{1}{P_{ij}}\Bigg(\bra{\psi_j} e^{i\Hc  (\vec{\nu})t_i} e^{-iHt_i}\ket{\psi_j}
       \frac{\partial}{\partial \nu_k }\bra{\psi_j} e^{iHt_i}e^{-i\Hc  (\vec{\nu})t_i}
       \ket{\psi_j} \nonumber\\
    &\phantom{\frac{1}{P_{ij}}\Bigg(} + \bra{\psi_j}e^{iHt_i} e^{-i\Hc  (\vec{\nu})t_i}
       \ket{\psi_j}\frac{\partial}{\partial \nu_k }\bra{\psi_j} e^{i\Hc  (\vec{\nu})t_i}
       e^{-iHt_i}\ket{\psi_j} \Bigg) \label{eq:product_rule}\\
    =& \frac{1}{A_{ij}}\frac{\partial A_{ij}}{\partial \nu_k}
     + \frac{1}{A^\star_{ij}}\frac{\partial A^\star_{ij}}{\partial \nu_k},
\end{align}
where in the last line we divided out $P_{ij}=A^\star_{ij}A_{ij}$.

Both remaining derivatives act on the exponential $e^{-i\Hc (\vec{\nu})t_i}$. Because the generator does not Duhamel's formula allows us to rewrite the derivative as an integral,
\begin{align}
\frac{\partial}{\partial \nu_k }\bra{\psi_j} e^{iHt_i}e^{-i\Hc  (\vec{\nu})t_i}
\ket{\psi_j}
&= -it_i\bra{\psi_j}e^{iHt_i}\int_0^1 e^{-i \Hc  (\vec{\nu}) s t_i}
   \lb \frac{\partial \Hc  (\vec{\nu})}{\partial \nu_k}\rb
   e^{-i \Hc  (\vec{\nu}) (1-s) t_i}\, ds\,\ket{\psi_j}\\
&= -it_i\bra{\psi_j}e^{iHt_i}\int_0^1 e^{-i\Hc  (\vec{\nu}) s t_i}\, V_k\,
   e^{-i\Hc  (\vec{\nu})(1-s)t_i}\, ds\,\ket{\psi_j}
\label{eq:duhamel}
\end{align}
where $V_k$ denotes the $k$-th Pauli word in the decomposition $\Hc (\vec{\nu}) = \sum_{k=0}^{M-1}\nu_k V_k$, so that $\partial \Hc (\vec{\nu})/\partial\nu_k = V_k$. The derivative of the second factor is the complex conjugate of Eq.~\eqref{eq:duhamel}; using $V_k^\dagger = V_k$ and substituting $s \to 1-s$
it reads
\begin{equation}
\frac{\partial}{\partial \nu_k }\bra{\psi_j} e^{i\Hc  (\vec{\nu})t_i}e^{-iHt_i}
\ket{\psi_j}
= +it_i\bra{\psi_j}\int_0^1 e^{i\Hc  (\vec{\nu}) s t_i}\, V_k\,
  e^{i\Hc  (\vec{\nu})(1-s)t_i}\, ds\; e^{-iHt_i}\ket{\psi_j}
\end{equation}
Using Duhamel for both terms in Eq.~\eqref{eq:product_rule} yields
\begin{align}
    \frac{\partial}{\partial \nu_k } \log(P_{i,j})
    &= -\frac{it_i}{A_{ij}}\bra{\psi_j} e^{iHt_i}\int_0^1 e^{-i\Hc (\vec{\nu})st_i}\,
       V_k\, e^{-i\Hc (\vec{\nu})(1-s)t_i}\, ds \,\ket{\psi_j} \nonumber\\
    &\phantom{=}\; +\frac{it_i}{A^\star_{ij}}\bra{\psi_j}\int_0^1
       e^{i\Hc (\vec{\nu})st_i}\, V_k\, e^{i\Hc (\vec{\nu})(1-s)t_i}\, ds\;
       e^{-iHt_i}\ket{\psi_j} 
    \label{eq:logderivative_final}
\end{align}

\newpage
\section{Basics results from previous work}\label{appendix:PreviousResults}

This appendix collects the standard results used in the main text. Block encodings and the singular value transformation are the modern form of a line of work that began with black-box simulation of sparse Hamiltonians~\cite{Berry2011BlackBox} and with the correspondence between continuous- and discrete-time quantum walks~\cite{Childs2010QuantumWalks}, was sharpened into simulation with nearly optimal dependence on all parameters~\cite{Berry2015HamSimOpt}, and then recast as quantum signal processing~\cite{Low2017QSP} and qubitization~\cite{Low2019hamiltonian}. We rely throughout on the singular value transformation of~\cite{Gilyen2019}. Notation for circuits, states and norms follows~\cite{nielsen2000quantum}.

\subsection{Block Encodings and QSVT}\label{appendix:BE_QSVT}

\begin{defn}[Block-encoding]\label{def:BEstandardForm}
	Suppose that $A$ is an $s$-qubit operator, $\alpha,\eps\in\RR_+$ and $a\in \NN$, then we say that the $(s+a)$-qubit unitary $U$ is an $(\alpha,a,\eps)$-block-encoding of $A$, if 
	$$ \norm{A - \alpha(\bra{0}^{\otimes a}\otimes I)U(\ket{0}^{\otimes a}\otimes I)}\leq \eps. $$
\end{defn}


Here we can assume that $\alpha=\norm{H}_1$.

For products of block encodings we use Lemma~53 of~\cite{Gilyen2019}, restated here since its parameters are used repeatedly in Section~\ref{sec:objfun}.

\begin{lemma}[Adapted version of Product of block-encoded matrices, Lemma~53 of~\cite{Gilyen2019}]\label{lemma:disjointAncillaProduct}
    If $U$ is an $(\alpha,a,\delta)$-block-encoding of an $s$-qubit operator $A$, and $V$ is a $(\beta,b,\eps)$-block-encoding of an $s$-qubit operator $B$, then
    $(I_b\otimes U)(I_a\otimes V)$ is an $(\alpha\beta,a+b,\alpha\eps+\beta\delta+\delta\eps)$-block-encoding of $AB$.
    If moreover $\norm{A}\le\alpha$ or $\norm{B}\le\beta$, it is an $(\alpha\beta,a+b,\alpha\eps+\beta\delta)$-block-encoding of $AB$.
\end{lemma}
\begin{proof}
    As in Lemma~53 of~\cite{Gilyen2019}, the encoded block of $(I_b\otimes U)(I_a\otimes V)$ is $\widetilde A\widetilde B$, where $\widetilde A$ and $\widetilde B$ are the encoded blocks of $U$ and $V$, so that $\norm{\widetilde A},\norm{\widetilde B}\le1$, $\norm{A-\alpha\widetilde A}\le\delta$ and $\norm{B-\beta\widetilde B}\le\eps$. The identity
    \begin{equation*}
      AB-\alpha\beta\widetilde A\widetilde B=(A-\alpha\widetilde A)(B-\beta\widetilde B)+\beta(A-\alpha\widetilde A)\widetilde B+\alpha\widetilde A(B-\beta\widetilde B)
    \end{equation*}
    gives the error $\delta\eps+\beta\delta+\alpha\eps$. If $\norm{B}\le\beta$, the identity $AB-\alpha\beta\widetilde A\widetilde B=(A-\alpha\widetilde A)B+\alpha\widetilde A(B-\beta\widetilde B)$ gives $\beta\delta+\alpha\eps$; if $\norm{A}\le\alpha$, so does $AB-\alpha\beta\widetilde A\widetilde B=A(B-\beta\widetilde B)+\beta(A-\alpha\widetilde A)\widetilde B$. 
\end{proof}
The norm condition is missing from the statement of Lemma~53 in~\cite{Gilyen2019}, whose proof uses $\norm{B}\le\beta$; without it the bound fails, e.g.\ for $A=B=2I$, $U=V=I$ and $\alpha=\beta=\delta=\eps=1$. Every application in this paper satisfies it: the factors are unitaries, $\ketbra{\psi}{0}$ with $\alpha_\psi\ge1$, or $A_{ij}^{-1}$ with $\norm{A_{ij}^{-1}}\le\kappa\le\frac43\kappa$.

\textbf{Linear combination of block-encoded matrices}

For the linear combination of block-encoded matrices used extensively in this paper, we will refer to the improved version of Lemma~52 of~\cite{Gilyen2019} which was presented as Lemma~7 in~\cite{Simon2024Liouv}.

To write down the Lemma for the linear combination of block-encodings, we need to define a state preparation pair.

\begin{defn}[State preparation pair ]\label{def:state_prep_pair}
    Let $y \in \mathbb{C}^m$ and $\norm{y}_1 \leq \beta$. The pair of unitaries $\lb P_L, P_R \rb$ is called a $\lb \beta, b, \epsilon \rb$-state-preparation-pair if $P_L \ket{0}^{\otimes b} = \sum_{j=0}^{2^b-1} c_j \ket{j}$ and $P_R \ket{0}^{\otimes b} = \sum_{j=0}^{2^b-1} d_j \ket{j}$ such that $\sum_{j=0}^{m-1} \left| \beta c_j^* d_j - y_j \right| \leq \epsilon$ and for all $j \in \{ m, \dots, 2^b-1 \}$ we have $c_j^* d_j =0$.
\end{defn}

Note that $b$ in the above definition is chosen such that $2^b \geq m$. This is necessary to accommodate all $m$ entries of $y$. In general, $m$ does not need to be a power of 2. The condition $c_j^* d_j =0$ for all $j \in \{ m, \dots, 2^b-1 \}$ ensures that we are limited to an $m$-dimensional subspace of the $2^b$-dimensional space of the $b$ register.

For our purposes, $P_L = P_R$ always holds; in that case, we call $P_L$ a state preparation unitary.

\begin{lemma}[Linear combination of block-encoded matrices (improved version of Lemma 52 of~\cite{Gilyen2019}), presented in~\cite{Simon2024Liouv}.]
    Let $A = \sum_{j=0}^{m-1} y_j A_j$ be an $s$-qubit operator and $\epsilon \in \mathbb{R}_{> 0}$. Suppose that $(P_L, P_R)$ is a $(\beta, b, \epsilon_1)$-state-preparation pair for $y$, $W = \sum_{j=0}^{m-1} \ket{j}\bra{j} \otimes U_j + ((I - \sum_{j=0}^{m-1} \ket{j}\bra{j}) \otimes I_a \otimes I_s)$ is an $(s + a + b)$-qubit unitary such that $\forall j \in \{0, 1, \dots, m-1\}$ we have that $U_j$ is an $(\alpha, a, \epsilon_2)$-block-encoding of $A_j$. Then we can implement an $(\alpha \beta, a + b, \alpha \epsilon_1 + \beta \epsilon_2)$-block-encoding of $A$, with a single use of $W$, $P_R$ and $P_L^\dagger$.
\label{lem:linCombBlocks}
\end{lemma}

\begin{proof}
    We adapt the proof from~\cite{Gilyen2019} by showing that $\widetilde{W}:= \lb P_L^{\dagger} \otimes I_a \otimes I_s \rb W \lb P_R \otimes I_a \otimes I_s \rb$ is an $\lb \alpha \beta , a + b, \alpha \epsilon_1 + \beta \epsilon_2 \rb$-block-encoding of $A$ and use the fact that $\norm{\lb \bra{0}^{\otimes a} \otimes I \rb U_j \lb \ket{0}^{\otimes a} \otimes I \rb}\leq1$ and $\norm{y}_1\leq \beta$:
    \begin{equation*}
    \begin{split}
        &\norm{A - \alpha \beta \lb \bra{0}^{\otimes b} \otimes \bra{0}^{\otimes a} \otimes I \rb \widetilde{W} \lb \ket{0}^{\otimes b} \otimes \ket{0}^{\otimes a} \otimes I \rb} \\
        &= \norm{A - \alpha \sum_{j=0}^{m-1} \beta \lb c_j^* d_j \rb \lb \bra{0}^{\otimes a} \otimes I \rb U_j \lb \ket{0}^{\otimes a} \otimes I \rb} \\
        &= \norm{A-\alpha \sum_{j=0}^{m-1}\lb  \beta  c_j^* d_j +y_j - y_j\rb  \lb \bra{0}^{\otimes a} \otimes I \rb U_j \lb \ket{0}^{\otimes a} \otimes I \rb} \\
        & \leq \norm{\alpha \sum_{j=0}^{m-1} \lb  \beta  c_j^* d_j  - y_j\rb }+ \norm{A - \alpha \sum_{j=0}^{m-1} y_j \lb \bra{0}^{\otimes a} \otimes I \rb U_j \lb \ket{0}^{\otimes a} \otimes I \rb}\\
        &\leq \alpha \epsilon_1 + \norm{A - \alpha \sum_{j=0}^{m-1} y_j \lb \bra{0}^{\otimes a} \otimes I \rb U_j \lb \ket{0}^{\otimes a} \otimes I \rb} \\
        &\leq \alpha \epsilon_1 + \sum_{j=0}^{m-1} \abs{y_j} \norm{A_j - \alpha \lb \bra{0}^{\otimes a} \otimes I \rb U_j \lb \ket{0}^{\otimes a} \otimes I \rb} \\
        &\leq \alpha \epsilon_1 + \sum_{j=0}^{m-1} \abs{y_j} \epsilon_2 \\
        &\leq \alpha \epsilon_1 + \beta \epsilon_2.
     \end{split}
    \end{equation*}
\end{proof}

\subsection{Convex optimization}

The following is Definition~3 of~\cite{Catli2025_Optimization}:

\begin{defn}[Phase oracle for the objective function]\label{def:phase_Oracle}
We say that $O_f^{(p)}$ is a phase oracle for a function
$f : [-x_{\max}, x_{\max}]^N \to [-f_{\max}, f_{\max}]$ if for any
computational basis state $\ket{\boldsymbol{x}} \in \mathbb{Z}_{2^n}^N$,
\begin{equation}
    O_f^{(p)} \ket{\boldsymbol{x}} = e^{i \frac{f(\boldsymbol{x})}{2 f_{\max}}} \ket{\boldsymbol{x}}.
    \tag{3}
\end{equation}
\end{defn}

This is theorem 5 in~\cite{Catli2025_Optimization}:
\begin{thm}\label{thm:ConvexOpt}
    \textbf{(Coherent convex quadratic optimization)} Given $\epsilon>0$, $A \in \RR^{N\times N}$ with eigenvalues $0<\lambda_0=\lambda_\mathrm{min}\leq\cdots \leq \lambda_{N-1}=\lambda_\mathrm{max}$ and $f(\bx)=(\bx-\bx^*)^\intercal A (\bx-\bx^*)$. 
    We have access to a quantum state $\ket{\tilde{\psi}_0 (\bx)}\in \mathbb{C}^{2^N}$ with sufficiently smooth amplitudes and such that $\bra{\tilde{\psi}_0}\hat{\bx}\ket{\tilde{\psi}_0}=: \bx_0 \in \RR^N$. We have access to the objective function $f$ via a bit oracle $O^{(\mathrm{b})}_f $ or via a phase oracle $O^{(\mathrm{p})}_f$. Then there exists a quantum algorithm that can solve the Continuous Quantum Optimization Problem by finding an $\mathbf{x'}$ such that $|f(\mathbf{x'})-f(\bx^*)|\leq \epsilon$ with probability at least $1-\delta$ using 
    $$
    \tilde{O} \lb\frac{N}{h_x^2 \sqrt{\lambda_\mathrm{min}}} \log^2\lb \frac{\lambda_\mathrm{max}\norm{\mathbf{x_0}-\mathbf{x^*}} x_\mathrm{max}}{\epsilon}\rb \log\lb\frac{1}{\delta}\rb\rb
    $$
    queries to  $O^{(\mathrm{b})}_f $, or alternatively
    $$
    \tilde{O}\lb\frac{N^2 \lambda^2_\mathrm{max}}{h_x^2 \epsilon\lambda_\mathrm{min}} \norm{\mathbf{x_0}-\mathbf{x^*}}^2 x_\mathrm{max}^2 \log\lb\frac{1}{\delta}\rb\rb
    $$
    queries to $O^{(\mathrm{p})}_f$ and controlled version of it.
\end{thm}
Here we see that while bit oracles give a better scaling in terms of the dependence on the properties of the matrix $A$, phase oracles give better scaling with respect to the error tolerance. 

Phase and amplitude oracles are much more realistic. 

In the local version of the problem, we have that 
$$
f(\bx) \rightarrow + \infty \; \mathrm{ as } \norm{\bx}\rightarrow \infty  \forall \bx \in \RR^N.
$$
We want to find the local minimum of $f$, i.e., $\nabla f=0$ and the Hessian $H_f >0$. 

Main idea of the method:
\begin{itemize}
    \item $\bx$, the input variable for the objective function, is treated as the position vector of a single particle moving in $N$ dimensions under a potential given by $f$.
    \item The particle see a friction force $\mathbf{F}_\mathrm{fric} := -\beta \mathbf{\dot{x}}$
    \item equation of motion for classical particle is $m \mathbf{\dot{x}} = - \nabla f(\bx) - \beta \mathbf{\dot{x}}$. 
    \item As $t\rightarrow\infty$ the particle will settle at a stationary point of $f$.
    \item So if we simulate the dynamics efficiently on a QC, we can find the $\bx$ which solves the problem by just measuring the position vector after a long enough simulation time.
\end{itemize}

\newpage
\section{Main result of Catli et al.~in our access model}\label{app:Optim_with_F}

Let us briefly discuss how directly having access to the
$\lb\alpha_F,a_F,\epsilon_F\rb$ block encoding $U_F$ of Corollary~\ref{cor:F-BE} of
\begin{equation}
    F := \sum_{\nuv} \frac{f(\nuv)}{2 f_{\max}} \ketbra{\nuv}{\nuv}
\end{equation}
changes the results of Ref.~\cite{Catli2025_Optimization}. Throughout we fix
$f_{\max}=\alpha_{\mathrm{obj}}$, so that $\alpha_F=1/2$ and
$\epsilon_F=\epsilon_{\mathrm{obj}}/(2\alpha_{\mathrm{obj}})$.
In Ref.~\cite{Catli2025_Optimization}, the main setting considered was one where the objective function could be accessed only via the phase oracle $O_f^{(p)}$. Below we show that directly having access to $U_F$ results in the same $\widetilde{O}$ query complexity as having only access to $O_f^{(p)}$, from which a $\lb 2/\pi,2,\widetilde\epsilon\rb$ block encoding of $F$ is first
constructed (proof of Lemma 20 there). This is because the complexity of constructing $U_F$ from $O_f^{(p)}$ scales only like $\log(1/\epsilon)$.  
More specifically, the proof of Lemma 20 in Ref.~\cite{Catli2025_Optimization} shows that
\begin{equation}
    O \lb \frac{m}{\beta} e^{\beta t/m} f_{\max} + \log \lb \alpha_{A_H} S/\epsilon \rb \rb
\end{equation}
queries to $U_F$ and controlled-$U_F$ are sufficient to implement the $\widetilde{\hamt}_j$ oracles. Here, $S \in \Theta(\alpha_A t)$ is an integer.
 Since
$\alpha_F=1/2\le 2/\pi$, the remainder of that proof applies unchanged: by Corollary~62
of~\cite{Gilyen2019}, the number of queries becomes
\begin{equation}
    \widetilde{O} \lb \frac{m}{\beta} e^{\beta t/m} f_{\max}
    + \log^2 \lb \frac{m}{\beta} e^{\beta t/m} f_{\max}\,\alpha_{A_H} S/\epsilon \rb \rb,
\end{equation}
 provided that
\begin{equation}\label{eq:eps_F_requirement}
    \epsilon_F \in O \lb \frac{\epsilon}{\alpha_{A_H} S\, \frac{m}{\beta} e^{\beta t/m} f_{\max}} \rb,
    \qquad\text{that is,}\qquad
    \epsilon_{\mathrm{obj}} \in O \lb \frac{\epsilon}{\alpha_{A_H} S\, \frac{m}{\beta} e^{\beta t/m}} \rb .
\end{equation}
A small modification of Lemma 22 in Ref.~\cite{Catli2025_Optimization} shows that we can implement an operation $W$ with failure probability at most $O(\epsilon)$ such that
\begin{equation}
    \norm{W - \mathcal{T} \left[ e^{-i \int_0^t \Ht(s) \mathrm{d}s} \right]} \leq \epsilon,
\end{equation}
using several queries to controlled-$U_F$ and its inverse that scales as
\begin{equation}
    \widetilde{O} \lb \frac{m}{\beta} e^{\beta t/m} f_{\max} \alpha_{A_H} t \log^2 \lb \frac{1}{\epsilon} \rb \rb \subseteq \widetilde{O} \lb \frac{f_{\max}}{\beta} e^{\beta t/m} N \norm{D_x^2} t \log^2 \lb \frac{1}{\epsilon} \rb \rb.
\end{equation}
With these counts, the proof of Theorem 38 in Ref.~\cite{Catli2025_Optimization} goes through
up to its last step, which uses $f_{\max}\in O\lb N\lambda_{\max}x_{\max}^2\rb$. Keeping
$f_{\max}=\alpha_{\mathrm{obj}}$ instead gives its bound with $N\lambda_{\max}x_{\max}^2$
replaced by $\alpha_{\mathrm{obj}}$,
\begin{equation}\label{eq:N_opt_alpha_obj}
    \widetilde{O} \lb \frac{\alpha_{\mathrm{obj}}}{\epsilon}\;
    \frac{\lambda_{\max}}{\lambda_{\min}^2}\,\alpha_{A_H}\,\chi_0 \log \lb 1/\delta \rb \rb
\end{equation}
queries to controlled-$U_F$ and its inverse. Having access to $U_F$ directly rather than only
to the phase oracle $O_f^{(p)}$ also removes the logarithmic cost of constructing $U_F$. This is why we use the block encoding of $F$ directly instead of $O^{(p)}_f$, which has the same $\widetilde O$ scaling.

\newpage
\section{Exact block encoding of the cost term}\label{app:Exact_cost}

Here we can show how the cost term can be estimated without error ($\epsilon_{\rm cost}=0$), simply using arithmetic.
Following Eq.~\eqref{eq:cost} and Eq.~\eqref{eq:Object_Fun_Def}, we repeat again that the cost term is defined as the square of the coefficient one-norm,
\begin{equation}\label{eq:fcost_repeated}
    f_{\rm cost}(\nuv)=\lambda(\nuv)^2=\lb\sum_{k=0}^{M-1}\abs{\nu_k}\rb^{2}.
\end{equation}
It depends only on the integers $z_k$ stored in the parameter register, so it requires no Hamiltonian simulation, state preparation, or queries to the oracles used so far. We block encode it in two steps: reversible adders write the integer $\lambda(\nuv)/h_\nu$ into a register, and an inequality test against a uniform superposition turns this integer into an amplitude~\cite{Sanders2019BlackBox}. Both steps are exact: no rotation angle is computed or rounded, and $\epsilon_{\rm cost}=0$.

On the grid of Eq.~\eqref{eq:grid}, $\abs{\nu_k}=h_\nu\abs{z_k-2^{b-1}}$. We define
\begin{equation}\label{eq:s_def}
  s(\nuv):=\sum_{k=0}^{M-1}\abs{z_k-2^{b-1}}\in\{0,1,\dots,S\},\qquad S:=M2^{b-1},
\end{equation}
so that
\begin{equation}\label{eq:lambda_max_repeat}
  \lambda(\nuv)=h_\nu\,s(\nuv),\qquad
  \lambda_{\mathcal{G}}:=\max_{\nuv\in\mathcal G}\lambda(\nuv)=h_\nu S=M\nu_{\max},\qquad
  \frac{f_{\rm cost}(\nuv)}{\lambda_{\mathcal{G}}^{2}}=\lb\frac{s(\nuv)}{S}\rb^{2}\in[0,1],
\end{equation}
the maximum being attained at $\vec z=\vec 0$.

\begin{lemma}[Block encoding of the cost term]\label{lem:CostBE_exact}
Let $M$ be a power of two, let $\mathcal G$ be the grid of Eq.~\eqref{eq:grid}, let $s(\nuv)$, $S$ and $\lambda_{\mathcal G}$ be as in Eqs.~\eqref{eq:s_def} and~\eqref{eq:lambda_max_repeat}, and let $q:=\log_2 S=b-1+\log_2 M$.
Suppose that $\mathrm{SUM}$ and $\mathrm{CMP}$ are reversible circuits such that
\begin{align}
  \mathrm{SUM}\,\ket{\nuv}\ket{0}^{\otimes(q+1)}&=\ket{\nuv}\ket{s(\nuv)}
     &&\text{for all }\nuv\in\mathcal G, \label{eq:SUM}\\
  \mathrm{CMP}\,\ket{s}\ket{u}\ket{0}&=\ket{s}\ket{u}\ket{[u\ge s]}
     &&\text{for all }s\in\{0,\dots,S\},\ u\in\{0,\dots,S-1\}, \label{eq:CMP}
\end{align}
where $[\,\cdot\,]$ is $1$ if the condition holds and $0$ otherwise, and which together use $w$ workspace qubits that they return to $\ket{0}$.
Then we can build
$U_{\mathrm{cost}}=\sum_{\nuv\in\mathcal G}\ketbra{\nuv}{\nuv}\otimes U_{\mathrm{cost}}(\nuv)$
such that, for all $\nuv\in\mathcal G$, $U_{\mathrm{cost}}(\nuv)$ is a
\begin{align}
  \lb\alpha_{\mathrm{cost}},\,a_{\mathrm{cost}},\,\epsilon_{\mathrm{cost}}\rb
  =\lb\lambda_{\mathcal G}^{2},\;\;3q+w+4,\;\;0\rb,
  \qquad \lambda_{\mathcal G}=M\nu_{\max},
\end{align}
block encoding of $f_{\rm cost}(\nuv)$ in the sense of Eq.~\eqref{eq:BE_of_scalar}, using one application each of $\mathrm{SUM}$ and $\mathrm{SUM}^\dagger$, two of $\mathrm{CMP}$, $4q$ Hadamard gates and one NOT gate controlled on the system register, and no queries to $U_H$, $U_{\Hc}$, $U_\psi$ or $O_V$.
\end{lemma}

\begin{proof}
Let
$T:=\lb\identity\otimes H^{\otimes q}\otimes\identity\rb\,\mathrm{CMP}\,\lb\identity\otimes H^{\otimes q}\otimes\identity\rb$,
with the Hadamard gates on the $u$ register, and let
$C_0:=\identity\otimes\ketbra{0}{0}^{\otimes n}+X\otimes\lb\identity-\ketbra{0}{0}^{\otimes n}\rb$
act on one flag qubit and on the $n$-qubit system register. We show that
\begin{equation}\label{eq:U_cost_Exact}
  U_{\mathrm{cost}}:=\mathrm{SUM}^\dagger\;T^{(1)}\,T^{(2)}\,C_0\;\mathrm{SUM}
\end{equation}
has the claimed parameters, where $T^{(1)}$ and $T^{(2)}$ act on the same $s$ register and on disjoint $u$ and flag registers.

\emph{One comparator encodes $s/S$.} For all $s\in\{0,\dots,S\}$,
\begin{align}
  \bra{s}\bra{0}^{\otimes q}\bra{0}\;T\;\ket{s}\ket{0}^{\otimes q}\ket{0}
  &=\frac{1}{S}\sum_{u,u'=0}^{S-1}\bra{s}\bra{u'}\bra{0}\;\mathrm{CMP}\;\ket{s}\ket{u}\ket{0} \nonumber\\
  &=\frac{1}{S}\sum_{u=0}^{S-1}\lbs u<s\rbs \nonumber\\
  &=\frac{s}{S}, \label{eq:cmp_block}
\end{align}
using $H^{\otimes q}\ket{0}^{\otimes q}=S^{-1/2}\sum_{u}\ket{u}$, then Eq.~\eqref{eq:CMP}, then that exactly $s$ of the integers $0,\dots,S-1$ are smaller than $s\le S$.

\emph{Block of $U_{\mathrm{cost}}$.} $\mathrm{SUM}$ writes $s(\nuv)$, $T^{(1)}T^{(2)}$ leave it unchanged, and $\mathrm{SUM}^\dagger$ returns the $s$ register and the workspace to $\ket{0}$. With $a=a_{\mathrm{cost}}$ and Eq.~\eqref{eq:cmp_block} for each of the two comparators,
\begin{align}
  \lb\bra{0}^{\otimes a}\otimes\identity\rb U_{\mathrm{cost}}(\nuv)\lb\ket{0}^{\otimes a}\otimes\identity\rb
  &=\lb\frac{s(\nuv)}{S}\rb^{2}\lb\bra{0}\otimes\identity\rb C_0\lb\ket{0}\otimes\identity\rb \nonumber\\
  &=\lb\frac{s(\nuv)}{S}\rb^{2}\ketbra{0}{0}^{\otimes n}. \label{eq:cost_block_exact}
\end{align}

\emph{Error.} By Eq.~\eqref{eq:cost_block_exact}, then $f_{\rm cost}=h_\nu^{2}s^{2}$ and $\lambda_{\mathcal G}=h_\nu S$ from Eq.~\eqref{eq:lambda_max_repeat},
\begin{align}
  \norm{f_{\rm cost}(\nuv)\,\ketbra{0}{0}^{\otimes n}
        -\lambda_{\mathcal G}^{2}\lb\bra{0}^{\otimes a}\otimes\identity\rb U_{\mathrm{cost}}(\nuv)\lb\ket{0}^{\otimes a}\otimes\identity\rb}
  &=\norm{\lb f_{\rm cost}(\nuv)-\lambda_{\mathcal G}^{2}\,\frac{s(\nuv)^{2}}{S^{2}}\rb\ketbra{0}{0}^{\otimes n}} \nonumber\\
  &=\abs{h_\nu^{2}\,s(\nuv)^{2}-h_\nu^{2}S^{2}\,\frac{s(\nuv)^{2}}{S^{2}}} \nonumber\\
  &=0.
\end{align}

\emph{Parameters.} $\alpha_{\mathrm{cost}}=h_\nu^{2}S^{2}=\lambda_{\mathcal G}^{2}$: each comparator contributes the factor $S$ of its uniform superposition, and $h_\nu^{2}$ converts $s^{2}$ into $f_{\rm cost}$. The ancillas are the $s$ register ($q+1$ qubits), the two $u$ registers ($2q$), the two comparator flags ($2$), the flag of $C_0$ ($1$) and the workspace ($w$), so $a_{\mathrm{cost}}=3q+w+4$. $\epsilon_{\mathrm{cost}}=0$ because $\mathrm{SUM}$, $\mathrm{CMP}$ and $H^{\otimes q}$ with $S=2^{q}$ are exact.
\end{proof}

\paragraph{Implementation of $\mathrm{SUM}$ and $\mathrm{CMP}$.}
Write $z_k=2^{b-1}m_k+r_k$, with $m_k\in\{0,1\}$ the most significant bit of $z_k$ and $r_k\in\{0,\dots,2^{b-1}-1\}$. Then
\begin{equation}
  \abs{z_k-2^{b-1}}=
  \begin{cases}
     r_k, & m_k=1,\\
     2^{b-1}-r_k, & m_k=0,
  \end{cases}
\end{equation}
so $\mathrm{SUM}$ consists of $M$ additions or subtractions of the $(b-1)$-bit integer $r_k$ into the $(q+1)$-qubit $s$ register, controlled on $m_k$. Any reversible adder can be used, for example the ripple-carry adder of~\cite{Cuccaro2004} or the adder of~\cite{Gidney2018Addition}; see also~\cite{Haner2018Arithmetic}. $\mathrm{CMP}$ is the high bit of the subtraction $u-s$, which is $1$ if and only if $u<s$ (Sec.~4.3 of~\cite{Cuccaro2004}), followed by a NOT gate; alternatively one can use the inequality test of Lemma~10 of~\cite{Simon2024Liouv}. These circuits use $w=O(b+\log M)$ workspace qubits and $O\lb M(b+\log M)\rb$ Toffoli gates, which do not enter the oracle complexity. The gate $C_0$ only restricts the encoded scalar to $\ketbra{0}{0}^{\otimes n}$ on the system register, as required by Eq.~\eqref{eq:BE_of_scalar}, so that $U_{\mathrm{cost}}$ and $U_{\mathrm{qual}}$ of Lemma~\ref{lem:QualityBE} encode operators on the same register and can be combined in Theorem~\ref{thm:objective-block-encoding}.

\paragraph{Fewer comparison qubits.}
If each $u$ register has only $p\in\{1,\dots,q\}$ qubits and $\mathrm{CMP}$ compares $u\in\{0,\dots,2^{p}-1\}$ with $s_p:=\lfloor s/2^{q-p}\rfloor$ (the $p+1$ most significant bits of $s$), the encoded value is $\tilde x^{2}$ with $\tilde x:=s_p/2^{p}$ in place of $x^2$ with $x:=s/S$. Since $0\le x-\tilde x\le 2^{-p}-2^{-q}$ and $x,\tilde x\in[0,1]$,
\begin{align}
  \epsilon_{\mathrm{cost}}
  =\lambda_{\mathcal G}^{2}\max_{\nuv\in\mathcal G}\abs{x^{2}-\tilde x^{2}}
  =\lambda_{\mathcal G}^{2}\max_{\nuv\in\mathcal G}\lb x-\tilde x\rb\lb x+\tilde x\rb
  \le 2\lambda_{\mathcal G}^{2}\lb 2^{-p}-2^{-q}\rb ,
\end{align}
with $a_{\mathrm{cost}}=q+2p+w+4$ and the same $\alpha_{\mathrm{cost}}$. The choice $p=q$ recovers Lemma~\ref{lem:CostBE}, and $p=\min\lbc q,\lceil\log_2(2\lambda_{\mathcal G}^{2}/\epsilon)\rceil\rbc$ gives $\epsilon_{\mathrm{cost}}\le\epsilon$.

\newpage


\section{Numerical study on small systems}\label{app:numerics}

\begin{figure}[t]
  \centering
  \includegraphics[width=\textwidth]{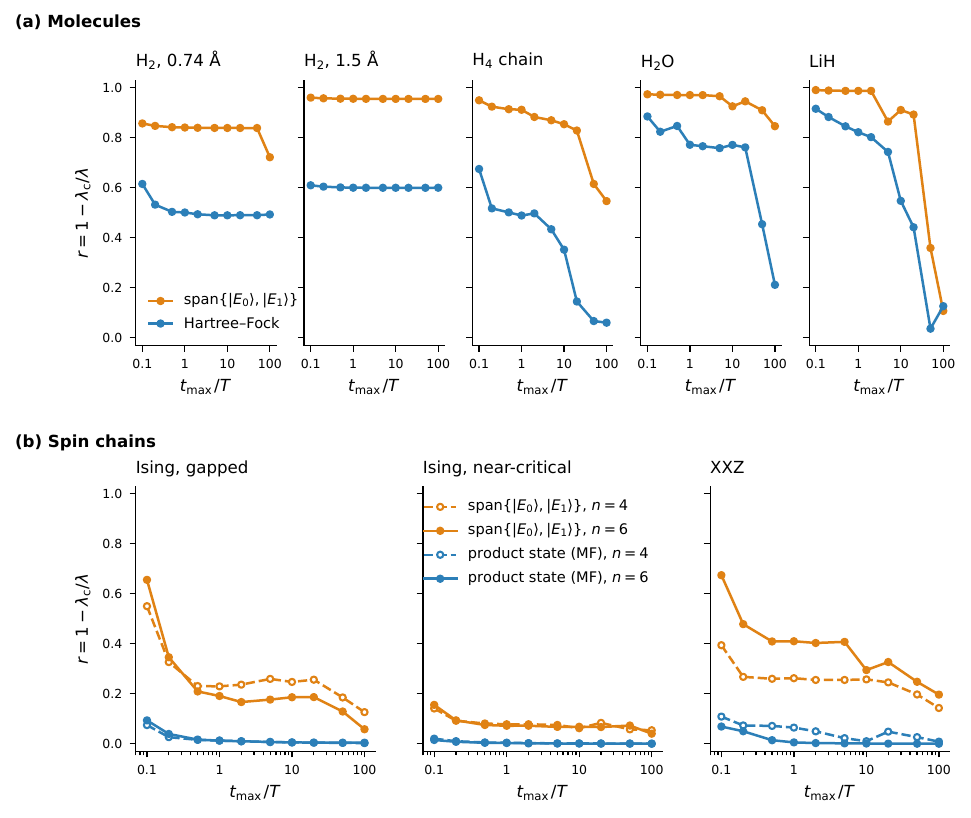}
  \caption{Best compression found, $r=1-\lambda_{\mathrm c}/\lambda$ [Eq.~\eqref{eq:num_r}], at worst-case training infidelity $I_{\max}\le10^{-3}$ [Eq.~\eqref{eq:num_eps}], versus the training window $t_{\max}$ in units of $T=2\pi/(E_1-E_0)$, with $N_t=8$ random training times per window. (a) The five molecules, trained on the span of the two lowest eigenstates (span) or on the Hartree--Fock determinant (HF). (b) The spin chains (transverse-field Ising model, gapped and near-critical, and XXZ model), trained on span or on the lowest-energy computational basis state (MF), for $n=4$ (dashed, open markers) and $n=6$ (solid). Orange: span; blue: Hartree--Fock (a) or MF (b); one marker per window. Each point is the best feasible candidate found (constrained runs, restarts from larger training sets and, for the spin chains, $\eta$ sweeps). Hartree-Fock states when expressed in the basis of the eigenstates of the Hamiltonian contain a much larger number of eigenstates contributions than that of the span of the ground state and first excited states making the maximal achievable compression smaller.}
  \label{fig:numerics_r_systems}
\end{figure}

To check how much compression the problem of Sec.~\ref{sec:problem} admits for a small-scale system, we performed a numerical simulation of the protocol, with exact state-vector simulation and in the form of a fidelity/likelihood-constrained one-norm optimization [Eq.~\eqref{eq:num_constrained}], for five small molecules and six spin chains. 
Below we describe the systems, training data, metrics and optimization behind Fig.~\ref{fig:numerics_r_systems}, which shows the best compression found for every system individually. From these numerical tests in the following, we see that the largest achievable compression ($r$, see Eq.~\eqref{eq:num_r}) is connected to the number of eigenstates required to describe the input states in the Hamiltonian eigen-basis.

These results, of course, do not give proof of the practicality or performance of the method for large-scale systems (or strongly correlated systems where quantum computers might offer an advantage) but they represent more of a sanity check to see if the compression is at all possible, under what conditions and what the factors that most influence the success of the protocol for these specific cases. As explained in the following the settings here is slightly different than the one in the paper for practical reasons.

\paragraph{Notation.}
The target Hamiltonian is $H=H(\muv)=\sum_{k=0}^{M-1}\mu_kU_k$ with $M$ Pauli words $U_k$ on $n$ qubits and real coefficients $\mu_k$, and the compressed Hamiltonian is $\Hc(\nuv)=\sum_k\nu_kV_k$ [Eq.~\eqref{eq:comp_H}]; its cost is the one-norm $\lambda(\nuv)=\sum_k\abs{\nu_k}$ of Eq.~\eqref{eq:cost}, and $\lambda=\lambda(\muv)$ and we have also that $V_k=U_k$. The training data are $N_\psi$ states $\ket{\psi_j}$ and $N_t$ times $t_i\in(0,t_{\max}]$; for each pair, $A_{i,j}(\nuv)$ and $P_{i,j}(\nuv)=\abs{A_{i,j}(\nuv)}^2$ are the echo amplitude and return probability of Eqs.~\eqref{eq:amplitude} and~\eqref{eq:likelihood}, i.e.\ the probability that evolving $\ket{\psi_j}$ forward with $\Hc$ and backward with $H$ for time $t_i$ returns it to itself. $E_0<E_1$ are the two lowest energies of $H$ (for the molecules in the symmetry sector defined below), $T=2\pi/(E_1-E_0)$ is the unit of time (atomic units, $\hbar=1$; energies in hartree, $\mathrm{E_h}$), $\epsilon_{\mathrm{tr}}$ is the tolerance on the worst training infidelity $I_{\max}$ [Eq.~\eqref{eq:num_eps}], and $r$ is the relative one-norm reduction [Eq.~\eqref{eq:num_r}].

\paragraph{Systems.}
The molecules are described in the STO-3G basis~\cite{Hehre1969STO} with restricted Hartree--Fock orbitals from PySCF~\cite{Sun2020PySCF}; $H$ is the full electronic Hamiltonian in this orbital basis, with all one- and two-electron integrals (not the Fock operator), and frozen core orbitals, where present, are folded into a constant and an effective one-electron term of the active-space Hamiltonian. It is mapped to qubits with the Jordan--Wigner transformation~\cite{JordanWigner1928} in OpenFermion~\cite{McClean2020OpenFermion}. The molecules are \ce{H2} at $0.74$~\AA\ and at $1.5$~\AA\ [(2e,\,2o), $n=4$ qubits, $M=14$ Pauli words, $\lambda(\muv)=1.89$ and $1.22\,\mathrm{E_h}$] and a linear \ce{H4} chain with $1.0$~\AA\ spacing [(4e,\,4o), $n=8$, $M=184$, $7.14\,\mathrm{E_h}$]. We further use \ce{H2O} with $r_{\mathrm{OH}}=0.958$~\AA\ and $\angle\mathrm{HOH}=104.5^\circ$, three lowest orbitals frozen [(4e,\,4o), $n=8$, $M=132$, $6.91\,\mathrm{E_h}$]; and \ce{LiH} at $1.6$~\AA, lowest orbital frozen [(2e,\,5o), $n=10$, $M=275$, $8.89\,\mathrm{E_h}$]. These are small model active spaces because of the high number of gradient evaluations required by the classical optimizer. $\ket{E_0}$ and $\ket{E_1}$ denote the two lowest eigenstates in the sector with the active electron number $N_e$ and $S_z=0$, the $(N_e,S_z{=}0)$ sector; in all five molecules $\ket{E_1}$ is a triplet. The spin chains are open chains of $n=4$ and $6$ qubits,
\begin{align}\label{eq:num_spin}
  H_{\mathrm{TFIM}} &= -\sum_{q} J_q Z_qZ_{q+1} - \sum_q h^x_q X_q - \sum_q h^z_q Z_q, \\
  H_{\mathrm{XXZ}} &= \sum_{q} \lb J^{x}_qX_qX_{q+1}+J^{y}_qY_qY_{q+1}+J^{z}_q Z_qZ_{q+1}\rb + \sum_q h^z_q Z_q,
\end{align}
with nominal values $J=1$ and $(h^x,h^z)=(0.5,0.1)$ (gapped) or $(1.0,0.05)$ (near-critical) for the transverse-field Ising model, and $J^x=J^y=1$, $J^z=\Delta=0.5$, $h^z=0.1$ for the XXZ model. The chains have $M=11$ and $17$ (Ising) and $13$ and $21$ (XXZ) Pauli words for $n=4$ and $6$. The coefficient of every Pauli word is multiplied by an independent factor $1+0.2\,\xi$, with $\xi$ uniform in $[-1,1]$ (one fixed realization per chain), so that no two coefficients coincide. For the chains, $\ket{E_0}$ and $\ket{E_1}$ are the two lowest eigenstates of the full spectrum.

\paragraph{Compressed Hamiltonian and simulation.}
We take $V_k=U_k$ in Eq.~\eqref{eq:comp_H}, so $\Hc(\nuv)$ reuses the Pauli words of $H$ and only their coefficients change; $\nuv$ is continuous, i.e.\ the grid of Eq.~\eqref{eq:grid} is not imposed. The identity is removed from both Hamiltonians, since it only adds a global phase to $A_{i,j}$, and $\lambda$ sums over the remaining words. The echoes of Eq.~\eqref{eq:likelihood} and their gradients are computed exactly from the eigendecompositions of $H$ and $\Hc(\nuv)$; for the molecules we work in the spin-parity block that contains the sector (dimension $4$--$256$). They agree with full-space simulation and with finite differences to within $2\times10^{-8}$.

\paragraph{Training states.}
The eigenstate set \emph{span} is $\{\ket{E_0},\ket{E_1},(\ket{E_0}+\ket{E_1})/\sqrt2,(\ket{E_0}+i\ket{E_1})/\sqrt2\}$ ($N_\psi=4$). It confines the training data to $\spn\{\ket{E_0},\ket{E_1}\}$ but requires the eigenstates. The easily prepared states are, for the molecules, the Hartree--Fock determinant (HF) and, for the spin chains, the computational basis state $\ket{x}$ of lowest diagonal energy $\bra{x}H\ket{x}$ (MF, a mean-field product state)~\cite{Tubman2026_Downfolding}; both sets have $N_\psi=1$. 

The span set populates exactly two eigenstates, one gap $E_1-E_0$ apart. The HF determinant has population $0.874$--$0.995$ on $\ket{E_0}$ and none on the triplet $\ket{E_1}$, but populations of at least $10^{-3}$ on $2$--$8$ eigenstates spread over $2.7$--$9.4$ times $E_1-E_0$. The MF product states populate $6$--$30$ eigenstates spread over $4.7$--$18$ times the gap.

\paragraph{Training times.}
Time is measured in units of $T=2\pi/(E_1-E_0)$, the time in which the relative phase of $\ket{E_0}$ and $\ket{E_1}$ advances by $2\pi$; it serves as a common unit also for the HF states, which have no weight on $\ket{E_1}$, and for the MF states use in the spin models. We use ten windows, $t_{\max}/T\in\{0.1,0.2,0.5,1,2,5,10,20,50,100\}$, and $N_t=8$ times $t_i=t_{\max}u_i$, with $u_i$ drawn uniformly from $(0,1]$ (one fixed draw per window, shared by all training sets of a system). The windows set how precisely the energy differences must be reproduced. If $\Hc$ shares the eigenvectors of $H$ but its gap differs by $\delta$, the echo of $(\ket{E_0}+\ket{E_1})/\sqrt2$ is $P=\cos^2(\delta t/2)$, and $1-P\le\epsilon_{\mathrm{tr}}$ up to $t=t_{\max}$ requires
\begin{equation}\label{eq:num_gap}
  \frac{\abs{\delta}}{E_1-E_0}\;\lesssim\;\frac{\sqrt{\epsilon_{\mathrm{tr}}}}{\pi}\,\frac{T}{t_{\max}}
  \;\approx\;\frac{0.01\,T}{t_{\max}}
\end{equation}
at the training tolerance $\epsilon_{\mathrm{tr}}=10^{-3}$ used throughout [Eq.~\eqref{eq:num_eps} below]. The windows thus tolerate gap errors from about $10\%$ at $t_{\max}=0.1\,T$ to $0.01\%$ at $100\,T$. We use random rather than equally spaced times because on a grid $t_i=i\,t_{\max}/N_t$ an energy error equal to a multiple of $2\pi N_t/t_{\max}$, i.e.\ $0.8\,(E_1-E_0)$ at $t_{\max}=10\,T$, leaves every training echo unchanged.

\paragraph{Metrics.}
Writing $\lambda_{\mathrm c}=\lambda(\nuv^\star)$ for the solution $\nuv^\star$ found and $\lambda=\lambda(\muv)$, we report the relative one-norm reduction used in Eq.~\eqref{eq:crossover},
\begin{equation}\label{eq:num_r}
  r=1-\frac{\lambda_{\mathrm c}}{\lambda} .
\end{equation}
Since the query cost of qubitization grows linearly with the one-norm [Eq.~\eqref{eq:cost}], $r$ can be thought as the fraction of the $\lambda\abs{t}$ term saved in later simulations, on states for which $\Hc$ remains accurate. The quality of a solution is its worst-case training infidelity
\begin{equation}\label{eq:num_eps}
  I_{\max}(\nuv)=\max_{i,j}\lbs 1-P_{i,j}(\nuv)\rbs ,
\end{equation}
required to satisfy $I_{\max}\le\epsilon_{\mathrm{tr}}$. We bound the worst case because a mean can hide a single failing pair $(t_i,\ket{\psi_j})$; the bound also implies $-L(\nuv)\le-\log(1-\epsilon_{\mathrm{tr}})\approx\epsilon_{\mathrm{tr}}$ for the mean log-likelihood of Eq.~\eqref{eq:loglik}.

\paragraph{ \texorpdfstring{$\eta$}{eta}.}
Problem~\ref{prob:main} minimizes $f_{\mathrm{obj}}=\cos^2\eta\,f_{\mathrm{qual}}+\sin^2\eta\,f_{\mathrm{cost}}$ [Eq.~\eqref{eq:Object_Fun_Def}], where $\eta\in(0,\pi/2)$ is a mixing angle, the quality term is $f_{\mathrm{qual}}=\norm{\nabla_{\nuv}L}_2^2$ (we also test $f_{\mathrm{qual}}=-L$) and the cost term is $f_{\mathrm{cost}}=\lambda(\nuv)^2$. Writing Eq.~\eqref{eq:Object_Fun_Def} as $f_{\mathrm{obj}}=\cos^2\eta\,[f_{\mathrm{qual}}+\tan^2\eta\,f_{\mathrm{cost}}]$ shows that $\tan^2\eta$ is the weight of the cost term relative to the quality term, so each value of $\eta$ selects one point of the trade-off between $\lambda$ and the echo fidelity. Which $\eta$ yields a given fidelity depends on the system, the window and the quality term. In our molecular sweeps (below) the most compressed point with $I_{\max}\le10^{-3}$ occurs anywhere between $\tan^2\eta=10^{-5}$ and $1$, and in $56$ of the $200$ sweeps at $\tan^2\eta=1$, the end of the grid, so the optimum may lie beyond it. Moreover $\tan^2\eta$ is dimensional: $f_{\mathrm{cost}}$ is not normalized, and for a fixed small deviation from $\muv$ the quality term $\norm{\nabla_{\nuv}L}_2^2$ grows roughly as $t_{\max}^{3}$ (exponent $2.5$--$3.3$ in three molecular test cases), so its values are not comparable between windows or systems. We therefore fix the fidelity instead, and Fig.~\ref{fig:numerics_r_systems} reports the best solution found of
\begin{equation}\label{eq:num_constrained}
  \min_{\nuv}\ \lambda(\nuv)\qquad\text{subject to}\qquad I_{\max}(\nuv)\le\epsilon_{\mathrm{tr}} ,
\end{equation}
i.e.\ the compression attainable at prescribed worst-case fidelity rather than the minimum of $f_{\mathrm{obj}}$ at one $\eta$. From further numerical testing we have also observed that as long as we have reasonable choices of $\eta$, away from the extremes, the choice of $\eta$  does not significantly impact the final result. 

\paragraph{Optimization.}
We solve Eq.~\eqref{eq:num_constrained} with an exterior penalty,
\begin{equation}\label{eq:num_penalty}
  F_\rho(\nuv)=\frac{\lambda(\nuv)}{\lambda(\muv)}+\rho\sum_{i,j}\max\lb0,\,1-\epsilon_{\mathrm{tr}}-P_{i,j}(\nuv)\rb^2 ,
\end{equation}
minimized with L-BFGS-B~\cite{Byrd1995LBFGSB} in SciPy~\cite{Virtanen2020SciPy} for $\rho=10^2,10^4,10^6,10^8$ in sequence, at most $300$ iterations each. We write $\nuv=\vec p-\vec q$ with $\vec p,\vec q\ge0$, so that $\lambda=\sum_k(p_k+q_k)$ is smooth and coefficients can reach exactly zero. Runs start from $\muv$ and from $0.9\,\muv$; an infeasible endpoint is moved back towards its starting point by bisection, and a final run restarts from the best feasible solution found by any method. For the molecules we also minimized $f_{\mathrm{obj}}$ for $\tan^2\eta\in\{10^{-8},10^{-6},10^{-5},\dots,1\}$, each run starting from the previous solution, with the quality term $\norm{\nabla_{\nuv}L}_2^2$ of Problem~\ref{prob:main} and with $-L$. Fig.~\ref{fig:numerics_r_systems} shows, for each case, the candidate of smallest $\lambda$ with $I_{\max}\le\epsilon_{\mathrm{tr}}$. In all $100$ molecular cases it came from the constrained runs. With $\norm{\nabla_{\nuv}L}_2^2$, the best feasible point of a sweep falls short of it by a median of $0.11$ in $r$ for the four smaller molecules and of $0.79$ for \ce{LiH}, and with $-L$ by $0.003$ and $0.25$. For \ce{LiH} the $\norm{\nabla_{\nuv}L}_2^2$ minimizer leaves the feasible set between two neighbouring grid weights in $13$ of the $20$ sweeps, while $r$ is still small, and in the other $7$ the grid ends at $\tan^2\eta=1$, in $4$ of them with $r\le0.02$; this shortfall therefore partly reflects the grid. The spin chains used $\rho=10,10^2,\dots,10^6$, a sequential quadratic programming refinement and a six-point $\eta$ sweep; a sweep point was the best candidate in $5$ of the $120$ spin-chain cases and the starting point of the best one in $5$ more. All optimizations are local, so $r$ is a lower bound on the attainable compression.

A solution for a training set is feasible for every subset of it. We therefore also optimized larger training sets with the same times, not shown in the figure: span+HF (span+MF), the union of span and HF (MF); HF+SD, HF together with the $3$ ($7$ for $n=8,10$) singly and doubly excited determinants $\ket{\Phi}$ of largest $\abs{\bra{\Phi}H\ket{\mathrm{HF}}}$; and MF+1flip, MF together with its $n$ single-spin-flip states. Their solutions were added to the candidates of every case whose training set they contain (span $\subset$ span+HF, span+MF; HF $\subset$ HF+SD, span+HF; MF $\subset$ MF+1flip, span+MF), and the constrained run was restarted from them. For the spin chains this step was applied at the seven windows other than $0.1\,T$, $T$ and $10\,T$. With it, no span, HF or MF case falls below a training set that contains it, at any window.

\paragraph{Results.}
Figure~\ref{fig:numerics_r_systems} shows the best compression found for every system. In the text we summarize each group of systems by the median over its members and quote individual systems where they differ. Three trends stand out. First, the eigenstate span gives the largest compression. In the molecules its median is $r=0.96$ for $t_{\max}\le2\,T$, $0.87$--$0.91$ between $5\,T$ and $20\,T$, $0.84$ at $50\,T$ and $0.72$ at $100\,T$. Every molecule keeps $r>0.82$ up to $20\,T$; beyond, $r$ stays at $0.96$ for \ce{H2} at $1.5$~\AA\ but drops to $0.55$ for \ce{H4} and $0.11$ for \ce{LiH} at $100\,T$, so that at long windows the median describes none of the molecules well. In the spin chains [Fig.~\ref{fig:numerics_r_systems}(b); medians over the six chains] the span median is $0.47$ at $0.1\,T$ and $0.20$--$0.22$ from $0.5\,T$ to $20\,T$, falling to $0.09$ at $100\,T$; the near-critical Ising chains compress least ($r\le0.16$) and the XXZ chain with $n=6$ most ($0.67$ at $0.1\,T$, $0.20$ at $100\,T$). Second, HF training compresses less: its molecular median is $0.68$ at $0.1\,T$, $0.60$ from $0.2\,T$ to $5\,T$, $0.55$ at $10\,T$, $0.49$ at $20\,T$, $0.45$ at $50\,T$ and $0.21$ at $100\,T$, and HF stays below span in $49$ of the $50$ molecule--window pairs, the exception being \ce{LiH} at $100\,T$ ($0.13$ against $0.11$), where both compress little. The spread between molecules is large: at $0.1\,T$, HF gives $r$ from $0.61$ (\ce{H2} at $1.5$~\AA) to $0.92$ (\ce{LiH}); for the two \ce{H2} geometries it stays at $0.49$--$0.62$ over all windows, whereas for \ce{H4}, \ce{H2O} and \ce{LiH} it falls to $0.06$, $0.21$ and $0.13$ at $100\,T$. The spin-chain product states give almost no compression, at most $0.11$ in any case and medians below $0.01$ from $t_{\max}=T$ on. Third, the best-found $r$ decreases with $t_{\max}$ overall. Neighbouring windows use independent time draws, and the medians are not strictly monotonic; the largest increase between neighbouring windows is $0.04$, for the molecular span median from $5\,T$ to $10\,T$. Individual systems fluctuate more, by up to $0.09$ (\ce{LiH} with HF, from $50\,T$ to $100\,T$, where $r$ is small), and for \ce{H2} at $1.5$~\AA\ $r$ is essentially independent of the window.

The ordering follows the eigenstate content of the training states. If $\Hc$ reproduced the echo of $\ket{\psi_j}$ exactly at all times, then $\Hc$ would equal $H$ up to a constant on the span of the eigenstates populated by $\ket{\psi_j}$, so its spectrum would contain their energies shifted by that constant. Since $\norm{\Hc}\le\lambda(\nuv)$ for Pauli words, this gives
\begin{equation}\label{eq:num_floor}
  \lambda_{\mathrm c}\;\ge\;\tfrac12\lb E^{(j)}_{\max}-E^{(j)}_{\min}\rb ,
  \qquad\text{i.e.}\qquad
  r\;\le\;1-\frac{E^{(j)}_{\max}-E^{(j)}_{\min}}{2\lambda},
\end{equation}
where $E^{(j)}_{\max}$ and $E^{(j)}_{\min}$ are the largest and smallest energies populated in $\ket{\psi_j}$. For the span set, the bound involves only $E_1-E_0$, whereas the HF and MF states populate eigenstates spread over several gaps, which leaves less room for compression. With finitely many times and $\epsilon_{\mathrm{tr}}>0$ the bound holds only up to the gap tolerance of Eq.~\eqref{eq:num_gap}. Counting eigenstates with population at least $10^{-3}$, $\lambda_{\mathrm c}$ falls below it in $26$ of the $100$ molecular cases; the relative margin $1-\lambda_{\mathrm c}/\lambda_{\mathrm{floor}}$, with $\lambda_{\mathrm{floor}}=\tfrac12(E^{(j)}_{\max}-E^{(j)}_{\min})$ the right-hand side of Eq.~\eqref{eq:num_floor}, is at most $0.114$, $0.012$, $0.0011$ and $0.0001$ at $t_{\max}=0.1\,T$, $T$, $10\,T$ and $100\,T$. These margins are comparable to the tolerances of Eq.~\eqref{eq:num_gap} and exceed them by at most a third, as expected since the largest of the $N_t$ training times lies below $t_{\max}$; weakly populated eigenstates constrain $\Hc$ less. Longer windows fix the energy differences more tightly [Eq.~\eqref{eq:num_gap}]. All optimizations are local, however, so the decrease of the best-found $r$ at long windows could reflect the problem or the optimizer; the present data do not separate the two.

These results do not show that the method works for large systems. They provide small-scale examples in which a non-negligible compression is found at fixed worst-case training fidelity. For the molecules the medians are $r=0.21$--$0.68$ for Hartree--Fock training, depending on the window, and $0.72$--$0.96$ for the span of the two lowest eigenstates. In the spin chains the span gives medians of $0.09$--$0.47$, whereas product states give almost none. The compression depends on the eigenstate content of the training states: how many eigenstates of $H$ they populate and over what energy range, two properties that are correlated here. In particular, Hartree--Fock training compresses less than the span of the two lowest eigenstates, consistent with this dependence. It also depends on the time scale: the best compression found is largest for windows shorter than about one period and decreases for longer windows, for Hartree--Fock training most visibly beyond about $10\,T$. Because all optimizations are local, the values in Fig.~\ref{fig:numerics_r_systems} are lower bounds on the attainable compression, and the present data do not determine how much of this decrease is due to the optimizer. Since $\Hc$ is constrained only through the echoes of the training states, the compression is relative to those states and times.

\newpage
\section{Table of symbols}\label{app:symbols}

Tables~\ref{tab:sym_setup}--\ref{tab:sym_opt} collect the notation. The last column indicates where each symbol is defined and, where it differs, the corresponding symbol in Catli et al.~\cite{Catli2025_Optimization}, Gily\'en et al.~\cite{Gilyen2019}, or Simon et al.~\cite{Simon2024Liouv}.

\newcommand{\symgroup}[1]{\addlinespace[3pt]\multicolumn{3}{@{}l}{\textit{#1}}\\\addlinespace[1pt]}
\newcolumntype{Y}{>{\raggedright\arraybackslash}p{0.25\textwidth}}
\newcolumntype{Z}{>{\raggedright\arraybackslash}p{0.41\textwidth}}
\newcolumntype{Q}{>{\raggedright\arraybackslash}p{0.26\textwidth}}

\begin{table}[!htbp]
\caption{Symbols: problem set-up.}\label{tab:sym_setup}
\centering\small
\begin{tabular}{@{}YZQ@{}}
\toprule
Symbol & Meaning & Defined in / other notation\\
\midrule
\symgroup{Hamiltonians and simulation oracles}
\\
$H=H(\muv)=\sum_k\mu_kU_k$ & target Hamiltonian; $U_k$ Hermitian and unitary & Eq.~\eqref{eq:full_H}\\
$\Hc(\nuv)=\sum_k\nu_kV_k$ & compressed (candidate) Hamiltonian & Eq.~\eqref{eq:comp_H}\\
$M$ & number of coefficients & $N$ in~\cite{Catli2025_Optimization}\\
$n$,\; $N=2^n$ & system qubits; Hilbert-space dimension & not the $n$, $N$ of~\cite{Catli2025_Optimization}\\
$\lambda(\nuv)=\norm{\nuv}_1$ & coefficient one-norm; sets the simulation cost & Eq.~\eqref{eq:cost}\\
$(\alpha,a,\epsilon)$ & normalization, ancilla qubits and error of a block encoding & Definition~\ref{def:BEstandardForm}; \cite{Gilyen2019}\\
$U_H$,\; $U_{\Hc}$ & block encodings of $H$ and of $\Hc(\nuv)$, the latter controlled on $\ket{\nuv}$ & Eq.~\eqref{eq:controlledHc}\\
$\alpha_H,a_H$;\; $\alpha_{\Hc},a_{\Hc}$ & their normalizations and ancillas; $\alpha_{\Hc}\ge M\nu_{\max}$ & Eq.~\eqref{eq:controlledHc}\\
$\epsilon_H$ & precision of each time evolution; $U_H$, $U_{\Hc}$ have error $\epsilon_H/(2t_{\max})$ & Corollary~62 of~\cite{Gilyen2019}\\
\symgroup{Parameter grid} \\ 
$\mathcal G$ & grid of $2^{Mb}$ candidate vectors $\nuv=\vec c+h_\nu\vec z$ & Eq.~\eqref{eq:grid}; Definition~1 of~\cite{Catli2025_Optimization}\\
$b$ & bits per coefficient & $n$ in~\cite{Catli2025_Optimization}\\
$h_\nu=\nu_{\max}2^{1-b}$ & grid spacing & $h_x$\\
$\nu_{\max}$ & half-width of the search box & $x_{\max}$\\
$\vec z$,\; $\vec c$ & integer label and offset of a grid point & Eq.~\eqref{eq:grid}\\
$\ket{\nuv}$ & basis state of the $Mb$-qubit parameter register & Eq.~\eqref{eq:paramregister}\\
$\lambda_{\mathcal G}=M\nu_{\max}$ & largest one-norm on the grid & Eq.~\eqref{eq:lambda_max}\\
\symgroup{Training data and objective}\\
$\ket{\psi_j}$,\; $N_\psi$ & training states and their number & Sec.~\ref{sec:problem}\\
$t_i$,\; $N_t$,\; $t_{\max}$,\; $\bar t$ & training times, their number, maximum and mean & Sec.~\ref{sec:problem}\\
$C=N_\psi N_t$ & size of the training set & Eq.~\eqref{eq:gk}\\
$A_{ij}(\nuv)$ & overlap amplitude $\bra{\psi_j}e^{iHt_i}e^{-i\Hc(\nuv)t_i}\ket{\psi_j}$ & Eq.~\eqref{eq:amplitude}\\
$P_{ij}=\abs{A_{ij}}^2$ & squared overlap (likelihood) & Eq.~\eqref{eq:likelihood}\\
$L(\nuv)$ & mean log-likelihood & Eq.~\eqref{eq:loglik}\\
$g_k=\partial L/\partial\nu_k$ & gradient component & Eq.~\eqref{eq:gk}\\
$D_{ijk}$,\; $\bar D_{ijk}=D_{ijk}/t_i$ & $\partial_{\nu_k}\log P_{ij}$ and its rescaled form & Lemma~\ref{lem:LogDerivBE}\\
$f_{\mathrm{qual}}$,\; $f_{\mathrm{cost}}$ & quality term $\norm{\nabla_{\nuv}L}_2^2$; cost term $\lambda(\nuv)^2$ & Problem~\ref{prob:main}\\
$f_{\mathrm{obj}}$,\; $\eta$ & objective $\cos^2\!\eta\,f_{\mathrm{qual}}+\sin^2\!\eta\,f_{\mathrm{cost}}$; weight angle & Eq.~\eqref{eq:Object_Fun_Def}\\
$\kappa$ & $\abs{A_{ij}}\ge1/\kappa$ on $\mathcal G$; plays the role of a condition number & Eq.~\eqref{eq:kappa_val}; $\delta=1/\kappa$ in Corollary~69 of~\cite{Gilyen2019}\\
$F$ & diagonal operator $\sum_{\nuv}\frac{f_{\mathrm{obj}}(\nuv)}{2f_{\max}}\ketbra{\nuv}{\nuv}$ & Eq.~\eqref{eq:Fdiag}; as in~\cite{Catli2025_Optimization}\\
$f_{\max}$ & upper bound on $f_{\mathrm{obj}}$; fixed to $\alpha_{\mathrm{obj}}$ & Eq.~\eqref{eq:fmax}\\
\bottomrule
\end{tabular}
\end{table}

\begin{table}[!htbp]
\caption{Symbols: block-encoding chain of Sec.~\ref{sec:objfun}. A triple after a unitary lists its block-encoding parameters.}\label{tab:sym_chain}
\centering\small
\begin{tabular}{@{}YZQ@{}}
\toprule
Symbol & Meaning & Defined in / other notation\\
\midrule
\symgroup{Overlap amplitude and its inverse} \\
$U_{\psi_j}$;\; $(\alpha_{\psi_j},a_{\psi_j},\epsilon_{\psi_j})$ & block encoding of $\ketbra{\psi_j}{0}$; $\alpha_{\psi_j}=1$ from Sec.~\ref{subsec:inverse} on & Lemma~\ref{lemma:expvalBE}\\
$U_{A_{ij}}$,\; $U_{A^\star_{ij}}=U_{A_{ij}}^\dagger$ & block encodings of $A_{ij}$ and of its conjugate, with error $\epsilon_{\mathrm{expval}}$ & Lemma~\ref{lemma:RobustExpectValue}\\
$U_{A^{-1}}$;\; $(\alpha_\star,a_\star,\epsilon_\star)$ & block encoding of $A_{ij}^{-1}$; $\alpha_\star=4\kappa/3$ & Lemma~\ref{lem:InverseExpectValue}\\
$\bar g$,\; $g=\alpha_\star\bar g$ & odd polynomial bounded by one; $g\approx1/x$ for $\abs{x}\ge1/\kappa$ & Corollary~69 of~\cite{Gilyen2019}\\
$\Lambda$ & degree of $\bar g$, $O\lb\kappa\log(\kappa/\epsilon_{\mathrm{inv}})\rb$ & Lemma~\ref{lem:InverseExpectValue}\\
$\epsilon_{\mathrm{inv}}$ & polynomial approximation error of the inverse & Lemma~\ref{lem:InverseExpectValue}\\
\symgroup{Derivative of the amplitude} \\
$O_k$,\; $O_V$;\; $(1,a_V,\epsilon_V)$ & block encoding of $V_k$; the same selected by $k$ & Lemma~\ref{lem:IntegralBE}\\
$m=2^p$,\; $\theta_l$ & number and positions of the midpoint quadrature nodes & Eq.~\eqref{eq:midpoint}\\
$\epsilon_{\mathrm{Riem}}$ & quadrature error & Eq.~\eqref{eq:midpoint}\\
$\hat\theta$,\; $n_\theta$ & clock operator $\sum_l\theta_l\ketbra{l}{l}$; bits of its rotation angle & Eq.~\eqref{eq:HatTheta-Op}; cf.~\cite{low2018hamiltonian}\\
$U_{\mathrm{int}}$ & block encoding of the Duhamel integral & Lemma~\ref{lem:IntegralBE}\\
$U_{\partial A}$;\; $(t_i,a_{\partial A},\epsilon_{\partial A})$ & block encoding of $\partial A_{ij}/\partial\nu_k$ & Corollary~\ref{cor:DerivOverlapBE}\\
\symgroup{Quality, cost and objective} \\
$W$,\; $U_D$ & block encodings of $A_{ij}^{-1}\partial_{\nu_k}A_{ij}$ and of $D_{ijk}$ & Lemma~\ref{lem:LogDerivBE}\\
$W_D$ & $U_{D_{ijk}}$ selected by $(i,j,k)$ & Lemma~\ref{lem:QualityBE}\\
$P_t$,\; $\epsilon_t$ & state preparation of the weights $t_i/C$; its error & Definition~\ref{def:state_prep_pair}; \cite{Simon2024Liouv}\\
$U_{\mathrm{qual}}$;\; $\alpha_{\mathrm{qual}}=M\alpha_g^2$ & block encoding of $f_{\mathrm{qual}}$; $\alpha_g=\frac83\kappa\,\bar t$ normalizes $g_k$ & Eq.~\eqref{eq:alpha_qual}\\
$Q_H$,\; $Q_{\Hc}$ & queries to $U_H$, $U_{\Hc}$ per evolution for time $t_{\max}$ & Eq.~\eqref{eq:qual_queries}\\
$U_{\mathrm{cost}}$;\; $\alpha_{\mathrm{cost}}=\lambda_{\mathcal G}^2$ & block encoding of $f_{\mathrm{cost}}$ & Lemma~\ref{lem:CostBE}\\
$s(\nuv)$,\; $S=M2^{b-1}$ & one-norm in units of $h_\nu$; its maximum (Sec.~\ref{subsec:cost} only) & Eq.~\eqref{eq:lambda_max}\\
$b'$,\; $w$ & angle bits and workspace qubits of $U_{\mathrm{cost}}$ & Lemma~\ref{lem:CostBE}\\
$U_{\mathrm{obj}}$;\; $(\alpha_{\mathrm{obj}},a_{\mathrm{obj}},\epsilon_{\mathrm{obj}})$ & block encoding of $f_{\mathrm{obj}}(\nuv)$, controlled on $\ket{\nuv}$ & Theorem~\ref{thm:objective-block-encoding}\\
$U_F$;\; $(\alpha_F,a_F,\epsilon_F)$ & the same circuit read as a block encoding of $F$; $\alpha_F=\frac12$ & Corollary~\ref{cor:F-BE}; replaces the phase oracle $O^{(\mathrm p)}_f$ of~\cite{Catli2025_Optimization}\\
\bottomrule
\end{tabular}
\end{table}

\begin{table}[!htbp]
\caption{Symbols: coherent optimization (Sec.~\ref{section:HamOptimiz}), break-even and numerics (App.~\ref{app:numerics}).}\label{tab:sym_opt}
\centering\small
\begin{tabular}{@{}YZQ@{}}
\toprule
Symbol & Meaning & Defined in / other notation\\
\midrule
\symgroup{Friction dynamics}\\
$\Ht(t)=A_H(t)+B_H(t)$ & discretized quantum friction Hamiltonian: kinetic plus potential term & Definition~\ref{def:discretized_ham}; Definition~18 of~\cite{Catli2025_Optimization}\\
$D^2_{\nu,j}$ & finite-difference second derivative in $\nu_j$ & $D^2_{x,j}$\\
$m$,\; $\beta$ & mass ($m=1$) and friction coefficient; not the $m$ of Table~\ref{tab:sym_chain} & as in~\cite{Catli2025_Optimization}\\
$\alpha_{A_H}$ & largest norm of the kinetic term, $O\lb M/h_\nu^2\rb$ & Definition~\ref{def:discretized_ham}\\
$t^*$ & duration of the friction dynamics & as in~\cite{Catli2025_Optimization}\\
\symgroup{Optimization problem and cost}\\
$\nuv_0=\muv$,\; $\nuv^*$,\; $\nuv'$ & mean of the initial state, minimizer, output & $\mathbf x_0$, $\mathbf x^*$, $\mathbf x'$\\
$A=\frac12\nabla^2_{\nuv}f_{\mathrm{obj}}$ & matrix of the quadratic form & Eq.~\eqref{eq:quadratic-form}\\
$\sigma_{\min}$,\; $\sigma_{\max}$ & extreme eigenvalues of the Hessian of $f_{\mathrm{obj}}$ & $2\lambda_{\min}$, $2\lambda_{\max}$ of~\cite{Catli2025_Optimization}\\
$\chi_0$ & initial-state constant (distance to $\nuv^*$, momentum, variances) & Definition~35 of~\cite{Catli2025_Optimization}\\
$\epsilon$,\; $\delta$ & target precision on $f_{\mathrm{obj}}$; failure probability & Corollary~\ref{cor:Optimization-H}\\
$\tau$,\; $\tau_{\max}$,\; $t_F=-2f_{\max}\tau$ & time-integrated weight of the potential term, its bound, simulation time for $F$ & proof of Corollary~\ref{cor:Optimization-H}\\
$V_\tau$,\; $\epsilon'$ & block encoding of $e^{-i\tau2f_{\max}F}$; its error & Eq.~\eqref{eq:V_tau}\\
$\tilde\epsilon$,\; $S$ & error and number of segments of the time-dependent simulation (this $S$ in Sec.~\ref{section:HamOptimiz} only) & Lemmas~20 and~13 of~\cite{Catli2025_Optimization}\\
$\epsilon^\star_{\mathrm{obj}}$ & largest admissible $\epsilon_{\mathrm{obj}}$ & Eq.~\eqref{eq:eps_obj_final}\\
$N_{\mathrm{opt}}$ & calls to controlled-$U_F$ & Eq.~\eqref{eq:N-opt}\\
\symgroup{Break-even scaling and numerics} \\
$r=1-\lambda(\nuv')/\lambda(\muv)$ & relative one-norm reduction & Eqs.~\eqref{eq:crossover}, \eqref{eq:num_r}\\
$N_{\mathrm{orc}}$ & later evolutions run with $\Hc(\nuv')$; threshold for break-even & Eq.~\eqref{eq:crossover}\\
$\ket{E_0}$,\; $\ket{E_1}$,\; $T$ & two lowest eigenstates; time unit $2\pi/(E_1-E_0)$ & App.~\ref{app:numerics}\\
$\epsilon_{\mathrm{tr}}$,\; $I_{\max}$ & training tolerance; worst-case training infidelity & Eq.~\eqref{eq:num_eps}\\
\bottomrule
\end{tabular}
\end{table}

\end{document}